\ifdefined\XeTeXversion\else
\pdfoutput=1
\fi
\RequirePackage{fix-cm}
\documentclass[11pt,reqno]{amsart}
\usepackage[letterpaper,textwidth=6.2in,textheight=8.8in,centering]{geometry}
\usepackage{amsmath,amssymb,mathtools}
\usepackage{enumitem}
\usepackage{xcolor}
\usepackage{tikz}
\usetikzlibrary{arrows.meta,decorations.pathreplacing,decorations.markings}
\definecolor{ink}{RGB}{22,65,97}
\definecolor{rust}{RGB}{166,74,32}
\ifdefined\XeTeXversion\PassOptionsToPackage{xetex}{hyperref}\fi
\usepackage[unicode,colorlinks=true,citecolor=ink,linkcolor=ink,urlcolor=ink,
 pdfauthor={Jose Antonio Lara Benitez},
 pdftitle={A counterexample to the MMSE conjecture}]{hyperref}

\numberwithin{equation}{section}
\newtheorem{theorem}{Theorem}[section]
\newtheorem{lemma}[theorem]{Lemma}
\newtheorem{corollary}[theorem]{Corollary}
\newtheorem{prop}[theorem]{Proposition}
\newtheorem{conjecture}[theorem]{Conjecture}
\theoremstyle{definition}
\newtheorem{definition}[theorem]{Definition}
\theoremstyle{remark}
\newtheorem{remark}[theorem]{Remark}

\newcommand{\R}{\mathbb R}
\newcommand{\C}{\mathbb C}
\newcommand{\Z}{\mathbb Z}
\newcommand{\N}{\mathbb N}
\newcommand{\E}{\mathbb E}

\newcommand{\dd}{\,\mathrm{d}}
\newcommand{\ii}{\mathrm{i}}
\newcommand{\e}{\mathrm e}
\newcommand{\G}{\mathcal G}
\newcommand{\cP}{\mathcal P}
\newcommand{\cS}{\mathcal S}
\newcommand{\cE}{\mathcal E}
\newcommand{\loss}{\mathcal Q}
\newcommand{\sym}{\mathcal Q^{+}}
\newcommand{\TV}{\mathrm{TV}}
\newcommand{\wt}{\widehat}
\newcommand{\sw}{\mathsf w}
\newcommand{\sh}{\mathsf h}
\newcommand{\sk}{\mathsf k}
\DeclareMathOperator{\supp}{supp}
\DeclareMathOperator{\Var}{Var}
\DeclareMathOperator{\poly}{poly}
\DeclareMathOperator{\dist}{dist}
\DeclareMathOperator{\re}{Re}
\DeclareMathOperator{\im}{Im}
\newcommand{\id}[1]{{\small\texttt{#1}}}
\newcommand{\leandecl}[4]{%
 \expandafter\def\csname leanurl@#1\endcsname{\leanbase#2\#L#3}%
 \expandafter\def\csname leanname@#1\endcsname{#4}}
\newcommand{\leantag}{manuscript-2026-12-23-r7}
\newcommand{\leanbase}{https://github.com/JALB-epsilon/mmse-conjecture-counterexample/blob/\leantag/}
\leandecl{disproof}{lean/RConjecture.lean}{14}{Audit.disproof}
\leandecl{main}{verification/full/GroupTails.lean}{360}{Paper.theorem\_one\_with\_tails}
\leandecl{countable}{lean/UCounterexample.lean}{14}{countable\_counterexample}
\leandecl{smooth}{lean/UCounterexample.lean}{46}{analytic\_counterexample}
\leandecl{finite}{lean/NPublic.lean}{28}{finite\_compact\_iff}
\leandecl{transfer}{lean/NClass.lean}{30}{bounded\_transfer}
\leandecl{mixture}{lean/NMixturePublic.lean}{37}{gaussian\_mixture\_recovery}
\leandecl{rates}{lean/HFinite.lean}{58}{finite\_two\_limits}
\leandecl{area}{lean/NHeatPublic.lean}{50}{entropy\_area}
\leandecl{entropycountable}{lean/NHeatFailure.lean}{11}{countable\_counterexample\_entropy}
\leandecl{entropysmooth}{lean/NHeatFailure.lean}{46}{analytic\_counterexample\_entropy}
\leandecl{entropyfinite}{lean/NHeatPublic.lean}{16}{finite\_compact\_entropy}
\leandecl{spacing}{lean/UDRisk.lean}{18}{Inverse.Cloud.Controlled.B\_spacing}
\leandecl{groups}{lean/UDRisk.lean}{84}{Inverse.Cloud.Controlled.B\_groups}
\leandecl{cancel}{lean/UECancel.lean}{27}{Inverse.Cloud.cancellation}
\leandecl{synthesis}{lean/UDisproof.lean}{18}{Inverse.unbounded\_synthesis}
\leandecl{heat}{lean/VHIdentity.lean}{15}{Heat.mmse\_smooth}
\leandecl{packet}{verification/full/PacketBounds.lean}{185}{Inverse.Pattern.Paper.packet\_upper}
\leandecl{residual}{verification/full/PacketBounds.lean}{227}{Inverse.Pattern.Paper.residual\_upper}
\leandecl{moving}{lean/UBLower.lean}{52}{Inverse.Pattern.moving\_lower}
\leandecl{gap}{verification/full/PacketBounds.lean}{251}{Inverse.Pattern.Paper.normalized\_gap}
\leandecl{residue}{verification/full/ExactResidue.lean}{50}{ResidueAudit.uniform\_limit}
\leandecl{cauchy}{lean/UJApprox.lean}{62}{Inverse.local\_approx}
\leandecl{period}{verification/full/LocalContour.lean}{231}{Low.Primitive.Region.small\_periods\_local}
\leandecl{pole}{lean/ZCPole.lean}{76}{Low.pole\_test}
\leandecl{circle}{lean/ZGCircle.lean}{103}{Low.big\_circle}
\leandecl{rigidity}{lean/ZRigidity.lean}{42}{Low.finite\_flat}
\leandecl{dichotomy}{lean/HXLeading.lean}{112}{Horizon.Expand.alternative}
\leandecl{expansion}{lean/HBFinite.lean}{29}{Horizon.finite\_expand}
\leandecl{dimension}{lean/NDDimension.lean}{31}{SamplingLaw.Mix.dimension}
\leandecl{guard}{lean/UDStrip.lean}{166}{Inverse.Cloud.Controlled.guarded}
\leandecl{meanbound}{lean/UDStrip.lean}{180}{Inverse.Cloud.Controlled.m\_bound}
\leandecl{riskanalytic}{lean/UDAnalytic.lean}{96}{Inverse.Cloud.Controlled.B\_analytic}
\leandecl{realguard}{lean/UDGuard.lean}{38}{Inverse.Cloud.guarded\_real}
\leandecl{replace}{lean/UALogistic.lean}{138}{Inverse.Pattern.model\_error}
\leandecl{replacereal}{lean/UALogistic.lean}{147}{Inverse.Pattern.model\_error\_real}
\leandecl{reduction}{lean/UBScore.lean}{51}{Inverse.Pattern.RegularAt.moving\_error}
\leandecl{firstpole}{lean/UMHorizontal.lean}{56}{Inverse.Mellin.Window.tail\_error}
\leandecl{magnitude}{verification/full/ResidueWindow.lean}{241}{Inverse.Mellin.ResidueWindow.magnitude\_rate}
\leandecl{inverse}{lean/UTInverse.lean}{18}{Inverse.Pattern.local\_inverse}
\leandecl{farf}{lean/UWPrepared.lean}{12}{Inverse.prepared\_bound}
\leandecl{allt}{lean/UPUniform.lean}{26}{Inverse.Pattern.packet\_small}
\leandecl{fart}{lean/UPUniform.lean}{31}{Inverse.Pattern.packet\_tail}
\leandecl{partition}{lean/UTGaussian.lean}{16}{Inverse.gaussian\_partition}
\leandecl{window}{lean/UTWindow.lean}{65}{Inverse.GaussianWindow.cell\_window}
\leandecl{flatregular}{verification/full/LocalContour.lean}{162}{Low.Primitive.Region.order\_regular}
\leandecl{geometric}{verification/full/LocalContour.lean}{198}{Low.Primitive.Region.compact\_bound\_local}
\leandecl{detect}{lean/ZCDetect.lean}{142}{Low.detect\_circle}
\leandecl{order}{lean/HUniform.lean}{35}{bounded\_power}
\leandecl{analytic}{lean/NWAnalytic.lean}{113}{SamplingLaw.Representation.analytic}
\leandecl{growthcompact}{lean/NCControl.lean}{116}{SamplingLaw.CompactLaw.control}
\leandecl{growthmix}{lean/NMRepresentation.lean}{12}{SamplingLaw.Mix.control}
\leandecl{flatglobal}{lean/NWEq.lean}{48}{SamplingLaw.Representation.flat\_global}
\leandecl{equivalence}{lean/VEEquality.lean}{51}{Heat.mmse\_iff\_entropy}
\leandecl{pointwise}{verification/full/ResidueWindow.lean}{192}{Inverse.Mellin.ResidueWindow.window\_bounds}
\leandecl{jB}{version2/lean/ArticleBridge.lean}{55}{B\_eq}
\leandecl{jcopy}{version2/lean/ArticleRisk.lean}{254}{B\_copy}
\leandecl{jbounds}{version2/lean/ArticleRisk.lean}{186}{B\_bounds}
\leandecl{jsuper}{version2/lean/ArticleRisk.lean}{96}{risk\_superadditive}
\leandecl{jmono}{version2/lean/ArticleRisk.lean}{193}{B\_mono}
\leandecl{jlimit}{version2/lean/ArticleRisk.lean}{198}{B\_limit}
\leandecl{jcont}{version2/lean/ArticleBridge.lean}{64}{M\_continuous}
\leandecl{jzero}{version2/lean/ArticleBridge.lean}{70}{M\_zero}
\leandecl{jmass}{version2/lean/ArticleRisk.lean}{77}{mass\_pos}
\leandecl{jshift}{version2/lean/ArticleShift.lean}{68}{shift\_bound}
\leandecl{jhoriz}{version2/lean/ArticleShift.lean}{128}{horizontal}
\leandecl{jloss}{version2/lean/ArticleShift.lean}{172}{weight\_loss}
\leandecl{jlossv}{version2/lean/ArticleShift.lean}{195}{loss\_value}
\leandecl{jvec}{version2/lean/ArticleDimension.lean}{74}{vector\_mmse}
\leandecl{jiso}{version2/lean/ArticleDimension.lean}{110}{vector\_incongruent}
\leandecl{jvecent}{version2/lean/ArticleEntropy.lean}{39}{Article.vector\_entropy\_eq}
\leandecl{japprox}{version2/lean/ArticleSteps.lean}{15}{Article.approximation}
\leandecl{jstep}{version2/lean/ArticleStep.lean}{75}{Inverse.Placement.one\_step}
\leandecl{jreplace}{version2/lean/ArticleParts.lean}{20}{Article.replacement}
\leandecl{jpole}{version2/lean/ArticleSteps.lean}{20}{Article.first\_pole}
\leandecl{jpart}{version2/lean/ArticleParts.lean}{83}{Article.partition}
\leandecl{jlocal}{version2/lean/ArticleParts.lean}{110}{Article.local\_approximation}
\leandecl{jprim}{version2/lean/ArticlePrimitive.lean}{14}{Low.Primitive.Region.primitive\_bounds}
\leandecl{jcircle}{version2/lean/ArticleCircle.lean}{148}{Low.exists\_circle}
\leandecl{jexp}{version2/lean/ArticleParts.lean}{114}{Article.finite\_expandable}
\leandecl{jrep}{version2/lean/ArticleSteps.lean}{31}{Article.representation}
\leandecl{jfour}{version2/lean/ArticleFourier.lean}{23}{Article.residual\_transform}
\leandecl{jred}{version2/lean/ArticleFourier.lean}{51}{Article.reduction}
\leandecl{jinv}{version2/lean/ArticleFourier.lean}{60}{Article.inversion}
\leandecl{jgrow}{version2/lean/ArticleMixture.lean}{205}{Article.mixture\_growth}
\leandecl{jquad}{version2/lean/ArticleMixture.lean}{199}{Article.mixture\_integrand}
\leandecl{jbdd}{version2/lean/ArticleTransfer.lean}{19}{SamplingLaw.Representation.bounded\_samples}
\leandecl{jnonneg}{version2/lean/ArticleTransfer.lean}{44}{SamplingLaw.eq\_nonneg}
\leandecl{jagree}{version2/lean/ArticleTransfer.lean}{78}{agreement\_at\_zero}
\leandecl{jslow}{version2/lean/ArticleSlow.lean}{29}{Article.finite\_lt\_compact\_channel}

\newcommand{\leanname}[1]{\href{\csname leanurl@#1\endcsname}{\id{\csname leanname@#1\endcsname}}}
\newcommand{\leanmark}[1]{\href{\csname leanurl@#1\endcsname}{\footnotesize\textsf{Lean}}}
\newcommand{\lean}[1]{\leavevmode\marginpar[\raggedleft\leanmark{#1}]{\raggedright\leanmark{#1}}\ignorespaces}
\newcommand{\leantable}{\leavevmode\marginpar[{\raggedleft\hyperref[formal]{\footnotesize\textsf{Lean}}}]{\raggedright\hyperref[formal]{\footnotesize\textsf{Lean}}}\ignorespaces}
\makeatletter\AtBeginDocument{\@mparswitchfalse}\makeatother

\setlist[enumerate]{label=\textup{(\roman*)},leftmargin=2.4em,itemsep=2pt}
\allowdisplaybreaks[1]

\tikzset{
 figlabel/.style={font=\footnotesize},
 axis/.style={-{Stealth[length=5pt]},black!45,line width=.5pt},
 curve/.style={ink,line width=1.1pt},
 other/.style={rust,line width=1.1pt,densely dashed},
 mid arrow/.style={decoration={markings,
  mark=at position #1 with {\arrow{Stealth[length=5pt]}}},postaction={decorate}},
}
\newcommand{\figcross}[2][]{\draw[line width=.8pt,#1] (#2) ++(-2.4pt,-2.4pt)--++(4.8pt,4.8pt)
 (#2) ++(-2.4pt,2.4pt)--++(4.8pt,-4.8pt);}

\begin{document}
\title{A counterexample to the MMSE conjecture}
\author{Jose Antonio Lara Benitez}
\address{Lawrence Berkeley National Laboratory, Berkeley, California, USA}
\address{Department of Statistics, University of California, Berkeley, California, USA}
\address{International Computer Science Institute, Berkeley, California, USA}
\email{jlarabenitez@lbl.gov}
\date{}
\begin{abstract}
Let $X$ be a centered real random variable of finite variance, observed as ${\sqrt{s}\,X+Z}$, where the noise $Z$
is standard Gaussian and independent of $X$. Guo, Wu, Shamai and Verd\'u conjectured that the minimum mean-square
error (MMSE) in estimating $X$ from this observation, as a function of the signal-to-noise ratio $s\ge0$,
determines the law of $X$ up to reflection. We disprove this conjecture by constructing two centered, purely atomic
laws of variance one that have the same MMSE function, although they are neither equal nor reflections of each other.
Equivalently, the heat flows started from the two laws have the same differential entropy at every positive time. The
construction proceeds across scales: at each scale, groups of atoms of small total mass are added to two measures and nearly cancel the
remaining difference between their MMSE functions, as one wave cancels another. By Gaussian smoothing we also obtain
counterexamples arbitrarily close to the standard Gaussian law in total variation, with positive densities that extend
to entire functions. In the opposite direction, we prove that a law of finite support is determined, up to
translation and reflection, among all compactly supported laws by the values of its MMSE function on any
infinite subset of $(0,\infty)$. This strengthens earlier results of Koide and Badalov, and the main steps of the
proof are different. All numbered results have been formally verified in Lean~4.
\end{abstract}

\maketitle

\section{Introduction}\label{sec:intro}

\subsection{The problem}
Let $\mu$ be a probability measure on $\R$ with finite second moment, and let $\gamma_t$
be the centered Gaussian measure of variance $t$. The densities $u_t$ of $\mu*\gamma_t$
solve the heat equation $\partial_tu=\frac12\partial_x^2u$ with initial datum $\mu$, and
we ask how much of $\mu$ is determined by its entropy along the heat flow,
\begin{equation}\label{entropyfunction}
 t\longmapsto h(\mu*\gamma_t)=-\int_\R u_t\log u_t\dd x\qquad(t>0).
\end{equation}
The integral is finite, since $u_t$ is bounded with finite second moment. Because
isometries of the line commute with the heat flow and preserve entropy,
\eqref{entropyfunction} can at best determine $\mu$ up to an isometry. We call two laws
\emph{congruent} if one is obtained from the other by a translation, a reflection or both,
that is, if it is the image of the other under a map $x\mapsto b+\eta x$ with $b\in\R$ and
$\eta\in\{-1,1\}$, and \emph{incongruent} otherwise. A congruence between two laws of mean zero has $b=0$, so such laws are congruent exactly when they are equal or
reflections of each other about $0$. We show that two incongruent laws can have the same entropy at every positive time, but
that this cannot happen if one of them has finite support and the other has compact support.

The question was first posed in information theory in an equivalent form. Let $X$ have
law $\mu$ and let $Z$ be a standard Gaussian independent of $X$. The
\emph{minimum mean-square error} (MMSE) of $X$ at signal-to-noise ratio $s$ is the
smallest mean-square error with which $X$ can be estimated from the observation
$\sqrt s\,X+Z$, namely
\begin{equation}\label{mmsedef}
 M_X(s)=\E\big[(X-\E[X\mid \sqrt s\,X+Z])^2\big]\qquad(s\ge0).
\end{equation}
Since $X+\sqrt t\,Z$ has law $\mu*\gamma_t$, the identity of Guo, Shamai and
Verd\'u~\cite{immse}, an integrated form of de Bruijn's identity \cite{stam}, relates
the two functions by
\begin{equation}\label{immse}
 h(X+\sqrt t\,Z)=\frac12\log(2\pi\e t)+\frac12\int_0^{1/t}M_X(s)\dd s
 \qquad(t>0).
\end{equation}
Since $M_X$ is continuous on $[0,\infty)$ (Lemma~\ref{elementary}), differentiation shows that two laws have the same entropy at every positive time if and only if their MMSE functions coincide on $[0,\infty)$. In 2011 Guo,
Wu, Shamai and Verd\'u conjectured that the laws are then congruent.

\begin{conjecture}[{\cite[Conjecture~1]{guo}}]\label{conj}
If $X$ and $Y$ are centered and $M_X(s)=M_Y(s)$ for every $s\ge0$, then $X$ has the law
of $Y$ or of $-Y$.
\end{conjecture}

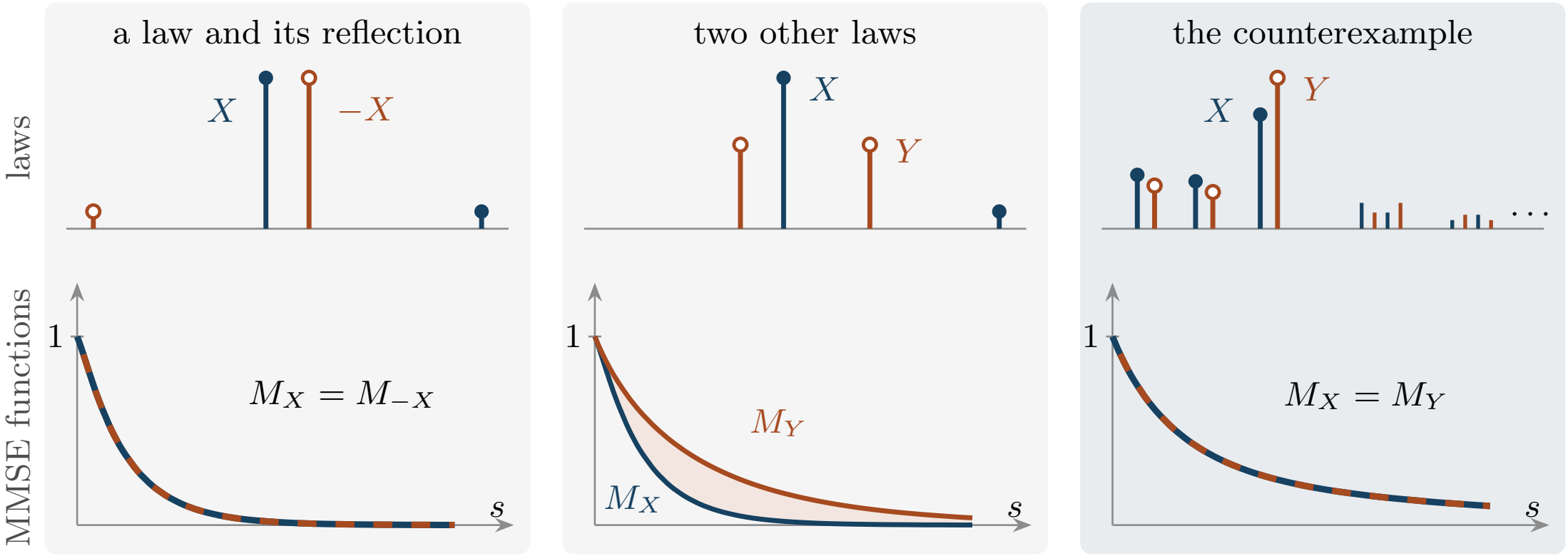
\begin{figure}[t]
\centering
\begin{tikzpicture}[x=1cm,y=1cm,
  crv/.style={smooth,tension=.5},
  one/.style={ink,line width=1.3pt}, two/.style={rust,line width=1.3pt},
  under/.style={ink,line width=1.7pt}, over/.style={rust,line width=1.7pt,dash pattern=on 5pt off 5pt,dash phase=-5pt}]
 \newcommand{\atomone}[2]{\draw[one] (#1,0)--++(0,#2); \fill[ink] (#1,#2) circle (1.9pt);}
 \newcommand{\atomtwo}[2]{\draw[two] (#1,0)--++(0,#2); \filldraw[rust,fill=white,line width=.9pt] (#1,#2) circle (1.7pt);}
 \newcommand{\lawpanel}[2]{
  \fill[#2,rounded corners=3pt] (-2.25,-3.02) rectangle (2.25,2.1);
  \node[figlabel,anchor=base] at (0,1.72) {#1};
  \draw[black!45,line width=.5pt] (-2.05,0)--(2.05,0);
  \draw[axis] (-1.95,-2.75)--(2.1,-2.75) node[anchor=south east,inner sep=2pt,black,figlabel] {$s$};
  \draw[axis] (-1.95,-2.75)--(-1.95,-.5);
  \draw[black!45,line width=.5pt] (-2.01,-1)--(-1.89,-1); \node[figlabel,anchor=east,inner sep=1.5pt] at (-2.01,-1) {$1$};}
 \begin{scope}
  \lawpanel{a law and its reflection}{black!4}
  \atomone{-.2}{1.4} \atomone{1.8}{.16} \atomtwo{.2}{1.4} \atomtwo{-1.8}{.16}
  \node[figlabel,ink,anchor=east] at (-.32,1.1) {$X$}; \node[figlabel,rust,anchor=west] at (.32,1.1) {$-X$};
  \begin{scope}[shift={(-1.95,-2.75)}]
   \draw[under] plot[crv] coordinates {(0.000,1.750) (0.035,1.653) (0.070,1.546) (0.140,1.332) (0.210,1.136) (0.315,0.889) (0.420,0.695) (0.560,0.502) (0.700,0.363) (0.840,0.264) (0.980,0.192) (1.120,0.140) (1.260,0.103) (1.400,0.075) (1.540,0.055) (1.680,0.041) (1.820,0.030) (1.960,0.022) (2.100,0.016) (2.240,0.012) (2.380,0.009) (2.520,0.007) (2.660,0.005) (2.800,0.004) (2.940,0.003) (3.080,0.002) (3.220,0.002) (3.360,0.001) (3.500,0.001)}; \draw[over] plot[crv] coordinates {(0.000,1.750) (0.035,1.653) (0.070,1.546) (0.140,1.332) (0.210,1.136) (0.315,0.889) (0.420,0.695) (0.560,0.502) (0.700,0.363) (0.840,0.264) (0.980,0.192) (1.120,0.140) (1.260,0.103) (1.400,0.075) (1.540,0.055) (1.680,0.041) (1.820,0.030) (1.960,0.022) (2.100,0.016) (2.240,0.012) (2.380,0.009) (2.520,0.007) (2.660,0.005) (2.800,0.004) (2.940,0.003) (3.080,0.002) (3.220,0.002) (3.360,0.001) (3.500,0.001)};
   \node[figlabel,anchor=west] at (1.45,1.2) {$M_X=M_{-X}$};
  \end{scope}
 \end{scope}
 \begin{scope}[xshift=4.8cm]
  \lawpanel{two other laws}{black!4}
  \atomone{-.2}{1.4} \atomone{1.8}{.16} \atomtwo{-.6}{.78} \atomtwo{.6}{.78}
  \node[figlabel,ink,anchor=west] at (-.1,1.3) {$X$}; \node[figlabel,rust,anchor=west] at (.7,.72) {$Y$};
  \begin{scope}[shift={(-1.95,-2.75)}]
   \fill[rust!14] plot[crv] coordinates {(0.000,1.750) (0.035,1.653) (0.070,1.546) (0.140,1.332) (0.210,1.136) (0.315,0.889) (0.420,0.695) (0.560,0.502) (0.700,0.363) (0.840,0.264) (0.980,0.192) (1.120,0.140) (1.260,0.103) (1.400,0.075) (1.540,0.055) (1.680,0.041) (1.820,0.030) (1.960,0.022) (2.100,0.016) (2.240,0.012) (2.380,0.009) (2.520,0.007) (2.660,0.005) (2.800,0.004) (2.940,0.003) (3.080,0.002) (3.220,0.002) (3.360,0.001) (3.500,0.001)} -- plot[crv] coordinates {(3.500,0.067) (3.360,0.075) (3.220,0.085) (3.080,0.095) (2.940,0.107) (2.800,0.120) (2.660,0.135) (2.520,0.152) (2.380,0.171) (2.240,0.193) (2.100,0.218) (1.960,0.246) (1.820,0.278) (1.680,0.314) (1.540,0.356) (1.400,0.404) (1.260,0.460) (1.120,0.524) (0.980,0.598) (0.840,0.685) (0.700,0.787) (0.560,0.908) (0.420,1.053) (0.315,1.183) (0.210,1.336) (0.140,1.454) (0.070,1.590) (0.035,1.667) (0.000,1.750)} -- cycle;
   \draw[one] plot[crv] coordinates {(0.000,1.750) (0.035,1.653) (0.070,1.546) (0.140,1.332) (0.210,1.136) (0.315,0.889) (0.420,0.695) (0.560,0.502) (0.700,0.363) (0.840,0.264) (0.980,0.192) (1.120,0.140) (1.260,0.103) (1.400,0.075) (1.540,0.055) (1.680,0.041) (1.820,0.030) (1.960,0.022) (2.100,0.016) (2.240,0.012) (2.380,0.009) (2.520,0.007) (2.660,0.005) (2.800,0.004) (2.940,0.003) (3.080,0.002) (3.220,0.002) (3.360,0.001) (3.500,0.001)}; \draw[two] plot[crv] coordinates {(0.000,1.750) (0.035,1.667) (0.070,1.590) (0.140,1.454) (0.210,1.336) (0.315,1.183) (0.420,1.053) (0.560,0.908) (0.700,0.787) (0.840,0.685) (0.980,0.598) (1.120,0.524) (1.260,0.460) (1.400,0.404) (1.540,0.356) (1.680,0.314) (1.820,0.278) (1.960,0.246) (2.100,0.218) (2.240,0.193) (2.380,0.171) (2.520,0.152) (2.660,0.135) (2.800,0.120) (2.940,0.107) (3.080,0.095) (3.220,0.085) (3.360,0.075) (3.500,0.067)};
   \node[figlabel,rust,anchor=west] at (1.3,.95) {$M_Y$}; \node[figlabel,ink] at (.36,.24) {$M_X$};
  \end{scope}
 \end{scope}
 \begin{scope}[xshift=9.6cm]
  \lawpanel{the counterexample}{ink!10}
  \atomone{-1.72}{.5} \atomtwo{-1.56}{.4} \atomone{-1.18}{.44} \atomtwo{-1.02}{.34} \atomone{-.58}{1.06} \atomtwo{-.42}{1.4}
  \node[figlabel,ink,anchor=east] at (-.68,1.1) {$X$}; \node[figlabel,rust,anchor=west] at (-.32,1.3) {$Y$};
  \begin{scope}[one/.append style={line width=1pt},two/.append style={line width=1pt}]
   \draw[one] (.36,0)--++(0,.24) (.6,0)--++(0,.15); \draw[two] (.48,0)--++(0,.15) (.72,0)--++(0,.24);
   \draw[one] (1.2,0)--++(0,.08) (1.44,0)--++(0,.13); \draw[two] (1.32,0)--++(0,.13) (1.56,0)--++(0,.08);
  \end{scope}
  \node[figlabel,anchor=west] at (1.6,.13) {$\cdots$};
  \begin{scope}[shift={(-1.95,-2.75)}]
   \draw[under] plot[crv] coordinates {(0.000,1.750) (0.035,1.666) (0.070,1.588) (0.140,1.447) (0.210,1.326) (0.315,1.170) (0.420,1.041) (0.560,0.900) (0.700,0.786) (0.840,0.694) (0.980,0.618) (1.120,0.555) (1.260,0.502) (1.400,0.457) (1.540,0.419) (1.680,0.386) (1.820,0.357) (1.960,0.332) (2.100,0.310) (2.240,0.291) (2.380,0.273) (2.520,0.257) (2.660,0.243) (2.800,0.230) (2.940,0.217) (3.080,0.206) (3.220,0.196) (3.360,0.186) (3.500,0.177)}; \draw[over] plot[crv] coordinates {(0.000,1.750) (0.035,1.666) (0.070,1.588) (0.140,1.447) (0.210,1.326) (0.315,1.170) (0.420,1.041) (0.560,0.900) (0.700,0.786) (0.840,0.694) (0.980,0.618) (1.120,0.555) (1.260,0.502) (1.400,0.457) (1.540,0.419) (1.680,0.386) (1.820,0.357) (1.960,0.332) (2.100,0.310) (2.240,0.291) (2.380,0.273) (2.520,0.257) (2.660,0.243) (2.800,0.230) (2.940,0.217) (3.080,0.206) (3.220,0.196) (3.360,0.186) (3.500,0.177)};
   \node[figlabel,anchor=west] at (1.45,1.2) {$M_X=M_Y$};
  \end{scope}
 \end{scope}
 \node[figlabel,rotate=90,black!70] at (-2.5,.75) {laws}; \node[figlabel,rotate=90,black!70] at (-2.5,-1.75) {MMSE functions};
\end{tikzpicture}
\caption{The conjecture and the counterexample. Each column shows two laws of mean zero and variance
one, marked by filled and open circles, and below them their MMSE functions. A law and its
reflection have the same MMSE function, drawn in both colors. The conjecture says that all other
pairs behave as in the second column, whereas Theorem~\ref{main} gives a pair as in the third
column (schematic).}
\label{fig:conjecture}
\end{figure}

Several facts make the conjecture plausible. On $(0,\infty)$, the function $M_X$ is
smooth, and under mild conditions it is real analytic \cite[Propositions~7 and~8]{guo} and
hence determined by its germ at any point. Gaussian laws are
even characterized by a single value: if $X$ is centered with variance one, the best
linear estimator gives $M_X(s)\le(1+s)^{-1}$, and equality at one $s>0$ forces $X$ to be
Gaussian \cite[Theorem~12]{wv}. Moreover, the conjecture is known when both laws have
finite support \cite{koide,badalov}, as well as in several other classes recalled in
Section~\ref{sec:related}.

\lean{disproof}None of these facts excludes two incongruent laws with the same MMSE function, and we show
that such laws exist (Figure~\ref{fig:conjecture}). The conjecture is therefore false, and there are even counterexamples
arbitrarily close to the standard Gaussian. The word \textsf{Lean} in the margin links a statement to its formal
proof (Section~\ref{formal}).

\subsection{Results}

\begin{theorem}[Counterexample]\label{main}\lean{main}
There are random variables $X$ and $Y$ of mean zero and variance one such that
\[
 M_X(s)=M_Y(s)\qquad\text{for every } s\ge0 ,
\]
although the two laws are incongruent: $X$ has neither the law of $Y$ nor the law of $-Y$. Both
laws are carried by countable subsets of $\R$. In particular, Conjecture~\ref{conj} is false.

For the same pair, let $G$ be a standard Gaussian independent of $(X,Y)$ and, for every
$0<t<1$, put
\[
 X_t=\sqrt{1-t}\,X+\sqrt t\,G,\qquad
 Y_t=\sqrt{1-t}\,Y+\sqrt t\,G .
\]
Then $X_t$ and $Y_t$ have mean zero and variance one, and $M_{X_t}=M_{Y_t}$ on
$[0,\infty)$, although $X_t$ has neither the law of $Y_t$ nor the law of $-Y_t$. Their densities are strictly positive and bounded by $(2\pi t)^{-1/2}$, and they extend to
entire functions. If $t\ge\frac12$, both laws are
within $1-t$ of the standard Gaussian in total variation distance $\sup_E|P(E)-Q(E)|$.
\end{theorem}

By \eqref{immse}, the heat flows started from the two laws of either pair have the same entropy
at every positive time. No member of such a pair can be Gaussian, by the
single-value characterization quoted above, and yet every total variation neighborhood of
the Gaussian contains two
incongruent laws that the MMSE does not distinguish (Figure~\ref{fig:smoothing}). The same pairs yield counterexamples in every dimension (Remark~\ref{dimension}). The laws of
$X$, $Y$, $X_t$ and $Y_t$ have heavy tails, and all their absolute moments of order $p\ge8000$ are
infinite (Remark~\ref{highmoments}).

In contrast, our second result shows that a finitely supported law is determined, up to translation and
reflection, among all compactly supported laws by the values of its MMSE function on any infinite subset of $(0,\infty)$. For two finitely supported laws,
Koide \cite[Theorem~4.5]{koide} and Badalov \cite[Theorem~1]{badalov} had proved identification from the behavior of the MMSE at zero, and
Badalov also from equality for all large $s$; by \cite[Theorem~2]{badalovtail}, the last result extends to a second law
with any compact support. We give a proof whose main steps are different (Section~\ref{sec:related}). It also covers
arbitrary infinite sets of values and, for a second law with any compact support, the behavior at zero, and in this
generality the theorem is new. It includes these earlier
identification results, with the hypothesis at zero in the form~\ref{fin4} below, and since our proof is formally verified, they are
now formally verified as well. We know of no previous formal proof of a result of this kind.

\begin{theorem}[Finite support]\label{finite}\lean{finite}
Let $X$ have finite support and let $Y$ have compact support in $\R$. Let
$S\subset(0,\infty)$ be any infinite set. The following are equivalent.
\begin{enumerate}
\item\label{fin1} The laws of $X$ and $Y$ are congruent, that is, they agree up to
translation and reflection.
\item\label{fin2} $M_X(s)=M_Y(s)$ for every $s>0$.
\item\label{fin3} $M_X(s)=M_Y(s)$ for every $s\in S$.
\item\label{fin4} There is a sequence $s_k>0$ tending to zero such that, for every
integer $n\ge0$,
\begin{equation}\label{flatcurve}
 M_X(s_k)-M_Y(s_k)=o(s_k^n)\qquad(k\to\infty).
\end{equation}
\end{enumerate}
\end{theorem}

When \eqref{flatcurve} holds for some sequence $s_k\downarrow0$, we say that $M_X$ and $M_Y$
\emph{agree to infinite order at zero}. Here the same sequence must serve for every $n$,
while nothing is assumed about other values of $s$. Passing from this condition to equality does not
require finite support.

\begin{theorem}[Agreement at zero]\label{propagation}\lean{jagree}
Suppose that each of the laws of $X$ and $Y$ is either compactly supported or a finite
mixture of Gaussian laws on $\R$, where components of variance zero are allowed. If
$M_X$ and $M_Y$ agree to infinite order at zero in this sense, or if they agree on a bounded infinite
subset of $(0,\infty)$, then $M_X(s)=M_Y(s)$ for every $s\ge0$.
\end{theorem}

For laws of this kind the MMSE has an asymptotic expansion in powers of $s$ at zero, but
Theorem~\ref{propagation} does not assume that the series converges. Its conclusion is a
quasi-analyticity property of the differences $M_X-M_Y$, and for finite Gaussian
mixtures it leads to the next theorem.

\begin{figure}[t]
\centering
\begin{tikzpicture}[x=2.92cm,y=1.06cm,
  cell/.style={figlabel,align=center},
  head/.style={figlabel,anchor=base},
  side/.style={figlabel,anchor=east,inner sep=6pt}]
 \newcommand{\casefill}[3]{\fill[#3] (#2,-#1) rectangle ++(1,-1);}
 \casefill{0}{0}{ink!15}\casefill{0}{1}{ink!15}\casefill{3}{3}{rust!22}
 \foreach \r/\c in {0/2,0/3,1/1,1/2,1/3,2/2,2/3}{%
  \node[cell,black!55,font=\normalsize] at (\c+.5,-\r-.5) {?};}
 \foreach \r/\c in {0/0,0/1,0/2,0/3,1/1,1/2,1/3,2/2,2/3,3/3}{%
  \draw[black!35,line width=.5pt] (\c,-\r) rectangle ++(1,-1);}
 \draw[ink,line width=1.1pt] (0,0) rectangle (2,-1);
 \draw[rust,line width=1.1pt] (3,-3) rectangle (4,-4);
 \node[cell,ink] at (.5,-.5) {yes \cite{koide,badalov}\\Theorem~\ref{finite}\enspace\leanmark{finite}};
 \node[cell,ink] at (1.5,-.5) {yes \cite{badalov,badalovtail}\\Theorem~\ref{finite}\enspace\leanmark{finite}};
 \node[cell,rust] at (3.5,-3.5) {no, new\\\hypersetup{linkcolor=rust,urlcolor=rust}Theorem~\ref{main}\enspace\leanmark{main}};
 \foreach \k/\t in {0/finite support,1/compact support,2/all moments finite,3/finite variance}{%
  \node[head] at (\k+.5,.17) {\t};
  \node[side] at (\k,-\k-.5) {\t};}
 \node[figlabel,black!60,anchor=base east] at (0,.17) {law of $X$ $\downarrow$\quad law of $Y$ $\rightarrow$};
\end{tikzpicture}
\caption{Does $M_X=M_Y$ imply that the laws of $X$ and $Y$ are congruent? The answer for four classes of
laws, each contained in the next. For two finitely supported laws it was known \cite{koide,badalov}, and for finite against compact support it
follows from \cite{badalov,badalovtail}; Theorem~\ref{finite} needs less than equality of the two functions. The answers marked \textsf{Lean} are formally verified. A question mark means that our results do not settle the case. Since $X$ and $Y$ can be
interchanged, the cells below the diagonal are omitted.}
\label{fig:cases}
\end{figure}

\begin{theorem}[Gaussian mixtures]\label{mixture}\lean{mixture}
Let the laws of $X$ and $Y$ be finite mixtures of Gaussian laws with positive weights
and nonnegative component variances. Suppose that $M_X$ and $M_Y$ agree to infinite
order at zero or on an infinite subset of $(0,\infty)$. Then the smallest component
variances of the two mixtures coincide, and so do the total weights that the mixtures
assign to that variance. If in addition all components of $X$ have the same variance
$a$, then all components of $Y$ have variance $a$ and the two discrete laws of component
means are congruent. In particular, the laws of $X$ and $Y$ are congruent.
\end{theorem}

When $X$ and $Y$ have finite supports, the proof of Theorem~\ref{finite} also describes
the asymptotic behavior of $M_X-M_Y$ at both ends of the half-line.

\begin{theorem}[Asymptotics of the difference]\label{rates}\lean{rates}
Let $X$ and $Y$ have finite supports and incongruent laws. There are nonzero real
numbers $c_0,c_\infty$, a number $H>0$, and integers $j,k\ge0$, with $k$ zero or odd,
such that
\[
 M_X(s)-M_Y(s)\sim c_0\,s^j\quad(s\downarrow0),\qquad
 M_X(s)-M_Y(s)\sim c_\infty\,s^{-k/2}\e^{-Hs}\quad(s\to\infty).
\]
\end{theorem}

Via \eqref{immse}, our results translate directly into statements about entropy along
the heat flow.

\begin{corollary}\label{entropy}\leantable
The laws of $X$ and $Y$ in Theorem~\ref{main} satisfy $h(X+\sqrt t\,Z)=h(Y+\sqrt t\,Z)$
for every $t>0$. Conversely, let $X$ have finite support and $Y$ compact support, or let
$X$ be a finite mixture of Gaussians with a common variance and $Y$ any finite mixture
of Gaussians. If $h(X+\sqrt t\,Z)=h(Y+\sqrt t\,Z)$ for infinitely many $t>0$, then the
laws of $X$ and $Y$ are congruent.
\end{corollary}

\begin{proof}
The first statement is \eqref{immse}. For the converse put $\Delta=M_X-M_Y$ and
\[
 \delta(t)=h(X+\sqrt t\,Z)-h(Y+\sqrt t\,Z)=\frac12\int_0^{1/t}\Delta(s)\dd s .
\]
Since $\Delta$ is continuous, $\delta'(t)=-\Delta(1/t)/(2t^2)$ for $t>0$. An infinite
set of zeros of $\delta$ contains a strictly monotone sequence. By Rolle's theorem
$\delta'$ vanishes between consecutive terms, so $\Delta$ has infinitely many positive
zeros. Apply Theorem~\ref{finite} or Theorem~\ref{mixture}.
\end{proof}

Figure~\ref{fig:cases} summarizes what our results say about the conjecture. Between finitely
supported laws and laws with heavy tails there remain three natural questions: whether equality of the MMSE
functions implies congruence for any two compactly supported laws, whether it does so for any two
laws with finite moments of all orders, and whether a finitely supported law is determined by its MMSE among
all laws of finite variance. For compactly supported laws, equality is equivalent to agreement to infinite
order at zero by Theorem~\ref{propagation}, so the first question concerns a sequence of polynomial identities
between the moments of $X$ and $Y$. Partial answers are recalled in Section~\ref{sec:related}.

\subsection{Idea of the construction}\label{origin}
\begin{figure}[t]
\centering
\begin{tikzpicture}[x=1cm,y=1cm,
  declare function={
   bump(\x,\s)=exp(-(\x-1.8)*(\x-1.8)/(2*\s*\s));
   fone(\x)=.92*bump(\x,.62)*cos(deg(3.1*(\x-1.62)));
   ftwo(\x)=.92*bump(\x,.64)*sin(deg(7.2*(\x-1.62)));
   fthree(\x)=.92*bump(\x,.66)*cos(deg(14*(\x-1.7)));
   ffour(\x)=.92*bump(\x,.68)*sin(deg(24*(\x-1.7)));},
  wv/.style={line width=1pt,line join=round},
  own/.style={wv,ink}, opp/.style={wv,rust,densely dashed}, sum/.style={wv,black},
  base/.style={black!35,line width=.4pt},
  every plot/.style={domain=0:3.6,samples=180,variable=\x}]
 \foreach \k in {0,1} {
  \fill[black!7] ({4.55*\k+3.6},-1.774)--({4.55*\k+4.55},1.05)--({4.55*\k+4.55},-1.05)--({4.55*\k+3.6},-2.026)--cycle;
  \draw[black!30,line width=.4pt] ({4.55*\k},-2.026) rectangle ({4.55*\k+3.6},-1.774);
  \draw[black!30,line width=.4pt] ({4.55*\k+3.6},-1.774)--({4.55*\k+4.55},1.05) ({4.55*\k+3.6},-2.026)--({4.55*\k+4.55},-1.05);
 }
 \foreach \k in {1,2} {\draw[black!30,line width=.4pt,fill=white] ({4.55*\k},-1.05) rectangle ({4.55*\k+3.6},1.05);}
 \draw[base] (0,0)--(3.6,0) (0,-1.9)--(3.6,-1.9);
 \fill[ink!14] plot (\x,{fone(\x)})--(3.6,0)--(0,0)--cycle;
 \draw[own] plot (\x,{fone(\x)});
 \draw[opp] plot (\x,{-fone(\x)+.12*ftwo(\x)});
 \draw[sum] plot (\x,{-1.9+.12*ftwo(\x)});
 \begin{scope}[xshift=4.55cm]
  \draw[base] (0,0)--(3.6,0) (0,-1.9)--(3.6,-1.9);
  \fill[ink!14] plot (\x,{ftwo(\x)})--(3.6,0)--(0,0)--cycle;
  \draw[own] plot (\x,{ftwo(\x)});
  \draw[opp] plot (\x,{-ftwo(\x)+.12*fthree(\x)});
  \draw[sum] plot (\x,{-1.9+.12*fthree(\x)});
 \end{scope}
 \begin{scope}[xshift=9.1cm]
  \draw[base] (0,0)--(3.6,0) (0,-1.9)--(3.6,-1.9);
  \fill[ink!14] plot[samples=300] (\x,{fthree(\x)})--(3.6,0)--(0,0)--cycle;
  \draw[own] plot[samples=300] (\x,{fthree(\x)});
  \draw[opp] plot[samples=300] (\x,{-fthree(\x)+.12*ffour(\x)});
  \draw[sum] plot[samples=400] (\x,{-1.9+.12*ffour(\x)});
  \node at (4,-1.9) {$\cdots$};
 \end{scope}
 \node[figlabel,anchor=base] at (1.8,1.3) {first step};
 \node[figlabel,anchor=base] at (6.35,1.3) {second step};
 \node[figlabel,anchor=base] at (10.9,1.3) {third step};
 \node[figlabel,anchor=east,align=right] at (-.2,0) {{\color{ink}difference}\\ {\color{rust}new wave}};
 \node[figlabel,anchor=east] at (-.2,-1.9) {their sum};
 \foreach \k in {0,1} {\node[figlabel,anchor=north,black!65] at ({4.55*\k+4.08},-2.05) {enlarged};}
\end{tikzpicture}
\caption{Cancellation of waves (schematic). In each step a new wave (dashed) is almost
opposite to the old difference (solid), so that their sum is small, and the next step starts
from this sum, shown enlarged. In the proof the difference is that of $sM_X(s)$ and $sM_Y(s)$ as
functions of $\log s$, and one step replaces a bound $\e^{-L}$ for a norm of this difference by $\e^{-1000L}$
(Proposition~\ref{onestep}). The small interaction between the groups of atoms is not shown.}
\label{fig:waves}
\end{figure}
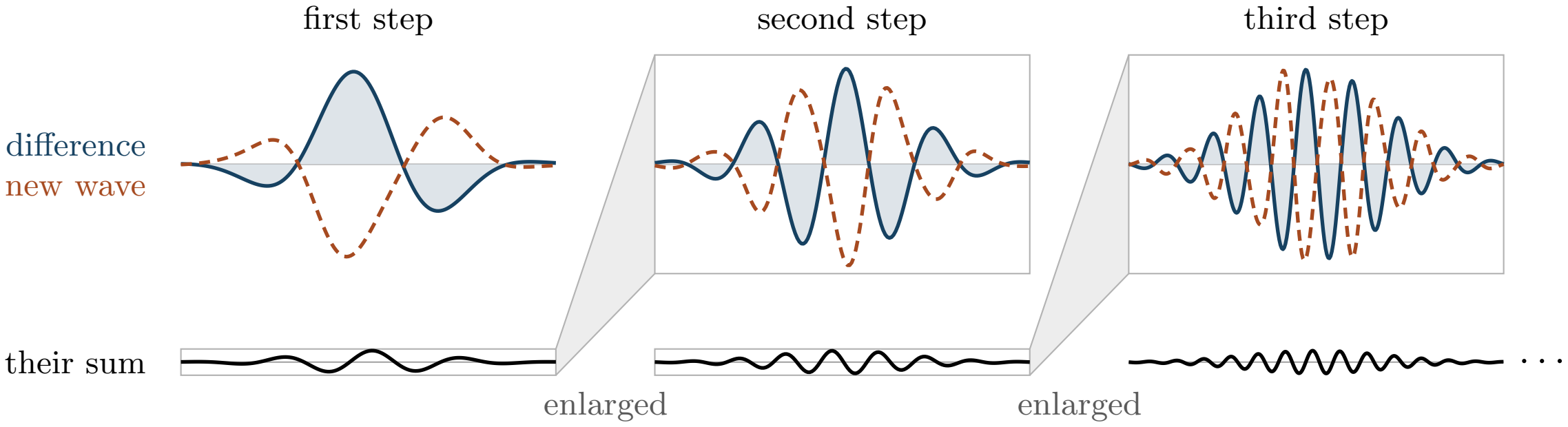

The intuition for the construction comes from geophysics. Seismic waves of small amplitude
superpose when they meet, as all linear waves do, and a wave is canceled by another of
the same shape and opposite sign. We transfer this picture to our setting, where the difference of two MMSE functions, multiplied by $s$ and viewed as a function of
$\log s$, plays the role of the wave. By adding new atoms to the two laws we produce a
second wave that nearly cancels the first, so that only a much smaller wave remains, and this
remainder is reduced in the same way at the next step (Figure~\ref{fig:waves}). In the limit
the two MMSE functions agree, while the two laws are incongruent, because their largest atoms have different masses and are never changed.

The main idea that turns this picture into a proof, to cancel a discrepancy iteratively across scales, comes from
our earlier work on another uniqueness question, about absolute moments. Braverman, Mallows
and Shepp proved that the identities
$\E|X_1+\cdots+X_n|=\sqrt{2n/\pi}$, $n\ge1$, for i.i.d.\ variables $X_i$ characterize the
standard Gaussian among symmetric laws \cite[Theorem~2.1]{bms}, and asked whether the
assumption of symmetry can be dropped \cite[p.~245]{bms}. In \cite{bmsgauss} we showed that
it cannot, by constructing an asymmetric atomic law that satisfies all these identities. That construction compares a single law with the Gaussian and cancels errors with corrections of both signs, while the
mass of every atom stays positive. Without symmetry the characteristic function of this law can take nonreal values, whose
powers oscillate and thus supply both signs.

For the MMSE two new difficulties arise. The first is that neither law can be
Gaussian, so there is no natural fixed law to compare with. We therefore modify both laws, and although all atoms
have positive mass, we obtain waves of either sign by interchanging groups of atoms between the two laws. The
second difficulty is that the MMSE is not linear in the law, so there is no exact superposition, and for
this reason we place the new atoms far from the old ones.

To see how atoms produce waves, we set $s=\e^x$ and work with the \emph{profile}
\[
 b_X(x)=\e^xM_X(\e^x)\qquad(x\in\R).
\]
For a finite positive measure $P$ of mass $|P|>0$ with finite second moment, we let $M_P$ and $b_P$ be $|P|$ times the MMSE function and the
profile of the probability law $P/|P|$. The profile has two elementary properties. First, dilation of $X$ becomes translation of its
profile, since $b_{aX}(x)=b_X(x+2\log a)$ for $a>0$. Second, if a measure consists of
groups of atoms at mutual distance at least $\Lambda$ and $s\Lambda^2$ is large, then the observation almost always reveals which group $X$ belongs to, and
the profile of the measure is close to the sum of the profiles of the groups. In this range profiles of distant groups superpose approximately, like
waves, although the MMSE is not linear. For smaller $s$ the distance between the groups alone no longer guarantees
this, and we use in addition that the groups added to the two laws have the same moments up to a high order.

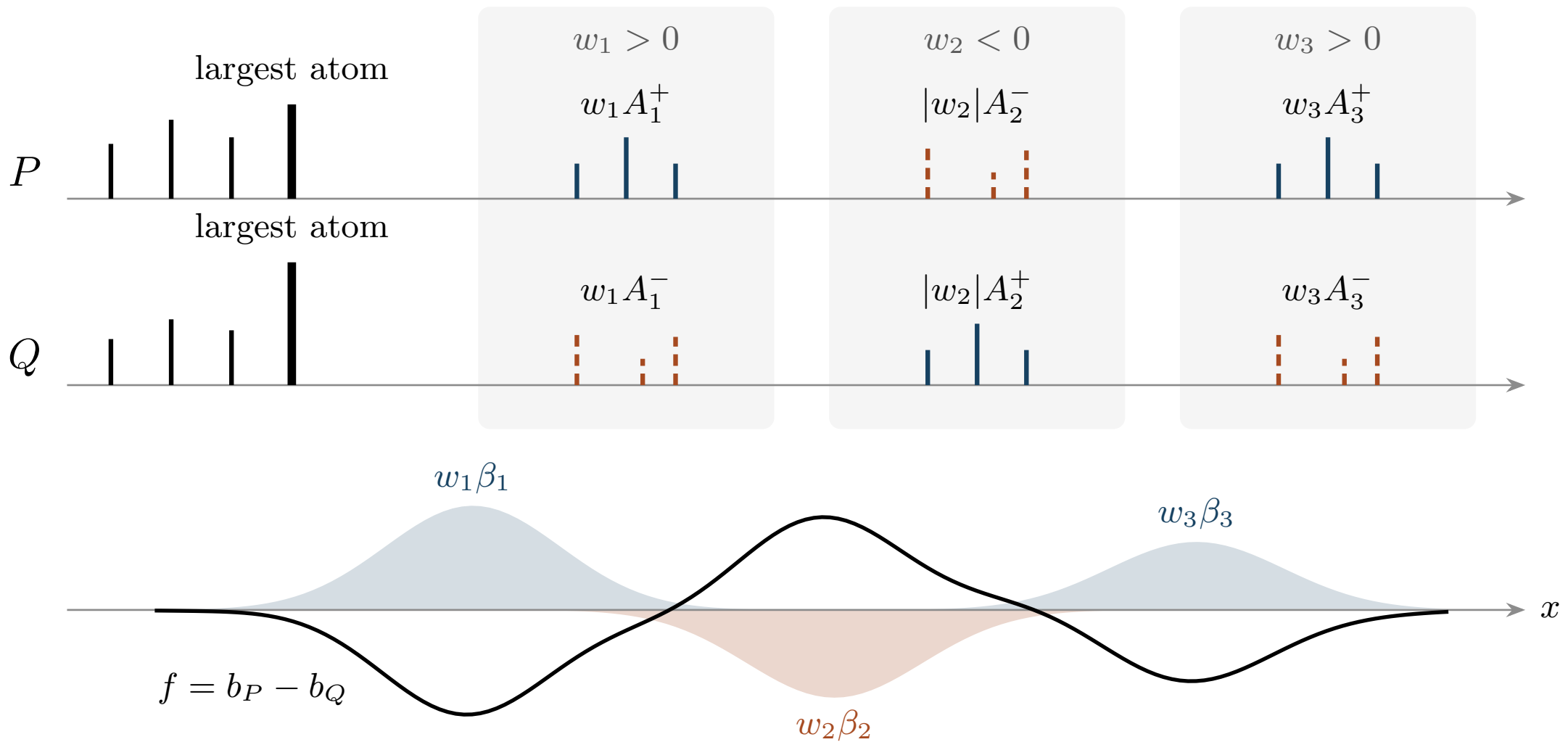
\begin{figure}[t]
\centering
\begin{tikzpicture}[x=1cm,y=1cm,
  declare function={
   g(\u)=exp(-\u*\u/2);
   one(\x)=.95*g((\x-2.3)/.8); two(\x)=-.8*g((\x-5.6)/.8); three(\x)=.62*g((\x-8.9)/.8);
   err(\x)=.07*sin(deg(2.7*\x))*exp(-(\x-5.6)^2/14);},
  atom/.style={line width=1.2pt},
  plus/.style={atom,ink}, minus/.style={atom,rust,densely dashed}]
 \newcommand{\groupplus}[2]{%
  \foreach \d/\h in {-.45/.32,0/.56,.45/.32} \draw[#2] (#1+\d,0)--++(0,\h);}
 \newcommand{\groupminus}[2]{%
  \foreach \d/\h in {-.45/.52,.15/.24,.45/.44} \draw[#2] (#1+\d,0)--++(0,\h);}
 \foreach \x/\w in {3.7/$w_1>0$,6.9/$w_2<0$,10.1/$w_3>0$}{
  \fill[black!4,rounded corners=3pt] (\x-1.35,-.1) rectangle (\x+1.35,3.75);
  \node[figlabel,black!65] at (\x,3.45) {\w};}
 \foreach \y/\name in {2/P,.3/Q}{
  \draw[axis] (-1.4,\y)--(11.9,\y);
  \node[left] at (-1.5,\y+.25) {$\name$};}
 \begin{scope}[yshift=2cm]
  \foreach \x/\h in {-1/.5,-.45/.72,.1/.56} \draw[atom] (\x,0)--++(0,\h);
  \draw[line width=2.2pt] (.65,0)--++(0,.86) node[above,figlabel]{largest atom};
  \groupplus{3.7}{plus}\groupminus{6.9}{minus}\groupplus{10.1}{plus}
  \node[figlabel,above] at (3.7,.56) {$w_1A_1^+$};
  \node[figlabel,above] at (6.9,.56) {$|w_2|A_2^-$};
  \node[figlabel,above] at (10.1,.56) {$w_3A_3^+$};
 \end{scope}
 \begin{scope}[yshift=.3cm]
  \foreach \x/\h in {-1/.42,-.45/.6,.1/.5} \draw[atom] (\x,0)--++(0,\h);
  \draw[line width=2.2pt] (.65,0)--++(0,1.12) node[above,figlabel]{largest atom};
  \groupminus{3.7}{minus}\groupplus{6.9}{plus}\groupminus{10.1}{minus}
  \node[figlabel,above] at (3.7,.56) {$w_1A_1^-$};
  \node[figlabel,above] at (6.9,.56) {$|w_2|A_2^+$};
  \node[figlabel,above] at (10.1,.56) {$w_3A_3^-$};
 \end{scope}
 \begin{scope}[yshift=-1.75cm]
  \fill[ink!18] plot[domain=-.6:11.2,samples=140,variable=\x] (\x,{one(\x)})--cycle;
  \fill[rust!22] plot[domain=-.6:11.2,samples=140,variable=\x] (\x,{two(\x)})--cycle;
  \fill[ink!18] plot[domain=-.6:11.2,samples=140,variable=\x] (\x,{three(\x)})--cycle;
  \draw[axis] (-1.4,0)--(11.9,0) node[right,figlabel,black]{$x$};
  \draw[line width=1pt] plot[domain=-.6:11.2,samples=160,variable=\x]
   (\x,{-one(\x)-two(\x)-three(\x)+err(\x)});
  \node[figlabel,ink,above] at (2.3,.93) {$w_1\beta_1$};
  \node[figlabel,rust,below] at (5.6,-.78) {$w_2\beta_2$};
  \node[figlabel,ink,above] at (8.9,.6) {$w_3\beta_3$};
  \node[figlabel,anchor=east] at (1.3,-.72) {$f=b_P-b_Q$};
 \end{scope}
\end{tikzpicture}
\caption{One step of the construction (schematic, without the conditions on the moments). Above, dilated and translated copies of
$|w_i|A_i^+$ and $|w_i|A_i^-$ are added to $P$ and $Q$, respectively, if $w_i>0$, and they are
interchanged if $w_i<0$, so that all masses are positive. The largest atoms do not change. Below, the shaded contributions
$w_i\beta_i$ to $b_P-b_Q$, where
$\beta_i=(b_{A_i^+}-b_{A_i^-})(\,\cdot-v_i)$, have both signs. Together they nearly cancel the old
difference $f$.}
\label{fig:swap}
\end{figure}

One step of the construction is as follows. Suppose that the largest atoms of $P$ and
$Q$ have different masses and that the profiles differ by a small function $f=b_P-b_Q$. Given two
auxiliary laws $A^+$ and $A^-$, add to $P$ a dilated copy of $A^+$ of mass $w$, placed far from the existing atoms, and
add to $Q$ a copy of $A^-$ of the same mass, dilated and placed in the same way. This adds to $f$
approximately the wave
\[
 w\,(b_{A^+}-b_{A^-})(\,\cdot-v),
\]
where $v$ is determined by the dilation. Interchanging the two copies reverses its sign
(Figure~\ref{fig:swap}). Dilation thus moves a wave, the mass $w$ sets its size, and the
interchange sets its sign, so that by adding positive measures to $P$ and $Q$ we can change $f$ by approximately any finite
linear combination of translates of $b_{A^+}-b_{A^-}$ with real coefficients. If such a
combination approximates $-f$, then the profiles of the enlarged measures are much closer
than those of $P$ and $Q$, while the largest atoms remain unchanged because all the new atoms
are small. Repeating this procedure at a
sequence of scales yields, in the limit, two measures whose profiles agree and whose
largest atoms still have different masses.

It remains to find pairs $A^\pm$ whose waves can cancel an arbitrary small $f$. For this we
compare Fourier transforms in the variable $x$, and we write $\wt f$ for the Fourier
transform of $f$. Translates of one wave can cancel $\wt f$ only near the frequencies where
the transform of this wave is not too small, and the smaller that transform is, the more mass
is needed. For the iteration to succeed, each step should replace the bound for the discrepancy by a large power of it, at a small cost in
mass and with new atoms whose masses are not smaller than a fixed power of the new bound.

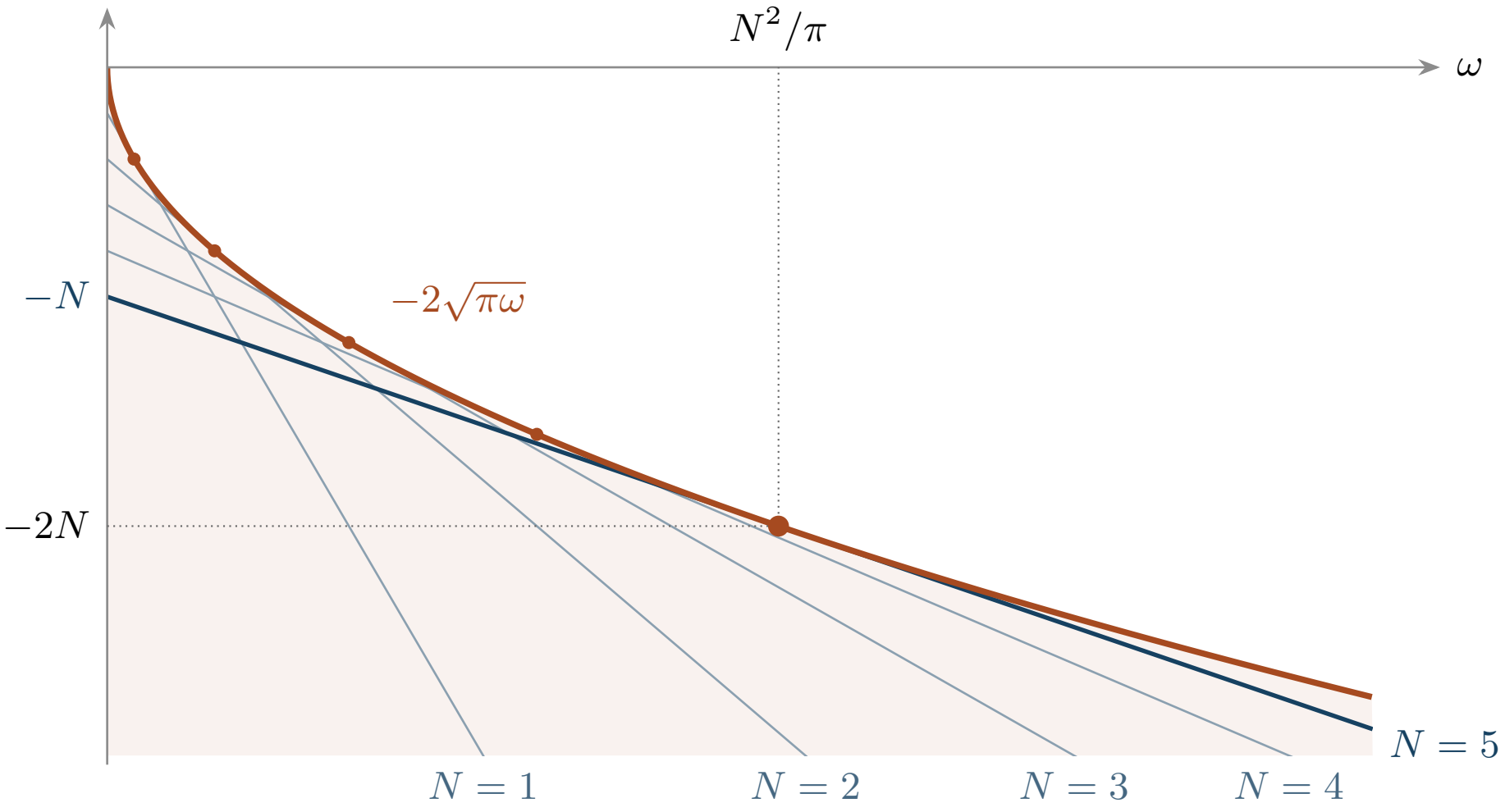
\begin{figure}[t]
\centering
\begin{tikzpicture}[x=.68cm,y=.37cm]
 \begin{scope}
  \clip (0,-15) rectangle (15,.3);
  \fill[rust!7] (0,-15)--(0,0)--plot[domain=0:3.873,samples=90,variable=\u]
   ({\u*\u},{-2*sqrt(3.14159)*\u})--(15,-15)--cycle;
  \foreach \N in {1,2,3,4}
   \draw[ink!50,line width=.5pt] (0,-\N)--(15,{-\N-3.14159*15/\N});
  \draw[ink,line width=1pt] (0,-5)--(15,{-5-3.14159*15/5});
  \draw[rust,line width=1.4pt] plot[domain=0:3.873,samples=90,variable=\u]
   ({\u*\u},{-2*sqrt(3.14159)*\u});
 \end{scope}
 \draw[axis] (0,0)--(15.8,0) node[right,figlabel,black]{$\omega$};
 \draw[axis] (0,-15.2)--(0,1.3);
 \foreach \N/\x in {1/4.456,2/8.276,3/11.459,4/14.006}
  \node[below,figlabel,ink!80] at (\x,-15) {$N=\N$};
 \node[right,figlabel,ink] at (15,-14.75) {$N=5$};
 \node[left,figlabel,ink] at (0,-5) {$-N$};
 \foreach \N in {1,2,3,4} \fill[rust] ({\N*\N/3.14159},{-2*\N}) circle (1.5pt);
 \draw[densely dotted,black!60] (0,-10)--({25/3.14159},-10)--({25/3.14159},0);
 \fill[rust] ({25/3.14159},-10) circle (2.4pt);
 \node[above,figlabel] at ({25/3.14159},0) {$N^2/\pi$};
 \node[left,figlabel] at (0,-10) {$-2N$};
 \node[figlabel,rust,anchor=south west] at (3.15,-5.9) {$-2\sqrt{\pi\omega}$};
\end{tikzpicture}
\caption{The leading exponent $-N-\pi\omega/N$ of the bound for $N=1,\dots,5$, without the lower-order
terms, and the upper envelope over all $N>0$. The line with parameter $N$, drawn darker for $N=5$, touches the
envelope at $\omega=N^2/\pi$, where both equal $-2N$. For the pairs of measures
constructed in Section~\ref{packets}, with a rare atom of mass comparable to $\e^{-N}$, the Fourier transform of the difference of
profiles attains the corresponding bound $\e^{-2N}$, up to powers of $N$, at frequencies near $N^2/\pi$.}
\label{fig:envelope}
\end{figure}

How large the transform can be is governed by the analyticity of the profile. Let $P$ be a
finitely supported measure of mass at most two whose atoms all have mass at least $\e^{-\kappa}$.
Then $M_P$ extends holomorphically to the sector $|\arg s|\le\pi/(\kappa+O(\log\kappa))$, because in that sector
the Gaussian terms in the density of the observation cannot cancel. In the variable $x=\log s$, the profile
$b_P$ is therefore holomorphic in a strip of half-width about $\pi/\kappa$. In Section~\ref{packets} we construct pairs of
such measures, with $\kappa=N+O(1)$, that differ by a perturbation of mass comparable to $\e^{-N}$. The Fourier transform of the difference of their profiles
has size at most about
\[
 \exp\Big(-N-\frac{\pi|\omega|}{N}\Big)
\]
at frequency $\omega$. As $N$ varies, this quantity is largest at
$N=\sqrt{\pi|\omega|}$, where it equals $\exp(-2\sqrt{\pi|\omega|})$
(Figure~\ref{fig:envelope}). We are thus led to measure profiles in the norm
\[
 \|f\|_\G=\sup_{\omega\in\R}\e^{2\sqrt{\pi|\omega|}}\,|\wt f(\omega)|,
\]
and to look for pairs $A^+,A^-$ whose profile
difference attains this critical rate at a given frequency. When we estimate this
norm from pointwise bounds on a strip of half-width $\pi/\kappa$, we lose a factor
$\e^\kappa$, up to powers of $\kappa$. To compensate for this loss, we choose the two
measures of each pair with the same moments up to a high order, which makes the
difference of their profiles very small at low signal-to-noise ratio.

The central estimate of the paper, Lemma~\ref{nonvanish}, states that a \emph{rare atom}
attains the critical rate. Take equal masses $p$ at $-1$ and $1$, together with other sites needed
to match moments, and insert at $0$ an atom of mass $2p\,\e^{-N}$. If we ignore the other sites, an observation at $0$ is more likely to come from one of the sites $\pm1$ when
$s<2N$, and from the new atom when $s>2N$. The transition between these regimes is described by the logistic function
\[
 \frac1{1+\e^{s/2-N}} ,
\]
whose poles nearest to the real axis lie at $2N\pm2\pi\ii$. In the variable $s=\e^x$,
the Fourier transform of the profile is a Mellin transform. For the logistic function and a frequency $\omega>0$, moving the
contour of integration below the real axis crosses the pole $2N-2\pi\ii$, where the factor $s^{-\ii\omega}$ of the Mellin
transform has modulus
\[
 |(2N-2\pi\ii)^{-\ii\omega}|=\e^{-\omega\arctan(\pi/N)}\approx\e^{-\pi\omega/N}.
\]
The mass of the rare atom thus selects the frequency: an atom of mass comparable to
$\e^{-N}$ produces waves that can cancel $\wt f$ near $\pm N^2/\pi$, and by varying $N$ we
reach all high frequencies, while for bounded frequencies we combine two such waves (Lemma~\ref{nonvanish}\ref{nv2}).

The logistic function describes what we infer from an observation near $0$, and to obtain the
profile we average over all observations. This averaging introduces strong cancellation, but after a deformation of the
contour of integration the leading term survives. Since we use the resulting lower bound to
invert the transform locally and to bound the dilations that occur, we need it on complex
rectangles and not only at real frequencies.

\subsection{Idea of the identification}\label{identidea}
\begin{figure}[t]
\centering
\begin{tikzpicture}[x=1cm,y=1cm]
 \foreach \c in {0,1,2} \fill[black!5,rounded corners=2pt] (\c*5.2-2.05,-2.95) rectangle (\c*5.2+2.05,4.0);
 \node[figlabel,minimum height=4mm] (a) at (0,4.3) {small $s>0$};
 \node[figlabel,minimum height=4mm] (b) at (5.2,4.3) {small $s\ne0$};
 \node[figlabel,minimum height=4mm] (c) at (10.4,4.3) {$s=-t$, \ $t\to+\infty$};
 \draw[-{Stealth[length=4.5pt]},black!65,line width=.5pt] (a.east)--(b.west) node[midway,yshift=7pt,figlabel,black!75]{\strut primitive in $z$};
 \draw[-{Stealth[length=4.5pt]},black!65,line width=.5pt] (b.east)--(c.west) node[midway,yshift=7pt,figlabel,black!75]{\strut continuation in $s$};
 \foreach \c/\s/\h in {0/1.5/3.6,1/0/3.6,2/-9/.05} {
  \begin{scope}[shift={(\c*5.2,2.3)}]
   \draw[axis] (-1.65,0)--(1.72,0) node[above,figlabel,black,inner sep=2pt,xshift=-3pt]{$x$};
   \foreach \x/\m in {-.5/.3,.1/.2,.6/.2}
    \draw[ink,line width=1.3pt] (1.25*\x,0)--(1.25*\x,{\h*\m*exp(-\s*\x*\x/2)});
   \foreach \x/\m in {-1/.24,1/.06}
    \draw[rust,line width=1.9pt] (1.25*\x,0)--(1.25*\x,{\h*\m*exp(-\s*\x*\x/2)});
  \end{scope}}
 \node[figlabel,rust] at (10.4,3.62) {extreme sites};
 \foreach \c in {0,1,2} {
  \begin{scope}[shift={(\c*5.2,-.95)}]
   \draw[axis] (-1.65,0)--(1.72,0); \draw[axis] (0,-.85)--(0,2.45) node[right,figlabel,black,inner sep=2pt,yshift=-3pt]{$z$};
  \end{scope}}
 \begin{scope}[shift={(0,-.95)}]
  \fill[ink!18] plot[domain=-1.3:1.3,samples=60] (\x,{.42*exp(-\x*\x/.16)})--(1.3,0)--(-1.3,0)--cycle;
  \draw[ink,line width=1.6pt] (-1.55,0)--(1.5,0);
  \foreach \x/\y in {.55/.62,-.55/.62,.3/1.38,-.3/1.38,.55/-.62,-.55/-.62} {\figcross{\x,\y}}
 \end{scope}
 \begin{scope}[shift={(5.2,-.95)}]
  \draw[curve,line width=1.6pt] (0,1.08) circle (.92);
  \foreach \x/\y in {.55/.62,-.55/.62,.3/1.38,-.3/1.38,.55/-.62,-.55/-.62} {\figcross{\x,\y}}
 \end{scope}
 \begin{scope}[shift={(10.4,-.95)}]
  \draw[curve,line width=1.6pt] (0,1.08) circle (.92);
  \foreach \x/\y in {-.22/.5,.22/1.5,-.22/1.5,.22/-.5,-.22/-.5} {\figcross{\x,\y}}
  \figcross[rust,line width=1.5pt]{.22,.5}
  \node[rust,figlabel,right,inner sep=4pt] at (.22,.5) {$w$};
 \end{scope}
 \node[figlabel] at (0,-2.1) {integral over the line:};
 \node[figlabel] at (0,-2.58) {$M_A-M_B=o(s^n)$ for all $n$};
 \node[figlabel] at (5.2,-2.1) {integral over the circle};
 \node[figlabel] at (5.2,-2.58) {is exactly zero};
 \node[figlabel,rust] at (10.4,-2.1) {the pole at $w$ shows};
 \node[figlabel] at (10.4,-2.58) {the outermost difference};
\end{tikzpicture}
\caption{The idea of the identification of two finitely supported laws $A$ and $B$ (schematic). Above, the numbers
$p_A(x)\e^{-sx^2/2}$, each panel on its own scale. Below, the path of integration in the $z$-plane, with
crosses at zeros of the denominators. For $s>0$ the integral over the real line is $M_A-M_B$ up to a positive factor, but for $s<0$ it diverges in general. If $M_A$ and $M_B$
agree to infinite order at zero, then the integral over the circle
vanishes for small $s\ne0$, and hence for all $s<0$, because no zero crosses the circle. As $s\to-\infty$ the
two extreme sites dominate.}
\label{fig:identidea}
\end{figure}
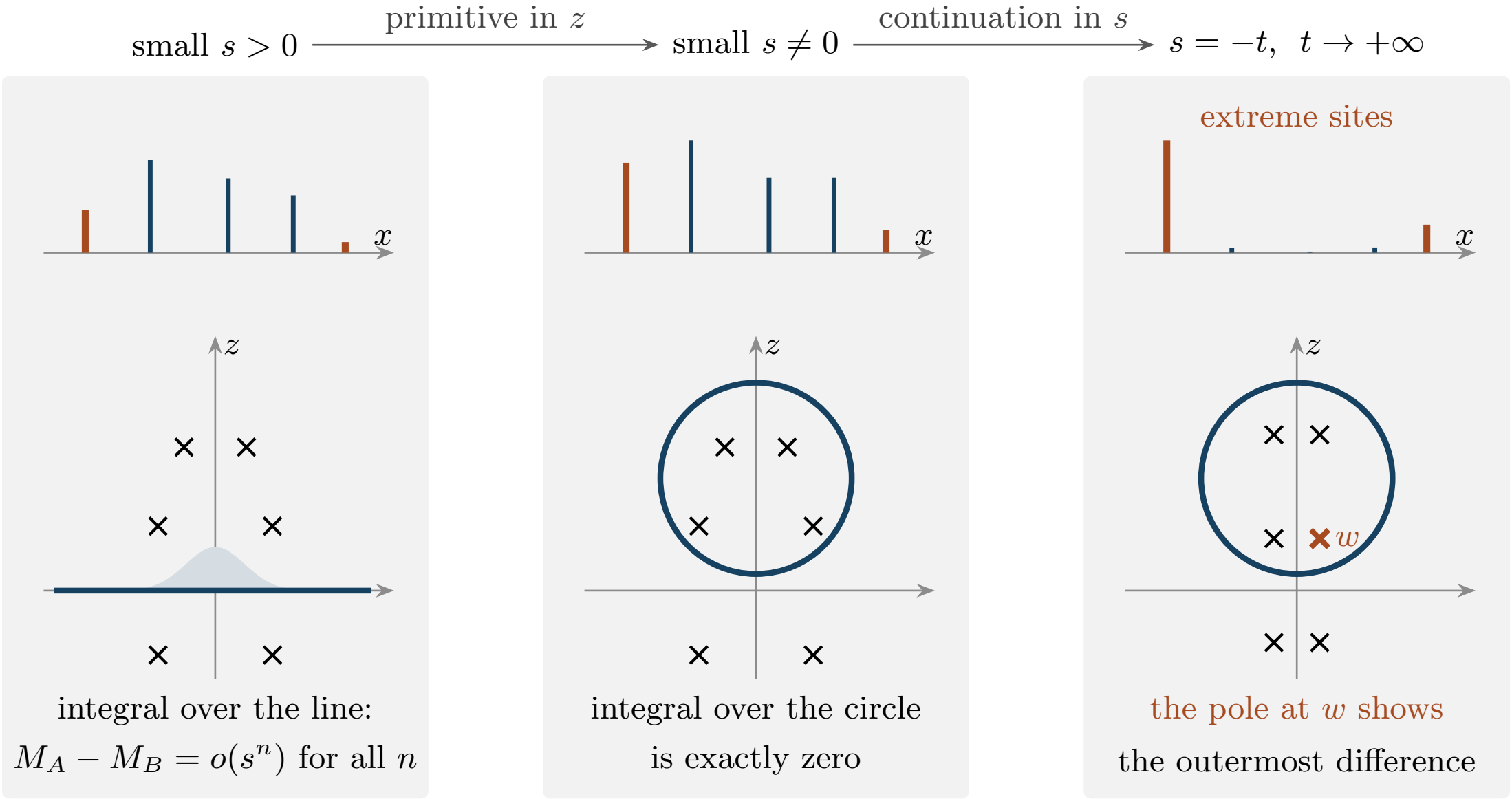

To prove the identification theorems, we pass to negative values of $s$, that is, to negative
times $1/s$ of the heat flow. The MMSE itself is in general not analytic at zero \cite{zhang} and cannot be continued in this way, but the
integrand in a formula for it can. For a finitely supported law $A$ with masses $p_A(x)$, put
$P_{A,0}(s,z)=\sum_xp_A(x)\e^{xz-sx^2/2}$. Then $M_A(s)$ is a Gaussian average, with
variance $s$ in the variable $z$, of a rational expression in $P_{A,0}$ and its
$z$-derivatives. This average makes no sense for $s<0$, but the integrand is jointly analytic near $s=0$. Given two finitely supported laws, let $F$ be
twice the even part in $z$ of the difference of their integrands. We
show in Lemma~\ref{period} that, if the two MMSE functions agree to infinite order at zero,
then the integral of
\[
 \e^{-z^2/(2s)}F(s,z)
\]
over suitable circles in the $z$-plane is exactly zero for small $s\ne0$. Indeed, the
agreement removes every obstruction to finding a primitive in $z$ of the form
$\e^{-z^2/(2s)}$ times a power series in $s$, and we show that this series converges.
Unlike the real-line average, such a circle integral can be continued along $s=-t$ to
$t=+\infty$. Leaving aside point masses, we may translate each law so that its two extreme sites are opposite. As $t\to+\infty$, the terms
$p_A(x)\e^{xz+tx^2/2}$ of these two sites dominate all others on the circle. After normalization the integrand has a limit, and a pole of this limit
at one complex zero of the sum of the two terms detects the outermost difference between the two laws
(Figure~\ref{fig:identidea}).

The same primitive on an interval $[-R,R]$ in place of a circle, combined with the
maximum principle on a disc whose radius does not depend on $R$, gives
Theorem~\ref{propagation}. For Theorem~\ref{finite}, it remains to show that the MMSE functions of two incongruent laws, one with finite and the
other with compact support, cannot agree at a sequence of points tending to infinity. A law with infinite compact support has arbitrarily close points in its
support, and therefore its MMSE decays too slowly to match that of a finitely supported law. For two incongruent laws of finite support we expand
the difference in exponentials with a remainder controlled uniformly in the order of the expansion, which
gives Theorem~\ref{rates} and leaves only finitely many zeros. For Theorem~\ref{mixture} we
remove the largest common Gaussian factor of the two mixtures, and the limit of $s$ times the
MMSE as $s\to\infty$ then determines the total mass of the atoms that remain.

\subsection{Related results}\label{sec:related}
For two finitely supported laws, Koide \cite[Theorem~4.5]{koide} proves identification
from the right derivatives of the MMSE at zero, of which finitely many suffice when the numbers of atoms are bounded
\cite[Theorem~7.2]{koide} (see Remark~\ref{orderbound}). Badalov \cite[Theorem~1]{badalov}
proves identification from the expansion at zero or from equality for all sufficiently large $s$. Following Zhang \cite{zhang}, both use a
Borel transform to pass from the expansion at zero to weighted residues, continue these residues to
negative $s$, where the extreme sites dominate, and then follow zeros that move with $s$ and apply
a uniqueness property of the heat equation. Our proof shares with theirs the
singular part of the integrand, the vanishing of weighted contour integrals and the passage to negative $s$, and the choice of the circle in
Lemma~\ref{circle} has a counterpart in \cite{badalov}. Its two main steps are different. In place of the Borel transform we use a convergent primitive in $z$, which shows directly that the
integrals over fixed circles vanish (Lemma~\ref{period}). In place of moving zeros we use the pole at one
fixed zero, which detects the outermost difference between the two laws (Lemma~\ref{test}). The primitive
is also available for compactly supported laws and for Gaussian mixtures, and this leads to Theorem~\ref{propagation}.

Badalov also shows that if $M_X=M_Y$ on a half-line $[s_0,\infty)$, where $X$ has finite support with minimum gap $d$ and $Y$
is square-integrable, then the support of $Y$ has gaps at least $d$ \cite[Theorem~2]{badalovtail}. If $Y$ has compact
support, then its support is therefore finite, and the laws are congruent by \cite[Theorem~1]{badalov}. Theorem~\ref{finite}
needs equality only on an arbitrary infinite set, for example along a sequence tending to infinity, or
agreement to infinite order at zero.

For laws with $\E\e^{\beta X^2}<\infty$ for some $\beta>0$, in particular for compactly supported laws,
Koide \cite[Theorem~3.3]{koide} proves identification if both centered laws are symmetric or if one moment generating function has only imaginary
zeros. Badalov treats uniform laws on arithmetic progressions against bounded competitors
\cite[Theorem~6]{badalovfinite}, as well as two-point laws and uniform laws on progressions against square-integrable competitors \cite[Theorem~1]{badalovtail}. In the
moment-determinate setting, Ledoux \cite{ledoux} expresses the derivatives of the MMSE
through conditional cumulants and obtains identification among centered
moment-determinate laws with nonnegative cumulants. Mansanarez, Poly and Swan \cite{mps}
refine these formulas and treat symmetric moment-determinate laws under further
conditions on the cumulants, including the Rademacher and uniform laws. Yamana
\cite[Theorem~1.1(b)]{yamana} shows that Poisson, gamma and negative binomial laws are
identified up to congruence among laws with all moments finite. None of these results
conflicts with Theorem~\ref{main}, because the laws constructed there have infinite moments of
high order (Remark~\ref{highmoments}).

For Gaussian mixtures, Koide \cite[Theorems~5.1, 6.1 and~6.2]{koide} obtains
identification from the derivatives at zero when each mixture has a common component
variance, when each has a unique component of maximal variance, or when the
variance--mean pairs of each are collinear. In the first of these cases, Theorem~\ref{mixture} imposes
the assumption on only one of the two laws; it does not cover the other two cases.

Zhang \cite{zhang} proves that, for laws with $\E\e^{\beta X^2}<\infty$ for some $\beta>0$, the MMSE function is
analytic at zero only if the law is Gaussian or a point mass.
Other questions concern the shape of the entropy of a single law along the heat flow, on the line or in higher
dimension. Recent counterexamples are due to Gu and Sellke \cite{gs}, on the signs of its derivatives, and to
Zou, Fan, Gao and Wang \cite{hex}, on the log-convexity of the Fisher information in dimension two.

The first version of this article \cite{preprint} contains further results on finite
sampling, among them the sharp number of values of the MMSE that identify laws with at
most three atoms; we do not reproduce them here.

\subsection{Organization and conventions}
\begin{figure}[t]
\centering
\begin{tikzpicture}[x=1cm,y=1cm,
  box/.style={draw=ink!60,rounded corners=2pt,align=center,figlabel,fill=white,
   minimum width=2.72cm,minimum height=1.36cm,inner sep=2pt},
  goal/.style={box,fill=ink!13},
  to/.style={-{Stealth[length=4.5pt]},black!65,line width=.6pt,rounded corners=4pt},
  head/.style={font=\footnotesize\itshape,rotate=90}]
 \newcommand{\mapbox}[6]{
  \node[#1] (#2) at (#3) {Section~\ref{#4}\\[1pt]#5\\[1pt]#6};}
 \mapbox{box}{a}{0,0}{estimates}{Risk in sectors}{Results~\ref{denominators}--\ref{shift}}
 \mapbox{box}{b}{3.12,0}{packets}{A rare atom}{Lemma~\ref{upper}}
 \mapbox{box}{c}{6.24,0}{residue}{Lower bound}{Lemma~\ref{nonvanish}\ref{nv1}}
 \mapbox{box}{d}{9.36,0}{approximation}{Approximation}{Proposition~\ref{synthesis}}
 \mapbox{goal}{e}{12.48,0}{iteration}{Iteration}{Theorem~\ref{main}}
 \foreach \u/\v in {a/b,b/c,c/d,d/e} \draw[to] (\u)--(\v);
 \draw[to] (b.north)--++(0,.3)-|(d.north);
 \draw[to] (a.north)--++(0,.58)-|(e.north);
 \node[head] at (-1.65,0) {Counterexample};
 \begin{scope}[yshift=-2.5cm]
  \mapbox{box}{f}{0,0}{contoursec}{Circle integrals}{Lemma~\ref{period}}
  \mapbox{box}{g}{3.12,0}{reconstruction}{Two finite laws}{Proposition~\ref{finitefinite}}
  \mapbox{goal}{h}{6.24,0}{highsec}{Large $s$}{Theorem~\ref{rates}}
  \mapbox{goal}{k}{9.36,0}{transfersec}{Transfer}{Theorems~\ref{finite}, \ref{propagation}}
  \mapbox{goal}{l}{12.48,0}{mixproof}{Mixtures}{Theorem~\ref{mixture}}
  \foreach \u/\v in {f/g,g/h,h/k,k/l} \draw[to] (\u)--(\v);
  \draw[to] (g.south)--++(0,-.3)-|([xshift=-3mm]k.south);
  \draw[to] (f.south)--++(0,-.58)-|([xshift=3mm]k.south);
  \node[head] at (-1.65,0) {Identification};
 \end{scope}
\end{tikzpicture}
\caption{The main dependencies between the sections. The first row contains the counterexample and the second
the identification theorems. Shaded sections prove results stated in the
introduction. Section~\ref{highsec} also uses the analyticity of the MMSE (Lemma~\ref{analytic}),
which is proved in Section~\ref{transfersec}.}
\label{fig:map}
\end{figure}
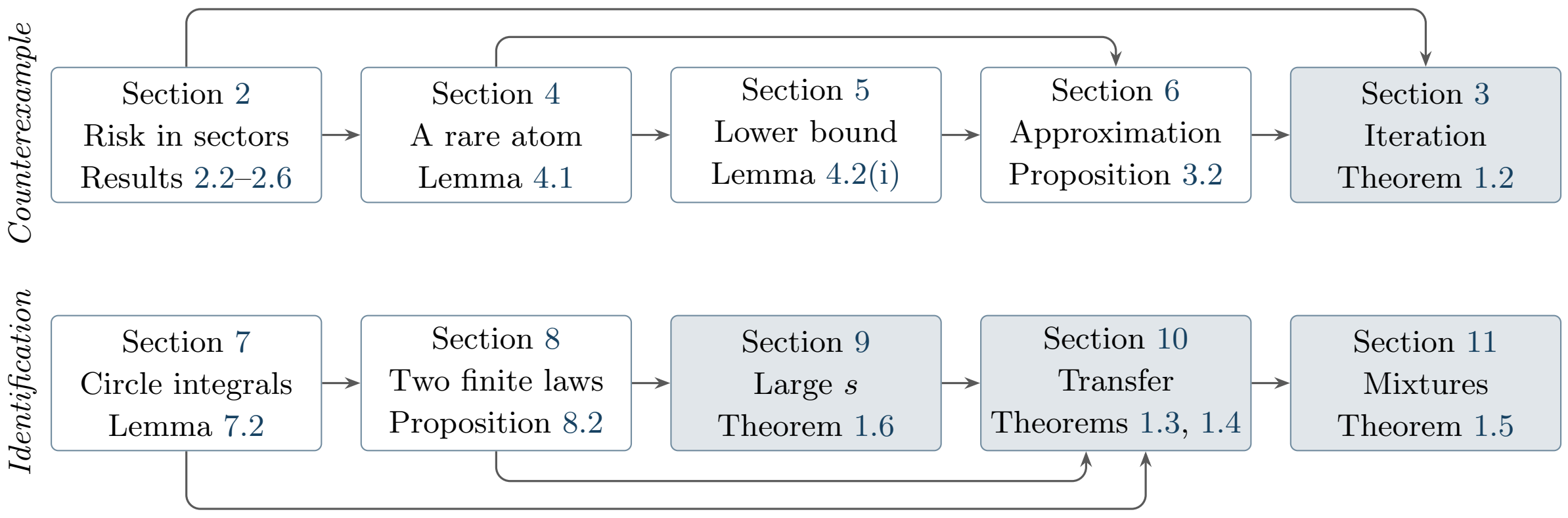

Sections~\ref{estimates}--\ref{approximation} construct the counterexample and prove
Theorem~\ref{main}. After the analytic estimates in Section~\ref{estimates}, where the MMSE is
extended to positive measures and complex $s$, Section~\ref{iteration} states the
approximation result, Proposition~\ref{synthesis}, and deduces the theorem from it.
Sections~\ref{packets}--\ref{residue} study the response to a rare atom, which is used in
Section~\ref{approximation} to prove Proposition~\ref{synthesis}.
Sections~\ref{contoursec}--\ref{mixproof} contain the identification theorems and, apart
from Lemma~\ref{elementary}\ref{el4} and the identity \eqref{heat}, can be read
independently of the construction. Finally, Section~\ref{formal} describes the formal verification. Figure~\ref{fig:map} shows how the sections
depend on one another.

Throughout the paper we write $\N=\{0,1,2,\ldots\}$, $\phi$ for the standard Gaussian
density, and $\delta_x$ for the unit mass at $x$. For a signed measure $\nu$ we set
$\|\nu\|_\TV=|\nu|(\R)$, so that the total variation distance between two probability
measures $P$ and $Q$ is $\frac12\|P-Q\|_\TV$. Powers and logarithms of complex numbers
are principal unless stated otherwise. The letters $C,c$ denote positive constants whose
values may change from line to line; in Sections~\ref{estimates}--\ref{approximation}
they may depend on the integer $m$ fixed in Section~\ref{iteration}, but not on the
measures under consideration.

\section{Risks of positive measures in complex sectors}\label{estimates}

\subsection{Positive measures and their profiles}
It is convenient to work with positive measures that are not normalized. For a nonzero
finite positive measure $P$ on $\R$ with finite second moment let $|P|$ be its mass and
put
\[
 M_P=|P|\,M_{P/|P|},\qquad B_P(s)=sM_P(s)\quad(s\ge0),\qquad
 b_P(x)=B_P(\e^x)\quad(x\in\R).
\]
Here $M_{P/|P|}$ is the MMSE of a random variable with law $P/|P|$. We call $B_P$ the
\emph{risk} and $b_P$ the \emph{profile} of $P$. For $s>0$ we divide the observation in
\eqref{mmsedef} by $\sqrt s$ and use $y=X+Z/\sqrt s$. For complex $s$ with $\re s>0$ set
\begin{align*}
 D_P(s,y)&=\int \e^{-s(y-u)^2/2}\dd P(u),\\
 m_P(s,y)&=D_P(s,y)^{-1}\int u\,\e^{-s(y-u)^2/2}\dd P(u),\\
 R_P(s,y)&=\int (u-m_P(s,y))^2\,\e^{-s(y-u)^2/2}\dd P(u)
\end{align*}
wherever the integrals converge and $D_P(s,y)\ne0$. The square in $R_P$ is the algebraic
square, without modulus. Expanding it gives
\begin{equation}\label{algebraic}
 R_P=\int(u-a)^2\e^{-s(y-u)^2/2}\dd P(u)
 -\frac1{D_P}\Big(\int(u-a)\e^{-s(y-u)^2/2}\dd P(u)\Big)^2
 \qquad(a\in\C).
\end{equation}
For real $s>0$ and $X$ with law $P/|P|$, the observation $y$ has density
$\sqrt{s/(2\pi)}\,D_P(s,y)/|P|$, and the conditional mean and variance of $X$ given $y$
are $m_P(s,y)$ and $R_P/D_P$. Therefore
\begin{equation}\label{risk}
 B_P(s)=\frac{s^{3/2}}{\sqrt{2\pi}}\int_\R R_P(s,y)\dd y .
\end{equation}

\begin{lemma}\label{elementary}\leantable
Let $P,P'$ be nonzero finite positive measures with finite second moments.
\begin{enumerate}
\item\label{el1} Let $w>0$, $c,v\in\R$, and let $P''$ be the image of $wP$ under
$u\mapsto c+\e^{-v/2}u$. Then
\begin{equation}\label{copy}
 b_{P''}(x)=w\,b_P(x-v)\qquad(x\in\R).
\end{equation}
\item\label{el2} For $s>0$ one has $0\le B_P(s)\le|P|$ and
$R_{P+P'}(s,\cdot)\ge R_P(s,\cdot)+R_{P'}(s,\cdot)$. In particular $B_P\le B_{P'}$ on
$(0,\infty)$ if $P\le P'$.
\item\label{el3} If $P_k$ increases to $P$ as $k\to\infty$, then $B_{P_k}(s)\to B_P(s)$
for every $s>0$.
\item\label{el4} The function $M_P$ is continuous on $[0,\infty)$, and
$M_P(0)=|P|\Var(P/|P|)$.
\end{enumerate}
\end{lemma}

\begin{proof}
\ref{el1} Let $X$ have law $P/|P|$. Subtracting the known shift $c\sqrt s$ from the observation of
$c+\e^{-v/2}X$ leaves $\sqrt{s\e^{-v}}\,X+Z$, an observation of $X$ at signal-to-noise ratio
$s\e^{-v}$, and the scaling multiplies the mean-square error by $\e^{-v}$. Hence
$M_{P''}(s)=w\e^{-v}M_P(s\e^{-v})$. Multiply by $s$.

\ref{el2} For real $s$ the conditional mean minimizes the quadratic loss, so
\[
 R_P(s,y)=\min_{a\in\R}\int(u-a)^2\e^{-s(y-u)^2/2}\dd P(u).
\]
Since the minimum of a sum is at least the sum of the minima, $R$ is superadditive; when
$P\le P'$, applying superadditivity to $P$ and $P'-P$ gives monotonicity. Choosing $a=y$
in the minimum yields $M_P(s)\le|P|\,\E[(Z/\sqrt s)^2]=|P|/s$.

\ref{el3} By monotone convergence the zeroth and second moments of
$\e^{-s(y-u)^2/2}\dd P_k(u)$ converge to those for $P$, and the first moments converge
by dominated convergence. Hence $R_{P_k}(s,y)\to R_P(s,y)$ for every $y$, monotonically
by \ref{el2}, so \eqref{risk} and monotone convergence yield $B_{P_k}(s)\to B_P(s)$.

\ref{el4} We may assume $|P|=1$. Let $X$ have law $P$ and put
$\nu_i(s,y)=\E[X^i\phi(y-\sqrt s\,X)]$ for $i=0,1,2$. These functions are continuous in
$s\ge0$ for fixed $y$ by dominated convergence, and $\nu_0>0$. The density of
$\sqrt s\,X+Z$ is $\nu_0(s,\cdot)$, so
\[
 M_X(s)=\int_\R\Big(\nu_2-\frac{\nu_1^2}{\nu_0}\Big)(s,y)\dd y,\qquad
 \E X^2-M_X(s)=\int_\R\frac{\nu_1^2}{\nu_0}(s,y)\dd y .
\]
Because both integrands are nonnegative and continuous in $s$, Fatou's lemma implies
that both integrals are lower semicontinuous in $s$; their sum is constant, so both are
continuous. At $s=0$ the observation is independent of $X$, which gives the value of $M_P(0)$.
\end{proof}

\subsection{A weighted Fourier norm}
To measure differences of profiles, we introduce a weighted Fourier norm. For a function $f$ on the line and for every
complex $\zeta$ for which the integral converges absolutely, let
\[
 \wt f(\zeta)=\int_\R\e^{-\ii\zeta x}f(x)\dd x .
\]
For a profile this is a Mellin transform in the variable $s=\e^x$. Put
\begin{equation}\label{norm}
 W(u)=\e^{2\sqrt{\pi|u|}},\qquad
 \|f\|_\G=\sup_{u\in\R}W(u)\,|\wt f(u)| .
\end{equation}
Since $1/W$ is integrable, Fourier inversion gives for continuous $f$
\begin{equation}\label{supnorm}
 \|f\|_\infty\le C\|f\|_\G .
\end{equation}
The weight $W$ was motivated in Section~\ref{origin}, and it is used again in \eqref{weightloss}.

\subsection{Denominators in a sector}
We shall bound $\|\cdot\|_\G$ by moving the line of integration in the Fourier integral.
This requires a holomorphic extension of $B_P$ to a sector, which should be as large as
the smallest atom of $P$ permits.

\begin{figure}[t]
\centering
\begin{tikzpicture}[x=1cm,y=1cm]
 \fill[ink!11] (0,0)--(17:5.05)--(-17:5.05)--cycle;
 \draw[ink,line width=1pt] (17:5.05)--(0,0)--(-17:5.05);
 \draw[axis] (-.3,0)--(5.35,0) node[right,black,figlabel] {$\re s$};
 \draw[axis] (0,-1.75)--(0,1.85) node[above,black,figlabel] {$\im s$};
 \node[figlabel,ink] at (3.95,.42) {$\cS_\kappa$};
 \figcross{21.5:3.3} \figcross{-21.5:3.3}
 \node[figlabel,anchor=south] at (3.05,1.3) {$2N+2\pi\ii$}; \node[figlabel,anchor=north] at (3.05,-1.3) {$2N-2\pi\ii$};
 \draw[-{Stealth[length=5pt]},black!60,line width=.6pt] (7.75,1.45) to[bend right=18] node[above,figlabel,black] {$s=\e^x$} (5.6,1.45);
 \begin{scope}[xshift=7.1cm]
  \fill[ink!11] (.1,-.82) rectangle (6,.82);
  \draw[axis] (0,0)--(6.3,0) node[right,black,figlabel] {$\re x$};
  \draw[rust,line width=1.2pt,mid arrow=.3] (.1,.82)--(6,.82);
  \draw[rust,line width=1.2pt,mid arrow=.3] (.1,-.82)--(6,-.82);
  \draw[ink,line width=1.2pt,mid arrow=.3] (.1,0)--(6,0);
  \node[figlabel,rust,anchor=west] at (6.02,.82) {$\theta_\kappa$}; \node[figlabel,rust,anchor=west] at (6.02,-.82) {$-\theta_\kappa$};
  \draw[-{Stealth[length=5pt]},black!60,line width=.6pt] (1.2,.08)--(1.2,.74);
  \draw[-{Stealth[length=5pt]},black!60,line width=.6pt] (1.2,-.08)--(1.2,-.74);
  \figcross{4,1.06} \figcross{4,-1.06}
  \node[figlabel,anchor=south] at (4,1.12) {$\log(2N+2\pi\ii)$}; \node[figlabel,anchor=north] at (4,-1.12) {$\log(2N-2\pi\ii)$};
 \end{scope}
\end{tikzpicture}
\caption{The sector $\cS_\kappa$ in the $s$-plane and the strip $|\im x|\le\theta_\kappa$ of
Lemma~\ref{shift} in the $x$-plane, which the map $s=\e^x$ sends into $\cS_\kappa$ (angles enlarged). The profile of every $P\in\cP_\kappa$ is holomorphic
near the strip, so the line of integration in the Fourier integral can be moved to
$\im x=\pm\theta_\kappa$. The crosses mark the points $2N\pm2\pi\ii$ and
their logarithms. Near $2N\pm2\pi\ii$ the denominator $D_P(s,0)$ vanishes for the measure
$P=P_N$ of Section~\ref{packets}, whose smallest atom has mass comparable to $\e^{-N}$.}
\label{fig:sector}
\end{figure}
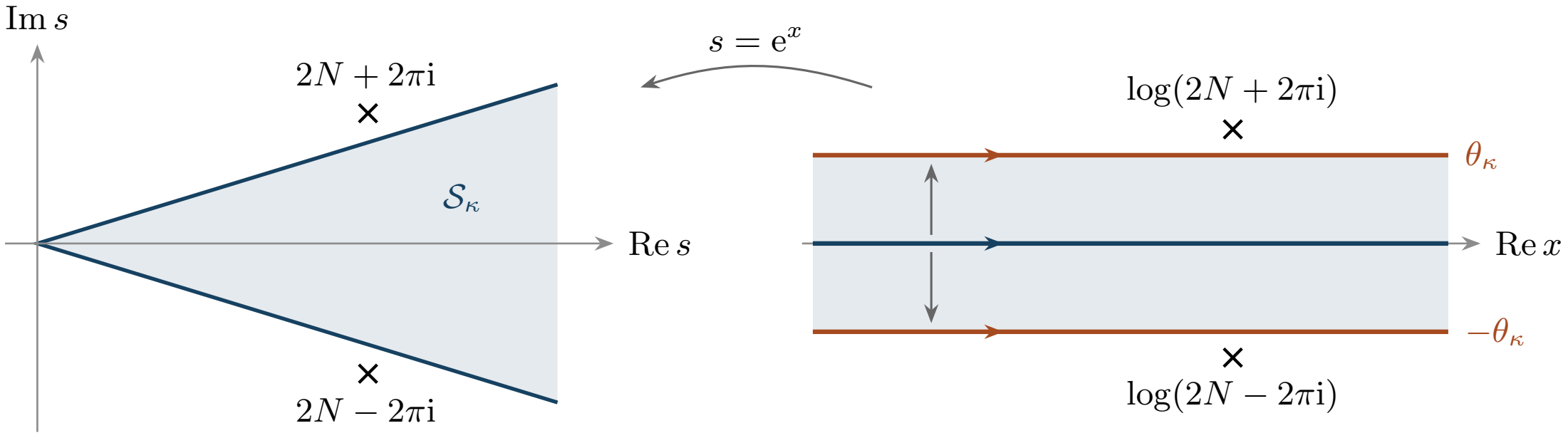

For $\kappa>1$ let $\cP_\kappa$ be the set of nonzero positive measures $P$ with finite
support such that $|P|\le2$ and every atom of $P$ has mass at least $\e^{-\kappa}$; we call the points of $\supp P$ the \emph{sites} of $P$. Let
\[
 \cS_\kappa=\Big\{s=S+\ii T:\ S>0,\ |T|\le\frac{\pi S}{\kappa+10\log\kappa}\Big\}.
\]
Throughout, $S$ and $T$ denote the real and imaginary parts of $s$. We write
$\poly(\kappa)$ for a quantity bounded by $C(1+\kappa)^C$. The angle of $\cS_\kappa$ is
almost as large as possible (Figure~\ref{fig:sector}). To see this, let $P\in\cP_\kappa$ and $y\in\R$, and let $d$ be the distance from $y$ to the
nearest site. The term of this site in $D_P$ has modulus at least $\e^{-\kappa-Sd^2/2}$. The terms whose modulus is at least
this bound have arguments in an interval of length at most $(\kappa+\log2)|T|/S$, so they cannot cancel one another if this
length is less than $\pi$. The summand $10\log\kappa$ leaves room for slightly smaller terms, and the remaining ones are too
small to matter (Lemma~\ref{denominators}). Conversely, two suitable atoms do cancel for a value of $|T|/S$ close to $\pi/\kappa$.

\begin{lemma}\label{denominators}\lean{guard}
For all sufficiently large $\kappa$, every $P\in\cP_\kappa$, $s\in\cS_\kappa$ and
$y\in\R$,
\begin{align}
 |D_P(s,y)|&\ge\frac c\kappa\,D_P(S,y),\label{guard}\\
 \sqrt{|s|}\,|m_P(s,y)-y|&\le\poly(\kappa)\big(1+\sqrt S\,\dist(y,\supp P)\big).
 \label{mean}
\end{align}
The risk $B_P$ extends by \eqref{risk} to a holomorphic function on a neighborhood of
$\cS_\kappa$ in the right half-plane.
\end{lemma}

\begin{proof}
Let $d=\dist(y,\supp P)$ and $E_u=S((y-u)^2-d^2)/2\ge0$ for $u\in\supp P$. Then
\[
 \e^{sd^2/2}D_P(s,y)=\sum_uP(\{u\})\,\e^{-(1+\ii T/S)E_u}.
\]
The terms with $E_u\le\kappa+5\log\kappa$ have arguments in an interval with endpoint
$0$ and length at most $\pi(\kappa+5\log\kappa)/(\kappa+10\log\kappa)$, which is less
than $\pi$ by at least $c\kappa^{-1}\log\kappa$. Projection onto the bisector of the
corresponding sector retains at least the fraction $c\kappa^{-1}\log\kappa$ of the sum of
their moduli, which is at least $\e^{-\kappa}$ because a nearest site has $E_u=0$.
Since the moduli of the remaining terms sum to at most $2\e^{-\kappa}\kappa^{-5}$, the
lower bound \eqref{guard} follows for large $\kappa$.

To bound $|m_P-y|$, consider the probability weights proportional to
$P(\{u\})\e^{-E_u}$, which are the posterior weights at the real signal-to-noise ratio $S$. Under them
the event $\{E_u>v\}$ has probability at most $2\e^{\kappa-v}$, so $E_u$ has mean at
most $\kappa+2$. Since $S(y-u)^2=Sd^2+2E_u$, the mean of $\sqrt S|y-u|$ is at most
$\sqrt S\,d+C\sqrt{\kappa}$. By \eqref{guard}, $|m_P-y|$ is at most $C\kappa$ times the
mean of $|y-u|$ under these weights. As $|s|\le2S$, this gives \eqref{mean}.

For the holomorphic extension, note that the proof of \eqref{guard} applies without
change if $10\log\kappa$ is replaced by $9\log\kappa$ in the definition of the sector.
On compact subsets of the interior of this larger sector, \eqref{algebraic} and
\eqref{guard} bound $|R_P(s,y)|$ by $C\e^{-cy^2}$, with constants depending on $P$ and
on the compact set. The integral \eqref{risk} is therefore holomorphic there.
\end{proof}

\subsection{Separated sites and separated groups}
We next bound the risk in $\cS_\kappa$ when the sites of $P$ are well separated, and
show that the risk nearly decomposes into a sum over separated groups.

\begin{lemma}\label{sector}
Let $\kappa$ be sufficiently large, $P\in\cP_\kappa$ and $s\in\cS_\kappa$.
\begin{enumerate}
\item\label{sec1}\lean{spacing} If distinct sites of $P$ are at distance at least $\delta\ge0$, then
\begin{equation}\label{spacing}
 |B_P(s)|\le\poly(\kappa)\,|P|\,\exp(-|s|\delta^2/128).
\end{equation}
\item\label{sec2}\lean{groups} Let $P=\sum_{j=1}^JP_j$ with $P_j\in\cP_\kappa$, and suppose that the
supports of distinct $P_j$ are at distance at least $\Lambda\ge0$. Then
\begin{equation}\label{groups}
 \Big|B_P(s)-\sum_{j=1}^JB_{P_j}(s)\Big|\le\poly(\kappa)\,|P|\,\exp(-|s|\Lambda^2/128).
\end{equation}
\end{enumerate}
\end{lemma}

\begin{proof}
\ref{sec1} Fix $y$ and let $u_*$ be a site nearest to $y$. Use \eqref{algebraic} with
$a=u_*$. By the Cauchy--Schwarz inequality and \eqref{guard} the second term there is
bounded by $C\kappa$ times the integral of the modulus of the integrand in the first
term, so
\[
 |R_P(s,y)|\le\poly(\kappa)\int(u-u_*)^2\e^{-S(y-u)^2/2}\dd P(u).
\]
Every site $u\ne u_*$ satisfies $\delta\le|u-u_*|\le2|y-u|$. We insert this into the bound for $|R_P(s,y)|$ and integrate in $y$. Since
\[
 \int_{|r|\ge\delta/2}r^2\e^{-Sr^2/2}\dd r
 \le\e^{-S\delta^2/16}\int_\R r^2\e^{-Sr^2/4}\dd r=CS^{-3/2}\e^{-S\delta^2/16}
\]
and $S\ge|s|/2$, the factor $|s|^{3/2}$ in \eqref{risk} is absorbed and \eqref{spacing}
follows, with room to spare in the constant $128$.

\ref{sec2} Write $m_j=m_{P_j}$ and $R_j=R_{P_j}$, which are well defined by
\eqref{guard}. Fix $y$, let $u_*$ be a site of $P$ nearest to $y$, and choose $k$ such
that $u_*$ is a site of $P_k$. The functions $(u-m_P)\e^{-s(y-u)^2/2}$ and
$(u-m_j)\e^{-s(y-u)^2/2}$ have integral zero against $P$ and $P_j$, respectively. Hence
\[
 R_P=\int(u-m_P)(u-m_k)\e^{-s(y-u)^2/2}\dd P(u),\qquad
 R_j=\int(u-m_P)(u-m_j)\e^{-s(y-u)^2/2}\dd P_j(u),
\]
and subtraction gives
\[
 R_P-\sum_jR_j=\sum_{j\ne k}(m_j-m_k)\int(u-m_P)\e^{-s(y-u)^2/2}\dd P_j(u) .
\]
Let $j\ne k$ and let $u$ be a site of $P_j$. Then $\Lambda\le|u-u_*|\le2|y-u|$, and the
distances from $y$ to the supports of $P$, $P_j$ and $P_k$ are at most $|y-u|$. By
\eqref{mean} for these three measures,
\[
 |s|\,|m_j-m_k|\,|u-m_P|\le\poly(\kappa)\big(1+S(y-u)^2\big).
\]
We insert this bound and integrate in $y$. Since
\[
 \int_{|r|\ge\Lambda/2}(1+Sr^2)\e^{-Sr^2/2}\dd r
 \le\e^{-S\Lambda^2/16}\int_\R(1+Sr^2)\e^{-Sr^2/4}\dd r=CS^{-1/2}\e^{-S\Lambda^2/16},
\]
we obtain
\[
 |s|\int_\R\Big|R_P-\sum_jR_j\Big|\dd y\le\poly(\kappa)\,|P|\,S^{-1/2}\e^{-S\Lambda^2/16}.
\]
Multiply by $|s|^{1/2}$ and use $S\ge|s|/2$.
\end{proof}

\subsection{Matching moments}
At low signal-to-noise ratio the risks of two measures are close if many of their
moments agree. We need this for measures made of groups, where the moments match within
each group.

\begin{lemma}\label{moments}\lean{cancel}
Let $m\ge1$ and let $\kappa$ be sufficiently large. Let $P=\sum_{j=1}^JP_j$ and
$Q=\sum_{j=1}^JQ_j$ belong to $\cP_\kappa$, where $P_j,Q_j$ are nonzero positive measures. Suppose that for
every $j$ the supports of $P_j$ and $Q_j$ lie within distance $\rho$ of a common point
$a_j$, and that $P_j$ and $Q_j$ have the same moments of degrees $0,\dots,m-1$. If
$s\in\cS_\kappa$ and $|s|\rho^2\le1$, then
\begin{equation}\label{cancel}
 |B_P(s)-B_Q(s)|\le C_m\poly(\kappa)\big(\sqrt{|s|}\,\rho\big)^m
 \sum_j\|P_j-Q_j\|_{\TV}.
\end{equation}
\end{lemma}

\begin{proof}
By the definition of $m_P$, the function $(u-m_P)\e^{-s(y-u)^2/2}$ has integral zero against $P$. Hence the integral of $(u-m_P)(u-m_Q)\e^{-s(y-u)^2/2}$ against $P$ is $R_P$, and likewise its integral against $Q$ is $R_Q$. This gives
\begin{equation}\label{two}
 R_P-R_Q=\int(u-m_P)(u-m_Q)\,\e^{-s(y-u)^2/2}\dd(P-Q)(u).
\end{equation}
To estimate the contribution of $P_j-Q_j$, put $r=\sqrt{|s|}(y-a_j)$ and
$w=\sqrt{|s|}(u-a_j)$, so that $|w|\le1$ on the supports of $P_j$ and $Q_j$. Then
\[
 |s|(u-m_P)(u-m_Q)\e^{-s(y-u)^2/2}
 =(w+\alpha)(w+\beta)\exp\Big(-\frac{s}{|s|}\frac{(r-w)^2}2\Big),
\]
where $\alpha=\sqrt{|s|}(a_j-m_P)$ and $\beta=\sqrt{|s|}(a_j-m_Q)$ do not depend on $w$.
Both $P$ and $Q$ have a site within distance $|y-a_j|+\rho$ of $y$, so \eqref{mean}
gives $|\alpha|+|\beta|\le\poly(\kappa)(1+|r|)$. Since $\re(s/|s|)\ge\frac12$, the $m$th
derivative in $w$ of the right side is bounded for real $w$ with $|w|\le1$ by
\[
 C_m\poly(\kappa)(1+|r|)^{m+2}\e^{-cr^2}.
\]
Because $P_j$ and $Q_j$ have the same moments of degrees $0,\dots,m-1$, the Taylor
polynomial of degree $m-1$ at $w=0$ integrates to zero against $P_j-Q_j$, leaving a
remainder bounded by the displayed estimate times $|w|^m\le(\sqrt{|s|}\rho)^m$.
Integrating over $y$ with $\dd y=|s|^{-1/2}\dd r$ in \eqref{risk} cancels the powers of
$|s|$, and summing over $j$ completes the proof.
\end{proof}

\begin{remark}\label{realguard}\lean{realguard}
For real $s>0$ all denominators are positive, and \eqref{guard} holds with the constant
$1$ in place of $c/\kappa$, for any nonzero finite positive measure.
\end{remark}

\subsection{Shifting the line of integration}
We now convert pointwise bounds for profiles into bounds for $\|\cdot\|_\G$. In the coordinate $x=\log s$ the sector becomes a strip. Put
\[
 \theta_\kappa=\frac{\pi}{\kappa+10\log\kappa+4}.
\]
For large $\kappa$ we have $\tan\theta_\kappa\le\pi/(\kappa+10\log\kappa)$, so
$\e^{x+\ii v}\in\cS_\kappa$ for $x\in\R$ and $|v|\le\theta_\kappa$, and the profile of
$P\in\cP_\kappa$ is holomorphic near this closed strip.

\begin{lemma}\label{shift}\leantable
Let $\eta\in\R$ and let $f$ be holomorphic near the strip $|\im x|\le\theta_\kappa$.
Suppose that $\e^{\eta x}f(x+\ii v)\to0$ as $|x|\to\infty$, uniformly for
$|v|\le\theta_\kappa$, and that $\e^{\eta x}f(x+\ii v)$ is integrable in $x$ for
$v\in\{0,\theta_\kappa,-\theta_\kappa\}$. Then for real $u$
\begin{equation}\label{shiftbound}
 |\wt f(u+\ii\eta)|\le\e^{-\theta_\kappa|u|}
 \max_{v=\pm\theta_\kappa}\int_\R\e^{\eta x}|f(x+\ii v)|\dd x .
\end{equation}
In particular, if $\e^{\eta x}|f(x+\ii v)|\le\beta\e^{-|x|}$ on the strip, then
\begin{equation}\label{horizontal}
 |\wt f(u+\ii\eta)|\le2\beta\e^{-\theta_\kappa|u|}\qquad(u\in\R).
\end{equation}
Moreover
\begin{equation}\label{weightloss}
 \sup_{u\in\R}W(u)\e^{-\theta_\kappa|u|}=\e^{\pi/\theta_\kappa}
 =\e^4\kappa^{10}\e^\kappa .
\end{equation}
\end{lemma}

\begin{proof}
Shift the line of integration in $\int\e^{-\ii(u+\ii\eta)x}f(x)\dd x$ to
$\im x=-\theta_\kappa$ if $u\ge0$ and to $\im x=\theta_\kappa$ if $u<0$. The contributions of the vertical sides vanish in the limit by the decay hypothesis. On the shifted line the exponential has
modulus $\e^{\eta x-\theta_\kappa|u|}$. For \eqref{weightloss}, maximize
$2\sqrt{\pi|u|}-\theta_\kappa|u|$ over $\sqrt{|u|}$.
\end{proof}

If the hypothesis of \eqref{horizontal} holds for all $\eta$ in an interval, with a
constant $\beta$ that is locally bounded in $\eta$, then $\wt f$ is holomorphic in the
corresponding open horizontal strip. By \eqref{shiftbound} with $\eta=0$ and \eqref{weightloss}, a bound for the integrals of $|f|$ over the lines $\im x=\pm\theta_\kappa$ gives a bound for $\|f\|_\G$ with a loss of at most $\e^\kappa\poly(\kappa)$.

\section{The iteration}\label{iteration}

\subsection{Admissible pairs and the approximation result}
In this section we construct the two laws of Theorem~\ref{main} from the estimates of
Section~\ref{estimates}. Proposition~\ref{synthesis} provides groups of atoms that nearly
cancel a given small difference of two profiles, and Proposition~\ref{onestep} adds these
groups to the two measures, which is one step of the iteration. Repeating this step
infinitely often gives the counterexample.

From now on we fix
\[
 m=10^6 .
\]
We say that two finite measures \emph{match $m$ moments} if their moments of degrees
$0,1,\dots,m-1$ coincide. In the following definition the difference of the
profiles of a pair at scale $L$ is bounded by $\e^{-L}$, and one step of the iteration replaces $L$
by $1000L$. The numerical constants are far from optimal.

\begin{definition}\label{admissible}
Let $L>0$. A pair $(P,Q)$ of nonzero finitely supported positive measures is
\emph{admissible at scale $L$} if it matches $m$ moments and satisfies the following
conditions.
\begin{enumerate}
\item The common mass lies in $[1,2]$, and every atom has mass at least $\e^{-5L}$.
\item All sites lie in $[-\e^{L/3000},\e^{L/3000}]$, and distinct sites of the same
measure are at distance at least $\e^{-L/3000}$.
\item $\|b_P-b_Q\|_\G\le\e^{-L}$.
\end{enumerate}
\end{definition}

\begin{prop}[Approximation]\label{synthesis}\lean{japprox}
There is a constant $d\ge1$ such that the following holds for all sufficiently large
$L$. Let $(P,Q)$ be admissible at scale $L$ and put $f=b_P-b_Q$. There are an integer
$n$ with $0\le n\le\e^{L/100}$, real numbers $w_i,v_i$ and pairs $(A_i^+,A_i^-)$ of finitely supported
probability measures, $1\le i\le n$, such that each pair matches $m$ moments, all
$A_i^\pm$ are supported in $[-d,d]$
with sites at mutual distance at least one and atoms of mass at least $\e^{-1000L}$, and
\begin{align}
 &|v_i|\le\frac L{10},\qquad |w_i|\ge\e^{-2000L},\qquad
 \sum_{i=1}^n|w_i|\le\e^{-9L/10},\label{sizes}\\
 &\Big\|f+\sum_{i=1}^nw_i(b_{A_i^+}-b_{A_i^-})(\,\cdot-v_i)\Big\|_\G\le\e^{-1500L}.
 \label{batch}
\end{align}
\end{prop}

The proof of Proposition~\ref{synthesis} occupies
Sections~\ref{packets}--\ref{approximation}; in this section we deduce
Theorem~\ref{main} from it. The exponents in the proposition are related as follows. In
one step of the construction we add copies of $|w_i|A_i^\pm$ to $P$ and $Q$, so the new atoms have mass at least $\e^{-3000L}$.
This is more than $\e^{-5000L}$, the bound required by Definition~\ref{admissible} at scale $1000L$, and we use only the
latter. The profiles of the enlarged measures are therefore
controlled in a strip of half-width about $\pi/(5000L)$, and passing from pointwise
bounds to the norm $\|\cdot\|_\G$ costs a factor $\e^{5000L}$, up to powers of $L$, by \eqref{weightloss}.
Matching a large number of moments compensates for this loss.

\subsection{One step}

\begin{figure}[t]
\centering
\begin{tikzpicture}[x=1cm,y=1cm,p/.style={ink,line width=1.2pt},q/.style={rust,line width=1.2pt}]
 \foreach \a/\b in {.2/3.1,4.7/7.6,9.2/12.1} {\fill[black!5] (\a,-1.55) rectangle (\b,1.55);}
 \draw[axis] (0,0)--(12.9,0);
 \draw[p] (.6,0)--++(0,.55) (1.15,0)--++(0,.7) (1.7,0)--++(0,.5); \draw[ink,line width=2.2pt] (2.4,0)--++(0,1.05);
 \draw[q] (.6,0)--++(0,-.818) (1.15,0)--++(0,-.482) (1.7,0)--++(0,-.2); \draw[rust,line width=2.2pt] (2.4,0)--++(0,-1.3);
 \node[figlabel,anchor=south] at (2.4,1.07) {largest};
 \draw[p] (5.05,0)--++(0,.3) (5.25,0)--++(0,.42) (5.45,0)--++(0,.3) (6.1,0)--++(0,.444) (6.38,0)--++(0,.22) (6.5,0)--++(0,.356) (6.95,0)--++(0,.24) (7.12,0)--++(0,.34) (7.29,0)--++(0,.24);
 \draw[q] (5.05,0)--++(0,-.444) (5.33,0)--++(0,-.22) (5.45,0)--++(0,-.356) (6.1,0)--++(0,-.3) (6.3,0)--++(0,-.42) (6.5,0)--++(0,-.3) (6.95,0)--++(0,-.357) (7.19,0)--++(0,-.18) (7.29,0)--++(0,-.283);
 \foreach \k in {0,...,6} {\draw[p] (9.45+.38*\k,0)--++(0,.13) (9.53+.38*\k,0)--++(0,.19) (9.61+.38*\k,0)--++(0,.13); \draw[q] (9.45+.38*\k,0)--++(0,-.194) (9.56+.38*\k,0)--++(0,-.1) (9.61+.38*\k,0)--++(0,-.156);}
 \node[figlabel] at (12.55,.3) {$\cdots$};
 \node[figlabel,ink,anchor=east] at (0,.6) {$P$}; \node[figlabel,rust,anchor=east] at (0,-.6) {$Q$};
 \node[figlabel,anchor=base] at (1.65,1.75) {pair at scale $L$}; \node[figlabel,anchor=base] at (6.15,1.75) {added in one step}; \node[figlabel,anchor=base] at (10.65,1.75) {added in the next step};
 \begin{scope}[every node/.style={figlabel,anchor=base}]
  \node[anchor=base east] at (0,-2.05) {sites}; \node at (1.65,-2.05) {$|u|\le\e^{L/3000}$}; \node at (6.15,-2.05) {$2\e^{L/4}\le u\le\e^{L/3}$}; \node at (10.65,-2.05) {$2\e^{250L}\le u\le\e^{1000L/3}$};
  \node[anchor=base east] at (0,-2.6) {total mass}; \node at (1.65,-2.6) {between $1$ and $2$}; \node at (6.15,-2.6) {at most $\e^{-9L/10}$}; \node at (10.65,-2.6) {at most $\e^{-900L}$};
  \node[anchor=base east] at (0,-3.15) {$\|b_P-b_Q\|_\G$}; \node at (1.65,-3.15) {at most $\e^{-L}$}; \node at (6.15,-3.15) {then at most $\e^{-1000L}$}; \node at (10.65,-3.15) {then at most $\e^{-10^6L}$};
 \end{scope}
\end{tikzpicture}
\caption{Two steps of the construction (schematic), with the atoms of $P$ drawn upwards and those
of $Q$ downwards. Each step adds groups of small atoms far from the existing sites. The largest
atoms keep their different masses, while the bound for the difference of the two profiles
improves from $\e^{-L}$ to $\e^{-1000L}$ and then to $\e^{-10^6L}$.}
\label{fig:scales}
\end{figure}
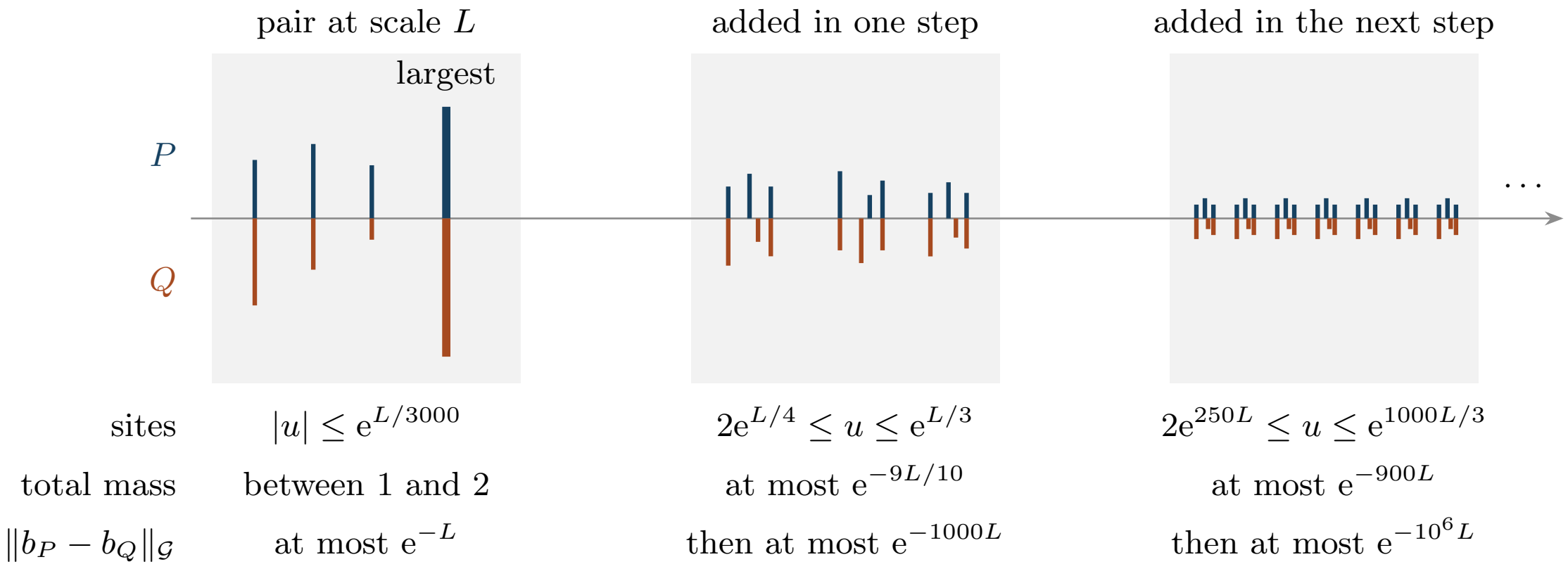

We next use Proposition~\ref{synthesis} to advance an admissible pair from scale $L$ to scale $1000L$. Figure~\ref{fig:scales}
shows two such steps.

\begin{prop}[One step]\label{onestep}\lean{jstep}
For all sufficiently large $L$ the following holds. Let $(P,Q)$ be admissible at scale
$L$ with $|P|\le2-\e^{-L/5}$. There is a pair $(P',Q')$, admissible at scale $1000L$,
with $P'\ge P$ and $Q'\ge Q$. The measures $P'-P$ and $Q'-Q$ are supported in
$[2\e^{L/4},\e^{L/3}]$ and share no site with $P$ or $Q$. Their common mass is at least
$\e^{-2000L}$ and at most $\e^{-9L/10}$.
\end{prop}

\begin{proof}
We apply Proposition~\ref{synthesis} to $(P,Q)$ and add rescaled copies of the measures $|w_i|A_i^\pm$ at widely separated centers. We may assume
that $n\ge1$, since otherwise we can add the trivial pair $A_1^+=A_1^-=\delta_0$ with
$v_1=0$ and $w_1=\e^{-2000L}$, preserving \eqref{sizes} and \eqref{batch}.

\emph{The new measures.} For $1\le i\le n$ let
\[
 c_i=3i\,\e^{L/4},\qquad \tau_i(u)=c_i+\e^{-v_i/2}u ,
\]
and let $\tilde A_i^\pm$ be the image of $|w_i|A_i^\pm$ under $\tau_i$. We form $P'$ and
$Q'$ by adding $\tilde A_i^+$ to $P$ and $\tilde A_i^-$ to $Q$ when $w_i>0$, and adding
$\tilde A_i^-$ to $P$ and $\tilde A_i^+$ to $Q$ when $w_i<0$, as in
Figure~\ref{fig:swap}. Each added pair matches $m$ moments by the binomial formula, and
by \eqref{copy} the profile of the group added to $P$ minus that of the group added to $Q$ is
\begin{equation}\label{signed}
 w_i\,(b_{A_i^+}-b_{A_i^-})(\,\cdot-v_i)
\end{equation}
for either sign of $w_i$.

\emph{Geometry.} Regard $P$ and $Q$ as a group with index $0$ and center $0$. For large
$L$ every group is contained in an interval of radius
\[
 \rho=\e^{3L/50}
\]
about its center, since $d\,\e^{L/20}\le\rho$ and $\e^{L/3000}\le\rho$. Distinct groups
are at distance at least $3\e^{L/4}-2\rho\ge\e^{L/4}$. The new sites lie between
$3\e^{L/4}-\rho\ge2\e^{L/4}$ and $3n\e^{L/4}+\rho\le\e^{L/3}$. In particular they are
different from the old sites. Within a group, distinct sites of the same measure are at distance at least
$\min(\e^{-L/20},\e^{-L/3000})\ge\e^{-L/3}$. Every new atom has mass at least
$\e^{-2000L}\e^{-1000L}\ge\e^{-5000L}$, and the old atoms have mass at least $\e^{-5L}$.
The added mass is $\sum|w_i|\le\e^{-9L/10}$ on each side, so $|P'|=|Q'|\le2$. Thus
$(P',Q')$ satisfies the first two conditions of Definition~\ref{admissible} at scale
$1000L$.

\emph{Interactions between groups.} To verify the third condition of
Definition~\ref{admissible} at scale $1000L$, let $\Theta$ be the difference between
$b_{P'}-b_{Q'}$ and the function inside the norm in \eqref{batch}. By \eqref{signed},
\[
 \Theta=\Big(b_{P'}-\sum_{i=0}^nb_{P'_i}\Big)-\Big(b_{Q'}-\sum_{i=0}^nb_{Q'_i}\Big),
\]
where $P'_i,Q'_i$ are the groups of $P'$ and $Q'$. Put $\kappa=5000L$, so that all
measures here belong to $\cP_\kappa$; we estimate $\Theta(x+\ii v)$ for
$|v|\le\theta_\kappa$ with $s=\e^{x+\ii v}$.

Suppose first that $|s|=\e^x\le\e^{-L/3}$. Then $|s|\rho^2\le1$. Apply
Lemma~\ref{moments} to the pair $(P',Q')$ with its decomposition into groups, and to
each pair $(P_i',Q_i')$ separately. The variations $\|P'_i-Q'_i\|_\TV$ sum to at most
$4$, so
\[
 |\Theta(x+\ii v)|\le\poly(L)\,\big(\e^{x/2}\rho\big)^m\qquad(x\le-L/3).
\]
The integral of the right side over $x\le-L/3$ is at most
\[
 \poly(L)\,\e^{(3/50-1/6)mL}\le\e^{-100000L}.
\]
Suppose next that $|s|\ge\e^{-L/3}$. The second part of Lemma~\ref{sector}, applied to
$P'$ and to $Q'$ with $\Lambda=\e^{L/4}$, gives
\[
 |\Theta(x+\ii v)|\le\poly(L)\exp(-\e^{x+L/2}/128)\qquad(x\ge-L/3).
\]
The integral over $x\ge-L/3$ is at most $\poly(L)\exp(-\e^{L/6}/128)$. The
two pointwise bounds show also that $\Theta(x+\ii v)\to0$ as $|x|\to\infty$, uniformly
in $v$. Lemma~\ref{shift} with $\eta=0$ and \eqref{weightloss} now give
\[
 \|\Theta\|_\G\le\poly(L)\,\e^{5000L}\cdot2\e^{-100000L}\le\e^{-2000L}.
\]
With \eqref{batch} we obtain
$\|b_{P'}-b_{Q'}\|_\G\le\e^{-1500L}+\e^{-2000L}\le\e^{-1000L}$, which is the third
condition at scale $1000L$.
\end{proof}

\subsection{Proof of Theorem~\ref{main}}

We construct an initial admissible pair whose largest atoms have different masses,
iterate Proposition~\ref{onestep} to obtain limits with the same profile, and finally standardize and smooth the resulting laws.

\emph{The initial pair.} Give the sites $j-1$, $0\le j\le m$, the masses $1/(2(m+1))$,
and add $\frac12$ to the mass at the last site $m-1$. Call the result $P^{(0)}$, a
probability measure. For small $\epsilon>0$ let
\[
 Q^{(0)}=P^{(0)}+\epsilon\sum_{j=0}^m(-1)^{m-j}\binom mj\delta_{j-1} .
\]
An $m$th finite difference annihilates polynomials of degree less than $m$, so the two
measures match $m$ moments. Their largest atoms are at $m-1$ and have the different
masses
\begin{equation}\label{largest}
 \frac12+\frac1{2(m+1)}\qquad\text{and}\qquad\frac12+\frac1{2(m+1)}+\epsilon .
\end{equation}

Fix a large $L_0$. For small $\epsilon$ the first two conditions of
Definition~\ref{admissible} hold at scale $L_0$. For the third, the masses of all atoms are bounded
below by a constant independent of $\epsilon$, so both measures belong to
$\cP_{\kappa_0}$ for a fixed $\kappa_0$. On the strip $|\im x|\le\theta_{\kappa_0}$ the
function $b_{P^{(0)}}-b_{Q^{(0)}}$ tends to zero pointwise as $\epsilon\to0$, by
\eqref{two} and \eqref{guard}. By \eqref{cancel} for small $|s|$ and \eqref{spacing} for
the remaining $s$, its modulus is at most $C\min(\e^{m\re x/2},\exp(-c\,\e^{\re x}))$, uniformly in
$\epsilon$. Lemma~\ref{shift} and dominated convergence on the two boundary lines show
that $\|b_{P^{(0)}}-b_{Q^{(0)}}\|_\G\to0$. Choose $\epsilon>0$ so small that
$(P^{(0)},Q^{(0)})$ is admissible at scale $L_0$.

\emph{Iteration.} Put $L_k=1000^kL_0$. Proposition~\ref{onestep} gives pairs
$(P^{(k)},Q^{(k)})$, admissible at scale $L_k$, with $P^{(k)}$ and $Q^{(k)}$ increasing
in $k$. The hypothesis on the mass is satisfied at every step, since
\[
 1+\sum_{j<k}\e^{-9L_j/10}\le2-\e^{-L_k/5}\qquad(k\ge0)
\]
if $L_0$ is large. The second moments stay bounded, because the $k$th step increases
them by at most $\e^{-9L_k/10}\e^{2L_k/3}$. Hence $P^{(k)}$ and $Q^{(k)}$ increase to positive measures $P^\infty$ and $Q^\infty$ with finite second moments and equal masses. Each of them is carried by a
countable set, which is locally finite because the sites added at step $k$ lie beyond
$2\e^{L_k/4}$.

We next verify that $P^\infty$ and $Q^\infty$ have the same profile but different
largest atoms. By Lemma~\ref{elementary}\ref{el3}, $b_{P^{(k)}}\to b_{P^\infty}$ and
$b_{Q^{(k)}}\to b_{Q^\infty}$ pointwise, while \eqref{supnorm} gives
\[
 |b_{P^{(k)}}(x)-b_{Q^{(k)}}(x)|\le C\e^{-L_k}\qquad(x\in\R),
\]
so $b_{P^\infty}=b_{Q^\infty}$. The atoms added at any step have mass at most
$\e^{-9L_0/10}<\frac12$ and are placed at new sites. The largest atoms of $P^\infty$ and
$Q^\infty$ are therefore given by \eqref{largest}, and they are different.

\emph{Standardization.} Divide $P^\infty$ and $Q^\infty$ by their common mass and let
$X_0,Y_0$ be random variables with the resulting laws. Then $M_{X_0}=M_{Y_0}$ on
$(0,\infty)$, and also at $0$ by continuity (Lemma~\ref{elementary}\ref{el4}). In
particular, $\Var X_0=\Var Y_0$, and this common variance is positive since each law has
more than one atom. Centering both variables and dividing by the common standard
deviation yields random variables $X$ and $Y$ satisfying $M_X=M_Y$ by \eqref{copy}. The
mass of the largest atom is invariant under invertible affine changes of variables, in particular under congruence, so the laws of $X$ and $Y$ are incongruent. In particular, $X$ has neither the law of $Y$ nor the law of $-Y$.

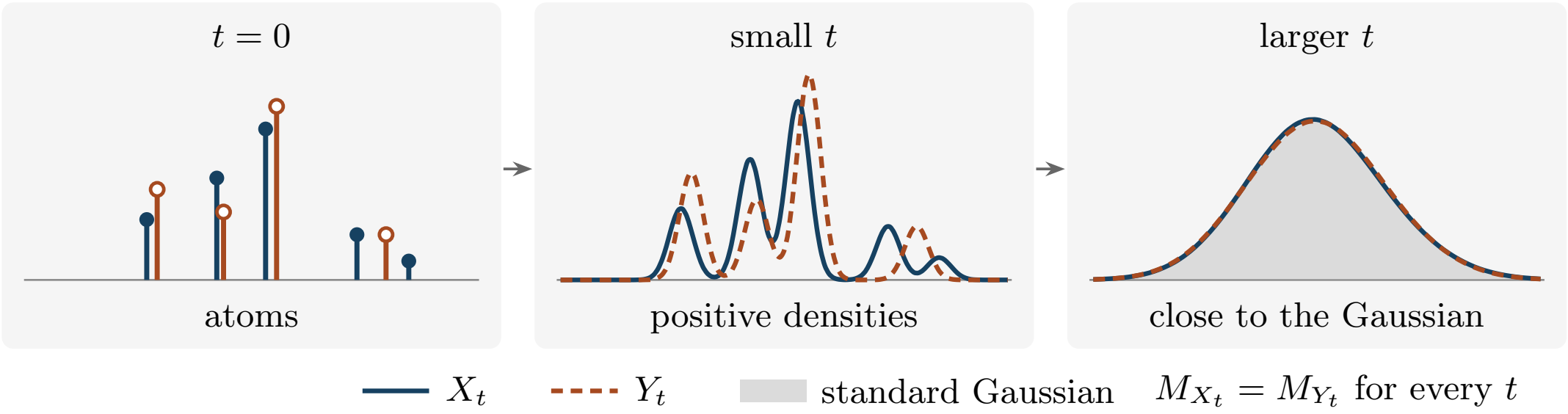
\begin{figure}[t]
\centering
\begin{tikzpicture}[x=1cm,y=1cm,one/.style={ink,line width=1.2pt},two/.style={rust,line width=1.2pt,densely dashed}]
 \newcommand{\smoothpanel}[2]{\fill[#2,rounded corners=3pt] (-2.25,-.62) rectangle (2.25,2.5); \node[figlabel,anchor=base] at (0,2.1) {#1}; \draw[black!45,line width=.5pt] (-2.05,0)--(2.05,0);}
 \begin{scope}
  \smoothpanel{$t=0$}{black!4}
  \draw[ink,line width=1.3pt] (-0.944,0)--++(0,0.544); \fill[ink] (-0.944,0.544) circle (1.9pt);
  \draw[ink,line width=1.3pt] (-0.313,0)--++(0,0.918); \fill[ink] (-0.313,0.918) circle (1.9pt);
  \draw[ink,line width=1.3pt] (0.127,0)--++(0,1.360); \fill[ink] (0.127,1.360) circle (1.9pt);
  \draw[ink,line width=1.3pt] (0.950,0)--++(0,0.408); \fill[ink] (0.950,0.408) circle (1.9pt);
  \draw[ink,line width=1.3pt] (1.417,0)--++(0,0.170); \fill[ink] (1.417,0.170) circle (1.9pt);
  \draw[rust,line width=1.3pt] (-0.850,0)--++(0,0.816); \filldraw[rust,fill=white,line width=.9pt] (-0.850,0.816) circle (1.7pt);
  \draw[rust,line width=1.3pt] (-0.252,0)--++(0,0.612); \filldraw[rust,fill=white,line width=.9pt] (-0.252,0.612) circle (1.7pt);
  \draw[rust,line width=1.3pt] (0.226,0)--++(0,1.564); \filldraw[rust,fill=white,line width=.9pt] (0.226,1.564) circle (1.7pt);
  \draw[rust,line width=1.3pt] (1.212,0)--++(0,0.408); \filldraw[rust,fill=white,line width=.9pt] (1.212,0.408) circle (1.7pt);
  \node[figlabel,anchor=base] at (0,-.42) {atoms};
 \end{scope}
 \begin{scope}[xshift=4.8cm]
  \smoothpanel{small $t$}{black!4}
  \draw[one] plot[smooth,tension=.5] coordinates {(-2.015,0.000) (-1.978,0.000) (-1.942,0.000) (-1.905,0.000) (-1.868,0.000) (-1.832,0.000) (-1.795,0.000) (-1.759,0.000) (-1.722,0.000) (-1.685,0.000) (-1.649,0.000) (-1.612,0.000) (-1.575,0.000) (-1.539,0.000) (-1.502,0.000) (-1.465,0.000) (-1.429,0.000) (-1.392,0.000) (-1.356,0.000) (-1.319,0.001) (-1.282,0.003) (-1.246,0.009) (-1.209,0.022) (-1.172,0.051) (-1.136,0.103) (-1.099,0.187) (-1.062,0.302) (-1.026,0.434) (-0.989,0.555) (-0.953,0.631) (-0.916,0.639) (-0.879,0.576) (-0.843,0.463) (-0.806,0.331) (-0.769,0.210) (-0.733,0.119) (-0.696,0.062) (-0.659,0.032) (-0.623,0.026) (-0.586,0.042) (-0.550,0.088) (-0.513,0.177) (-0.476,0.319) (-0.440,0.514) (-0.403,0.736) (-0.366,0.939) (-0.330,1.067) (-0.293,1.079) (-0.256,0.973) (-0.220,0.786) (-0.183,0.580) (-0.147,0.418) (-0.110,0.347) (-0.073,0.394) (-0.037,0.566) (0.000,0.839) (0.037,1.158) (0.073,1.440) (0.110,1.598) (0.147,1.579) (0.183,1.390) (0.220,1.089) (0.256,0.759) (0.293,0.471) (0.330,0.261) (0.366,0.128) (0.403,0.056) (0.440,0.022) (0.476,0.008) (0.513,0.003) (0.550,0.001) (0.586,0.003) (0.623,0.007) (0.659,0.018) (0.696,0.040) (0.733,0.080) (0.769,0.145) (0.806,0.232) (0.843,0.331) (0.879,0.420) (0.916,0.475) (0.953,0.478) (0.989,0.428) (1.026,0.342) (1.062,0.244) (1.099,0.157) (1.136,0.097) (1.172,0.066) (1.209,0.063) (1.246,0.083) (1.282,0.118) (1.319,0.157) (1.356,0.188) (1.392,0.201) (1.429,0.192) (1.465,0.163) (1.502,0.124) (1.539,0.083) (1.575,0.050) (1.612,0.027) (1.649,0.013) (1.685,0.005) (1.722,0.002) (1.759,0.001) (1.795,0.000) (1.832,0.000) (1.868,0.000) (1.905,0.000) (1.942,0.000) (1.978,0.000) (2.015,0.000)};
  \draw[two] plot[smooth,tension=.5] coordinates {(-2.015,0.000) (-1.978,0.000) (-1.942,0.000) (-1.905,0.000) (-1.868,0.000) (-1.832,0.000) (-1.795,0.000) (-1.759,0.000) (-1.722,0.000) (-1.685,0.000) (-1.649,0.000) (-1.612,0.000) (-1.575,0.000) (-1.539,0.000) (-1.502,0.000) (-1.465,0.000) (-1.429,0.000) (-1.392,0.000) (-1.356,0.000) (-1.319,0.000) (-1.282,0.000) (-1.246,0.001) (-1.209,0.002) (-1.172,0.007) (-1.136,0.020) (-1.099,0.049) (-1.062,0.106) (-1.026,0.206) (-0.989,0.354) (-0.953,0.541) (-0.916,0.738) (-0.879,0.895) (-0.843,0.966) (-0.806,0.928) (-0.769,0.794) (-0.733,0.605) (-0.696,0.410) (-0.659,0.248) (-0.623,0.134) (-0.586,0.069) (-0.550,0.041) (-0.513,0.045) (-0.476,0.080) (-0.440,0.150) (-0.403,0.257) (-0.366,0.397) (-0.330,0.544) (-0.293,0.665) (-0.256,0.724) (-0.220,0.701) (-0.183,0.605) (-0.147,0.468) (-0.110,0.331) (-0.073,0.234) (-0.037,0.205) (0.000,0.267) (0.037,0.436) (0.073,0.715) (0.110,1.073) (0.147,1.445) (0.183,1.734) (0.220,1.854) (0.256,1.764) (0.293,1.493) (0.330,1.126) (0.366,0.755) (0.403,0.451) (0.440,0.240) (0.476,0.114) (0.513,0.048) (0.550,0.018) (0.586,0.006) (0.623,0.002) (0.659,0.000) (0.696,0.000) (0.733,0.000) (0.769,0.000) (0.806,0.001) (0.843,0.002) (0.879,0.007) (0.916,0.017) (0.953,0.039) (0.989,0.079) (1.026,0.143) (1.062,0.230) (1.099,0.329) (1.136,0.419) (1.172,0.474) (1.209,0.479) (1.246,0.430) (1.282,0.344) (1.319,0.245) (1.356,0.155) (1.392,0.087) (1.429,0.044) (1.465,0.020) (1.502,0.008) (1.539,0.003) (1.575,0.001) (1.612,0.000) (1.649,0.000) (1.685,0.000) (1.722,0.000) (1.759,0.000) (1.795,0.000) (1.832,0.000) (1.868,0.000) (1.905,0.000) (1.942,0.000) (1.978,0.000) (2.015,0.000)};
  \node[figlabel,anchor=base] at (0,-.42) {positive densities};
 \end{scope}
 \begin{scope}[xshift=9.6cm]
  \smoothpanel{larger $t$}{black!4}
  \fill[black!14] plot[smooth] coordinates {(-2.015,0.007) (-1.914,0.012) (-1.813,0.020) (-1.713,0.032) (-1.612,0.049) (-1.511,0.074) (-1.410,0.108) (-1.310,0.154) (-1.209,0.215) (-1.108,0.291) (-1.008,0.384) (-0.907,0.493) (-0.806,0.617) (-0.705,0.752) (-0.605,0.893) (-0.504,1.032) (-0.403,1.163) (-0.302,1.275) (-0.202,1.362) (-0.101,1.417) (0.000,1.436) (0.101,1.417) (0.202,1.362) (0.302,1.275) (0.403,1.163) (0.504,1.032) (0.604,0.893) (0.705,0.752) (0.806,0.617) (0.907,0.493) (1.008,0.384) (1.108,0.291) (1.209,0.215) (1.310,0.154) (1.411,0.108) (1.511,0.074) (1.612,0.049) (1.713,0.032) (1.813,0.020) (1.914,0.012) (2.015,0.007)} -- cycle;
  \draw[one] plot[smooth,tension=.5] coordinates {(-2.015,0.004) (-1.923,0.008) (-1.832,0.013) (-1.740,0.021) (-1.649,0.034) (-1.557,0.052) (-1.465,0.078) (-1.374,0.114) (-1.282,0.160) (-1.191,0.220) (-1.099,0.295) (-1.008,0.385) (-0.916,0.489) (-0.824,0.607) (-0.733,0.735) (-0.641,0.869) (-0.550,1.004) (-0.458,1.131) (-0.366,1.245) (-0.275,1.339) (-0.183,1.406) (-0.092,1.441) (0.000,1.444) (0.092,1.414) (0.183,1.354) (0.275,1.268) (0.366,1.164) (0.458,1.047) (0.550,0.924) (0.641,0.801) (0.733,0.683) (0.824,0.573) (0.916,0.472) (1.008,0.383) (1.099,0.305) (1.191,0.239) (1.282,0.184) (1.374,0.138) (1.465,0.101) (1.557,0.073) (1.649,0.051) (1.740,0.035) (1.832,0.023) (1.923,0.015) (2.015,0.009)};
  \draw[two] plot[smooth,tension=.5] coordinates {(-2.015,0.004) (-1.923,0.008) (-1.832,0.013) (-1.740,0.022) (-1.649,0.035) (-1.557,0.054) (-1.465,0.081) (-1.374,0.118) (-1.282,0.166) (-1.191,0.227) (-1.099,0.303) (-1.008,0.393) (-0.916,0.496) (-0.824,0.611) (-0.733,0.735) (-0.641,0.863) (-0.550,0.991) (-0.458,1.112) (-0.366,1.222) (-0.275,1.313) (-0.183,1.381) (-0.092,1.422) (0.000,1.432) (0.092,1.411) (0.183,1.360) (0.275,1.282) (0.366,1.183) (0.458,1.069) (0.550,0.946) (0.641,0.821) (0.733,0.698) (0.824,0.583) (0.916,0.478) (1.008,0.385) (1.099,0.304) (1.191,0.236) (1.282,0.179) (1.374,0.133) (1.465,0.096) (1.557,0.068) (1.649,0.047) (1.740,0.032) (1.832,0.021) (1.923,0.013) (2.015,0.008)};
  \node[figlabel,anchor=base] at (0,-.42) {close to the Gaussian};
 \end{scope}
 \foreach \x in {2.4,7.2} \draw[-{Stealth[length=5pt]},black!60,line width=.7pt] (\x-.13,1)--++(.26,0);
 \draw[one] (1.0,-1.0)--++(.6,0) node[right,black,figlabel] {$X_t$}; \draw[two] (2.7,-1.0)--++(.6,0) node[right,black,figlabel] {$Y_t$};
 \fill[black!14] (4.4,-1.1) rectangle ++(.6,.2); \node[figlabel,anchor=west] at (5.0,-1.0) {standard Gaussian}; \node[figlabel,anchor=west] at (8.0,-1.0) {$M_{X_t}=M_{Y_t}$ for every $t$};
\end{tikzpicture}
\caption{Smoothing (schematic). For $0<t<1$ both atomic laws are contracted by the factor $\sqrt{1-t}$ and then
convolved with $\gamma_t$. The resulting laws have smooth densities and the same MMSE function. They approach the
standard Gaussian as $t\uparrow1$, but they are never congruent.}
\label{fig:smoothing}
\end{figure}

\emph{Smoothing.} To obtain smooth densities (Figure~\ref{fig:smoothing}), we first record how the MMSE transforms
under Gaussian convolution. Let $U$ have finite second moment and let $G$ be a standard
Gaussian independent of $U$. For $t>0$ and $s\ge0$,
\begin{equation}\label{heat}
 M_{U+\sqrt t\,G}(s)=\frac t{1+st}+\frac1{(1+st)^2}\,M_U\Big(\frac s{1+st}\Big).
\end{equation}
Indeed, let $V=U+\sqrt t\,G$ and $\mathcal Y=\sqrt s\,V+Z$. Conditionally on $U$, the
pair $(V,\mathcal Y)$ is Gaussian, with
\[
 \E[V\mid U,\mathcal Y]=\frac{U+t\sqrt s\,\mathcal Y}{1+st},\qquad
 \Var(V\mid U,\mathcal Y)=\frac t{1+st}.
\]
By the conditional variance formula
$\Var(V\mid\mathcal Y)=t/(1+st)+(1+st)^{-2}\Var(U\mid\mathcal Y)$. Since
$\mathcal Y=\sqrt s\,U+\sqrt{1+st}\,Z'$ with a standard Gaussian $Z'$ independent of
$U$, estimating $U$ from $\mathcal Y$ has signal-to-noise ratio $s/(1+st)$. This proves
\eqref{heat}.

Let $0<t<1$, let $X_t,Y_t$ be as in Theorem~\ref{main}, and apply \eqref{heat} to $U=\sqrt{1-t}\,X$ and to $U=\sqrt{1-t}\,Y$. By
\eqref{copy} these two variables have the same MMSE, so $M_{X_t}=M_{Y_t}$, and both
$X_t$ and $Y_t$ have mean $0$ and variance $1$. The factor $\e^{-t\xi^2/2}$ in the
characteristic functions of $X_t$ and $Y_t$ is even in $\xi$ and has no zeros. If the laws of $X_t$ and $Y_t$ were
congruent, then we could cancel this factor, and the laws of $X$ and $Y$ would be congruent. Hence $X_t$ has neither the law of $Y_t$ nor the
law of $-Y_t$.

Write $\phi_t$ for the density of $\sqrt t\,G$. The density of $X_t$ is
$\E\,\phi_t(x-\sqrt{1-t}\,X)$, which is strictly positive and bounded by
$(2\pi t)^{-1/2}$. For every $r>0$, on the strip $|\im z|\le r$ we have $|\phi_t(z-u)|\le(2\pi t)^{-1/2}\e^{r^2/(2t)}$ for all real $u$, so the density extends
to an entire function.

Finally let $\frac12\le t<1$ and $U=\sqrt{1-t}\,X$. Since $\e^v\ge1+v$ and $\E U=0$,
\begin{align*}
 \E\,\phi_t(x-U)&=\phi_t(x)\,\E\exp\Big(\frac{2xU-U^2}{2t}\Big)\\
 &\ge\phi_t(x)\Big(1-\frac{1-t}{2t}\Big)\ge t\,\phi_t(x).
\end{align*}
Since the standard Gaussian density also satisfies
$\phi_1\ge\sqrt t\,\phi_t\ge t\,\phi_t$, both densities dominate the subprobability
density $t\,\phi_t$ of mass $t$, so their total variation distance is at most $1-t$. The
same argument applies to $Y_t$, completing the proof of Theorem~\ref{main} assuming
Proposition~\ref{synthesis}.\qed

\begin{remark}[High moments]\label{highmoments}\lean{main}
Let $X'$ be any of the variables $X$, $Y$, $X_t$ and $Y_t$ of Theorem~\ref{main}. Then
$\E|X'|^p=\infty$ for every real $p\ge8000$. Indeed, by Proposition~\ref{onestep} the $k$th step adds to each measure a mass of at least $\e^{-2000L_k}$ beyond $2\e^{L_k/4}$. Its contribution to the absolute moment of
order $p$ is at least $2^p\e^{(p/4-2000)L_k}\ge2^p$, and the measures added at different
steps have disjoint supports. The limit measures therefore have an infinite absolute moment of order $p$, and this persists under affine
changes of variables with nonzero slope and, by conditioning on $G$, under smoothing. The number
$8000$ is not optimized, and we do not know whether there are counterexamples with finite moments of all orders.
\end{remark}

\begin{remark}[Higher dimension]\label{dimension}\leantable
Let $n\ge2$ and let $\mathbf X=(X,0,\dots,0)$, $\mathbf Y=(Y,0,\dots,0)$ in $\R^n$, with
$X,Y$ as in Theorem~\ref{main}. In standard Gaussian noise on $\R^n$, the last $n-1$ coordinates of the observation are
independent of the first one and of $X$. They carry no information, so the MMSE of
$\mathbf X$ is $M_X$, and it coincides with that of $\mathbf Y$. An isometry of $\R^n$
that maps the law of $\mathbf X$ to that of $\mathbf Y$ would map almost every point with respect to the first law into the first coordinate axis, and would therefore induce a congruence
between $X$ and $Y$. Finally, the density of the heat flow in $\R^n$ started from the law
of $\mathbf X$ is the product of the density on the line and a Gaussian density that
does not depend on $X$. Its entropy is therefore $h(X+\sqrt t\,Z)$ plus a term that does
not depend on $X$, and by Corollary~\ref{entropy} the heat flows started from the two
laws have the same entropy at all positive times.
\end{remark}

\section{The response to a rare atom}\label{packets}

We now construct the pairs of laws used in Proposition~\ref{synthesis}. Into a fixed
measure we insert an atom of small mass between two neighboring sites, and in a second copy
of the measure we change the masses at the existing sites so that the moments match.

\subsection{The packets}\label{packetdef}
\begin{figure}[t]
\centering
\begin{tikzpicture}[x=1cm,y=1cm]
 \newcommand{\terms}[2]{
  \fill[rust!30] plot[domain=-1.75:1.75,samples=90,variable=\y]
   (\y,{1.6*.18*exp(-#1*\y*\y/2)})--(1.75,0)--(-1.75,0)--cycle;
  \draw[ink,line width=1pt] plot[domain=-1.75:1.75,samples=90,variable=\y]
   (\y,{1.6*exp(-#1*(\y+1)^2/2)});
  \draw[ink,line width=1pt] plot[domain=-1.75:1.75,samples=90,variable=\y]
   (\y,{1.6*exp(-#1*(\y-1)^2/2)});
  \draw[rust,line width=1pt] plot[domain=-1.75:1.75,samples=90,variable=\y]
   (\y,{1.6*.18*exp(-#1*\y*\y/2)});
  \draw[axis] (-1.9,0)--(2.05,0) node[right,figlabel,black]{$y$};
  \foreach \u in {-1,0,1} \draw[black!60] (\u,.05)--(\u,-.05) node[below,figlabel,black]{$\u$};
  \node[figlabel] at (0,2.15) {#2};}
 \terms{2}{$s<2N$}
 \begin{scope}[xshift=4.75cm]\terms{11}{$s>2N$}\end{scope}
 \begin{scope}[xshift=7.75cm]
  \draw[axis] (0,0)--(4.5,0) node[right,figlabel,black]{$s$};
  \draw[axis] (0,0)--(0,2.05);
  \draw[densely dotted,black!60] (2.1,0)--(2.1,.8)--(0,.8);
  \draw[densely dotted,black!60] (0,1.6)--(4.2,1.6);
  \draw[line width=1.1pt] plot[domain=0:4.2,samples=90,variable=\x]
   (\x,{1.6/(1+exp(5*\x/2.1-5))});
  \node[left,figlabel] at (0,1.6) {$1$};
  \node[left,figlabel] at (0,.8) {$\tfrac12$};
  \node[below,figlabel] at (2.1,-.02) {$2N$};
  \node[figlabel,ink] at (.95,1.2) {$\pm1$};
  \node[figlabel,rust] at (3.35,.42) {$0$};
  \node[figlabel] at (2.1,2.15) {$1/(1+\mathrm e^{s/2-N})$};
 \end{scope}
\end{tikzpicture}
\caption{The rare atom between its two neighbors. The curves in the first two panels are
the terms $p(u)\e^{-s(y-u)^2/2}$ of $D_{P_N}(s,y)$ for $u=-1,0,1$, where
$p(u)$ is the mass at $u$. Near $y=0$ the shaded term of the rare atom is smaller
than the sum of the other two for $s<2N$ and larger for $s>2N$. The last panel shows, for these three sites, the
conditional probability that an observation at $y=0$ comes from $\pm1$. It is drawn for a larger
$N$ than the first two.}
\label{fig:rare}
\end{figure}
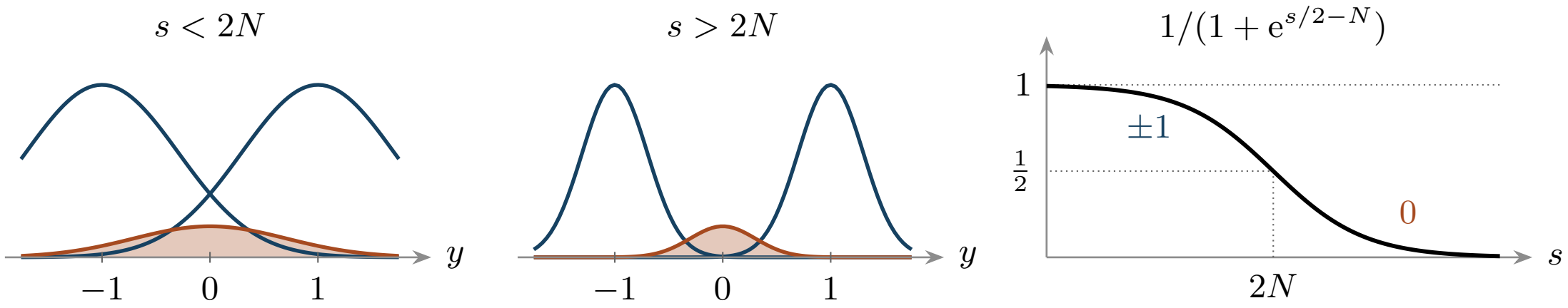

Consider the sites $-1,0,1,\dots,m-1$. We call the $m$ nonzero sites \emph{ordinary} and
let $P_0$ be the uniform probability measure on them. Let
\[
 \nu=\sum_{j=0}^m(-1)^{m-j}\binom mj\delta_{j-1},\qquad
 V=\delta_0-\frac{\nu}{\nu(\{0\})}.
\]
Then $V$ is a signed measure on the ordinary sites that matches $m$ moments with
$\delta_0$, because the moments of $\nu$ of degree less than $m$ vanish. Put
$a=2P_0(\{1\})=2/m$ and, for real $N>0$,
\begin{equation}\label{packet}
 q_N=a\e^{-N},\qquad P_N=P_0+q_N\delta_0,\qquad Q_N=P_0+q_NV .
\end{equation}
For large $N$, both $P_N$ and $Q_N$ are positive measures of mass $1+q_N$ that match $m$
moments. Let
\[
 T_N=b_{P_N}-b_{Q_N},\qquad t_N=\wt{T_N}.
\]
Figure~\ref{fig:rare} shows the effect of the atom at $0$. For an observation near $0$ it
has less weight than the two neighbors together while $s<2N$, and more when $s>2N$.

We do not normalize $P_N$ and $Q_N$ until the end of Section~\ref{approximation}. We fix
three more constants,
\[
 \sk=250000,\qquad \sw=200000,\qquad \sh=100000 .
\]
In Section~\ref{approximation} we use rectangles of half-width $\sw$ and half-height
$\sh$ in the frequency plane. The estimates for the transforms of $T_N$ in this section hold on larger rectangles, with
$\sk$ in place of $\sw$ and $\sh$. What matters is that $\sk<(m-2)/3$. This is used in the proof of \eqref{gate}, and it implies
the condition $\sk+2<m/2$ in the proof of Lemma~\ref{upper}\ref{up1}, so that matching $m$ moments controls these
transforms in the strip $|\im\zeta|\le\sk$. Constants may depend on $\sk$, $\sw$ and $\sh$.

\subsection{Upper bounds}
We first record upper bounds for the transforms of $T_N$ and of the profile differences
$b_P-b_Q$ of admissible pairs.

\begin{lemma}\label{upper}
\begin{enumerate}
\item\label{up1}\lean{packet} For all sufficiently large $N$ the function $t_N$ is holomorphic near
the strip $|\im\zeta|\le\sk$, and for $u\in\R$ and $|\eta|\le\sk$
\begin{equation}\label{packetEst}
 |t_N(u+\ii\eta)|\le\poly(N)\,\e^{-N}\exp\Big(-\frac{\pi|u|}{N+C\log N}\Big).
\end{equation}
In particular $\|T_N\|_\G\le\poly(N)$.
\item\label{up2}\lean{jfour} For all sufficiently large $L$ and every pair $(P,Q)$ admissible at
scale $L$, the transform of $f=b_P-b_Q$ is holomorphic near the strip
$|\im\zeta|\le\sh$, and for $u\in\R$ and $|\eta|\le\sh$
\begin{equation}\label{prepEst}
 |\wt f(u+\ii\eta)|\le\exp\Big(100L-\frac{\pi|u|}{6L}\Big).
\end{equation}
\end{enumerate}
\end{lemma}

\begin{proof}
\ref{up1} The measures $P_N,Q_N$ belong to $\cP_\kappa$ with $\kappa=N+C$. Let
$s\in\cS_\kappa$ and put $d=m+1$, so that all sites lie in $[-d,d]$. We claim that
\begin{equation}\label{packetpoint}
 |B_{P_N}(s)-B_{Q_N}(s)|\le\poly(N)\,\e^{-N}\min\big(|s|^{\sk+2},|s|^{-\sk-2}\big).
\end{equation}
If $|s|\le d^{-2}$, then \eqref{cancel} with one group gives the bound
$\poly(N)q_N|s|^{m/2}$, and $m/2>\sk+2$. If $d^{-2}\le|s|\le256N$, we use \eqref{two}:
both conditional means are bounded by $\poly(N)$ because of \eqref{guard}, $\|P_N-Q_N\|_\TV\le Cq_N$, and $\int\e^{-S(y-u)^2/2}\dd y=\sqrt{2\pi/S}$ with $S=\re s$. Hence
the left side of \eqref{packetpoint} is at most $\poly(N)q_N|s|$, which suffices because
every fixed power of $|s|^{\pm1}$ is at most $\poly(N)$ in this range. Finally, if
$|s|\ge256N$, then \eqref{spacing} with $\delta=1$ bounds each risk by
\[
 \poly(N)\e^{-|s|/128}\le\poly(N)\,\e^{-N}\e^{-|s|/256},
\]
and the last factor absorbs $|s|^{\sk+2}$. This proves \eqref{packetpoint}.

For $|\eta|\le\sk+1$ and $s=\e^{x+\ii v}$ with $|v|\le\theta_\kappa$,
\eqref{packetpoint} implies $\e^{\eta x}|T_N(x+\ii v)|\le\poly(N)\e^{-N}\e^{-|x|}$.
Since $\pi/\theta_\kappa\le N+C\log N$, Lemma~\ref{shift} gives \eqref{packetEst} and
the holomorphy, and \eqref{weightloss} gives the bound for $\|T_N\|_\G$.

\ref{up2} Now $P,Q\in\cP_\kappa$ with $\kappa=5L$, and all sites lie within
$\rho=\e^{L/3000}$ of the origin. Put $x_0=2L/3000$, so that $\rho^2=\e^{x_0}$, and let
$x+\ii v$ be in the strip $|v|\le\theta_\kappa$. By \eqref{cancel} and the two cases
$\delta=0$ and $\delta=\e^{-L/3000}$ of \eqref{spacing},
\[
 |f(x+\ii v)|\le\poly(L)
 \begin{cases}
 \e^{m(x+x_0)/2}&(x\le-x_0),\\
 1&(|x|\le x_0),\\
 \exp(-\e^{x-x_0}/128)&(x\ge x_0).
 \end{cases}
\]
We now multiply by $\e^{(\sh+2)|x|}$: since $m/2>\sh+2$, the first line is largest at
$x=-x_0$, while in the third line the substitution $x=x_0+r$ shows that
$\e^{(\sh+2)r}\exp(-\e^r/128)$ is bounded for $r\ge0$. We obtain
\[
 \e^{(\sh+2)|x|}|f(x+\ii v)|\le\poly(L)\,\e^{(\sh+2)x_0}\le\e^{99L},
\]
as $2(\sh+2)/3000<67$. For $|\eta|\le\sh+1$ apply \eqref{horizontal} and
$\theta_{5L}\ge\pi/(6L)$.
\end{proof}

\subsection{Lower bounds}
A translate $T_N(\cdot-v)$ has the transform $\e^{-\ii v\zeta}t_N(\zeta)$. To cancel
$\wt f$ near a frequency $\omega$ at small cost in mass we need a transform $t_N$ of
size about $1/W(\omega)$ there. For $\omega=N^2/\pi$ the quantity $1/W(\omega)$ is
$\e^{-2N}$. For bounded frequencies we use a combination of two transforms.

\begin{lemma}\label{nonvanish}
\begin{enumerate}
\item\label{nv1}\lean{moving} There is a constant $J$ such that for all sufficiently large $N$
\begin{equation}\label{high}
 |t_N(\zeta)|\ge N^{-J}\e^{-2N}\qquad\text{if }\
 \Big|\re\zeta-\frac{N^2}\pi\Big|\le\sk,\quad|\im\zeta|\le\sk .
\end{equation}
\item\label{nv2}\lean{gap} For every compact subset $E$ of the strip $|\im\zeta|\le\sk$ there is a
number $h>1$ such that for all sufficiently large $N$
\begin{equation}\label{low}
 \frac{t_N(\zeta)}{q_N}-\frac{t_{hN}(\zeta)}{q_{hN}}\ne0\qquad(\zeta\in E).
\end{equation}
\end{enumerate}
\end{lemma}

The first part is proved in Section~\ref{residue}. In the rest of this section we derive
a formula for the response to the new atom and prove the second part.

\subsection{Insertion of the central atom}\label{insert}
To isolate the effect of inserting the atom at $0$, we decompose
\begin{equation}\label{split}
 T_N(\log s)=G_N(s)+\cE_N(s),\qquad
 G_N=B_{P_N}-B_{P_0},\quad \cE_N=B_{P_0}-B_{Q_N}.
\end{equation}
The function $\cE_N$ is a harmless error, since only the masses of existing sites
change. For real $s>0$ we have
\begin{equation}\label{ordinary}
 |\cE_N(s)|\le Cq_N\e^{-s/128}.
\end{equation}
Indeed $(1-Cq_N)P_0\le Q_N\le(1+Cq_N)P_0$, so $|\cE_N|\le Cq_NB_{P_0}$ by
Lemma~\ref{elementary}\ref{el2} and homogeneity, and \eqref{spacing} applies to $P_0$
with a fixed $\kappa$.

To compute $G_N$ let
\[
 \Phi(s,z)=\int\e^{uz-su^2/2}\dd P_0(u).
\]
With $z=sy$ we have $D_{P_0}(s,y)=\e^{-z^2/(2s)}\Phi(s,z)$, so differentiation in $z$
produces the first and second moments. Writing a prime for $\partial_z$, we obtain from
\eqref{algebraic} with $a=0$ that $R_{P_0}$ equals
$\e^{-z^2/(2s)}(\Phi''-(\Phi')^2/\Phi)$. A new atom at $0$ of mass $q=q_N$ replaces the
denominator $\Phi$ by $\Phi+q$ and changes neither $\Phi'$ nor $\Phi''$. Consequently
\begin{equation}\label{G}
 G_N(s)=\frac{q\sqrt s}{\sqrt{2\pi}}\int_\R\e^{-z^2/(2s)}
 \Big(\frac{\Phi'}{\Phi}\Big)^2\frac{\Phi}{\Phi+q}\dd z\qquad(s>0).
\end{equation}
The sites $\pm1$ alone contribute $\Phi_*(s,z)=a\,\e^{-s/2}\cosh z$ to $\Phi$. If we
keep only them, we obtain the model
\begin{equation}\label{model}
 G_N^*(s)=\frac{q\sqrt s}{\sqrt{2\pi}}\int_\R
 \frac{\e^{-z^2/(2s)}\tanh^2z}{1+\exp(s/2-N-\log\cosh z)}\dd z .
\end{equation}

In Section~\ref{residue} we move the contour of the Mellin integral beyond the sector
$\cS_\kappa$ with $\kappa$ close to $N$, in which the estimates of
Section~\ref{estimates} control $P_N$. The next lemma gives the continuation to a sector
of fixed opening as long as $\re s\le\frac32N$. It also compares $G_N$ with the model.

\begin{lemma}\label{replace}\lean{jreplace}
There is a fixed $c_0>0$ such that for all sufficiently large $N$ the functions $G_N$,
$G_N^*$ and $\cE_N$ extend holomorphically to a neighborhood of the truncated sector
\begin{equation}\label{truncated}
 \{s=S+\ii T:\ 0<S\le\tfrac32N,\ |T|\le c_0S\}
\end{equation}
in the right half-plane, where $G_N^*$ is still given by \eqref{model}. In
\eqref{truncated} the conditional means of $P_N$ and $Q_N$ are bounded by $C$. For $s$
in \eqref{truncated} and for all real $s>0$,
\begin{equation}\label{replacement}
 |G_N(s)-G_N^*(s)|\le Cq_N|s|\,\e^{-S}.
\end{equation}
\end{lemma}

\begin{proof}
We first establish the holomorphy and the conditional-mean bounds. For fixed $\kappa_0$
large enough, $P_0$, its restriction to $\{-1,1\}$ and all $Q_N$ with $N$ large belong
to $\cP_{\kappa_0}$; choosing $c_0$ smaller than the slope of $\cS_{\kappa_0}$, we see
that \eqref{guard} holds for these measures in $|T|\le c_0S$ with a constant $c>0$. In
particular, with $z=sy$ for real $y$,
\begin{equation}\label{phiguard}
 |\Phi(s,sy)|\ge c\,\e^{-S/2+S|y|},\qquad|\Phi_*(s,sy)|\ge c\,\e^{-S/2+S|y|}.
\end{equation}
To see this, factor $\e^{-Sy^2/2}$ out of $D_{P_0}(S,y)$ and keep the site $1$ or $-1$
that is nearer to $y$. In the range $S\le\frac32N$ we obtain
\[
 \Big|\frac q{\Phi(s,sy)}\Big|\le C\e^{-N+S/2-S|y|}\le C\e^{-N/4},
\]
and the same for $\Phi_*$. For large $N$ the moduli $|\Phi+q|$ and $|\Phi_*+q|$ are
therefore at least half as large as $|\Phi|$ and $|\Phi_*|$. This lower bound controls
the conditional means of $P_N$, while those of $Q_N$ are bounded by \eqref{guard}. It
also shows that the integrals \eqref{G} and \eqref{model}, written in the variable
$y=z/s$, are holomorphic near \eqref{truncated}. In \eqref{model} we may also integrate
over real $z$: for $S\le\frac32N$ the exponential in the denominator then has modulus at
most $\e^{-N/4}$, so this integral is holomorphic as well, and the two forms agree for
real $s$.

Next we prove \eqref{replacement}. Let $\Phi_r=\Phi-\Phi_*$ be the contribution of
the sites with $|u|\ge2$. If $|y|\le\frac32$ and $|u|\ge2$, then
\[
 \Big(|u||y|-\frac{u^2}2\Big)-\Big(|y|-\frac12\Big)
 =(|u|-1)\Big(|y|-\frac{|u|+1}2\Big)\le|y|-\frac32 ,
\]
so $\Phi_r(s,sy)$ and $\Phi_r'(s,sy)$ are bounded by $C\e^{S(|y|-3/2)}\e^{S(|y|-1/2)}$.
Apart from the Gaussian factor $\e^{-z^2/(2s)}$, the integrand of \eqref{G} is the
product of the bounded functions $(\Phi'/\Phi)^2$ and $\Phi/(\Phi+q)$. On replacing $\Phi$ by $\Phi_*$ these change according to
\[
 \frac{\Phi'}\Phi-\frac{\Phi_*'}{\Phi_*}
 =\frac{\Phi_r'\Phi_*-\Phi_*'\Phi_r}{\Phi\,\Phi_*},\qquad
 \frac\Phi{\Phi+q}-\frac{\Phi_*}{\Phi_*+q}=\frac{q\,\Phi_r}{(\Phi+q)(\Phi_*+q)} .
\]
By \eqref{phiguard} both differences have modulus at most $C\e^{S(|y|-3/2)}$ for $|y|\le\frac32$;
for real $s$, including $s>\frac32N$, we use the positivity of all terms instead of the
bounds for $q/\Phi$ and $q/\Phi_*$. For $|y|>\frac32$ this bound on both differences
holds trivially. Since $\dd z=s\dd y$, we conclude that
\[
 |G_N(s)-G_N^*(s)|\le Cq|s|^{3/2}\int_\R\e^{-Sy^2/2+S|y|-3S/2}\dd y .
\]
The integral is at most $2\sqrt{2\pi/S}\,\e^{-S}$. This proves \eqref{replacement}.
Finally $\cE_N$ is holomorphic near \eqref{truncated} because
$P_0,Q_N\in\cP_{\kappa_0}$.
\end{proof}

\subsection{Bounded frequencies}
We prove Lemma~\ref{nonvanish}\ref{nv2}. For $s>0$ let
\[
 U_N(s)=\frac{T_N(\log s)}{q_Ns},\qquad\text{so that}\qquad
 \frac{t_N(\zeta)}{q_N}=\int_0^\infty s^{-\ii\zeta}\,U_N(s)\dd s .
\]
We shall see that $U_N(Nv)$ tends to $1$ for $v<2$ and to $0$ for $v>2$. A
single transform does not suffice, because $v^{-\ii\zeta}$ is not integrable at $v=0$
when $\im\zeta\le-1$. In the difference of two transforms the contribution near $v=0$ cancels. Fix $h>1$.
We claim that, uniformly for $\zeta\in E$,
\begin{equation}\label{gate}
 N^{-1+\ii\zeta}\Big(\frac{t_N(\zeta)}{q_N}-\frac{t_{hN}(\zeta)}{q_{hN}}\Big)
 \longrightarrow-\int_2^{2h}v^{-\ii\zeta}\dd v\qquad(N\to\infty).
\end{equation}
Substitute $s=Nv$. The left side is the integral over $v>0$ of
$v^{-\ii\zeta}\,(U_N-U_{hN})(Nv)$, and $|v^{-\ii\zeta}|\le\max(v^\sk,v^{-\sk})$.

\emph{Pointwise limit.} In \eqref{model} put $z=\sqrt s\,w$. Then
\[
 \frac{G_N^*(Nv)}{q_NNv}=\int_\R\phi(w)\,
 \frac{\tanh^2(\sqrt{Nv}\,w)}{1+\exp\big(N(\frac v2-1)-\log\cosh(\sqrt{Nv}\,w)\big)}\dd w .
\]
Since $\log\cosh(\sqrt{Nv}\,w)=O(\sqrt{Nv}\,|w|)$, dominated convergence shows that this
integral tends to $1$ for $v<2$ and to $0$ for $v>2$. By \eqref{replacement} and
\eqref{ordinary} the same limits hold for $U_N(Nv)$. In the same way $U_{hN}(Nv)$
tends to $1$ for $v<2h$ and to $0$ for $v>2h$, so
$(U_N-U_{hN})(Nv)\to-\mathbf 1_{(2,2h)}(v)$ for $v\notin\{2,2h\}$.

\emph{Domination.} All $s$ are now real, so the denominators are positive by Remark~\ref{realguard} and the means lie in the convex hull of the sites. By \eqref{two},
\begin{equation}\label{Uformula}
 U_N(s)=\sqrt{\frac s{2\pi}}\int_\R\int(u-m_{P_N})(u-m_{Q_N})\,\e^{-s(y-u)^2/2}
 \dd(\delta_0-V)(u)\dd y ,
\end{equation}
where the means are taken at $(s,y)$. Hence $|U_N|\le C$ on $(0,\infty)$. To justify
passing to the limit under the integral sign, we split the domain into the four ranges
$0<s\le1$, $1\le s\le N$, $N\le s\le256hN$ and $s\ge256hN$. In terms of $v=s/N$ the last two are $1\le v\le256h$ and $v\ge256h$.

If $0<s\le N$, then $\Phi(s,sy)\ge a\e^{-s/2}$ and $q_N/\Phi\le\e^{-N/2}$, so the conditional mean
$m_{P_N}$ differs from $m_{P_0}$ by at most $C\e^{-N/2}$, while $m_{Q_N}$
differs from $m_{P_0}$ by at most $Cq_N$. The same estimates hold with $hN$ in place
of $N$, and since the signed measure in \eqref{Uformula} does not depend on $N$,
\[
 |U_N(s)-U_{hN}(s)|\le C\e^{-N/2}\qquad(0<s\le N).
\]
For $0<s\le1$ we also have $|U_N(s)|\le\poly(N)s^{m/2-1}$. With $d=m+1$, this follows from \eqref{cancel} with $\kappa=N+C$ when $s\le d^{-2}$, and from boundedness for larger $s$. A weighted geometric mean of the last two bounds is
\[
 |U_N(s)-U_{hN}(s)|\le\poly(N)\,\e^{-N/6}s^{(m-2)/3}\qquad(0<s\le1).
\]
Since $(m-2)/3>\sk$, the contribution of $s\le1$ to the integral is at most
$\poly(N)\e^{-N/6}$, and that of $1\le s\le N$ is at most $\poly(N)\e^{-N/2}$. On
$1\le v\le256h$ the integrand is bounded, so dominated convergence applies. Finally, for
$v\ge256h$, \eqref{spacing} implies that the four risks $B_{P_N}$, $B_{Q_N}$, $B_{P_{hN}}$ and $B_{Q_{hN}}$ at $s=Nv$ are at most $\poly(N)\,\e^{-Nv/128}$. Since $hN\le Nv/256$, we obtain
$|U_N(Nv)|+|U_{hN}(Nv)|\le\poly(N)\,\e^{hN-Nv/128}\le\poly(N)\,\e^{-Nv/256}$, so this tail also tends to
zero. Combining the four ranges proves \eqref{gate}.

\emph{Conclusion.} Choose $h>1$ so close to $1$ that $(v/2)^{-\ii\zeta}$ has real part
at least $\frac12$ for all $v\in[2,2h]$ and $\zeta\in E$. Then the limit in \eqref{gate}
has modulus at least $(h-1)\min_{\zeta\in E}|2^{-\ii\zeta}|>0$, and \eqref{low} follows
for large $N$.

\section{The lower bound at a moving frequency}\label{residue}

In this section we prove \eqref{high}. Write
\[
 \zeta=\omega+\ii\eta,\qquad\Big|\omega-\frac{N^2}\pi\Big|\le\sk,\quad|\eta|\le\sk,\qquad
 \lambda=-\frac12-\ii\zeta .
\]
All estimates are uniform for these $\zeta$, and $N$ is taken sufficiently large. For
$\re s>0$ we have
\begin{equation}\label{modulus}
 |s^{-\ii\zeta}|=|s|^\eta\,\e^{\omega\arg s},
\end{equation}
so moving $s$ below the real axis produces decay. The transform of the packet is the
Mellin integral
\begin{equation}\label{mellin}
 t_N(\zeta)=\int_0^\infty s^{-1-\ii\zeta}\big(G_N+\cE_N\big)(s)\dd s ,
\end{equation}
with $G_N,\cE_N$ from \eqref{split}. The logistic factor in the model \eqref{model} has
its first pole below the real axis at $s=2(N+\log\cosh z)-2\pi\ii$. At $z=0$ the
argument of this pole is $-\arctan(\pi/N)$, and \eqref{modulus} gives a contribution of
size $\e^{-N}$, up to powers of $N$. With the factor $q_N$ this is the size
$\e^{-2N}$ claimed in \eqref{high}. The proof has three steps: we reduce to the model on
a contour starting at $\re s=\frac32N$, shift the contour across the first pole, and
integrate the residue over $z$. The last step is the delicate one, because the residues
at different $z$ cancel to a large extent and $\tanh^2z$ vanishes at $z=0$, where the
main contribution arises.

\subsection{Reduction to the model}
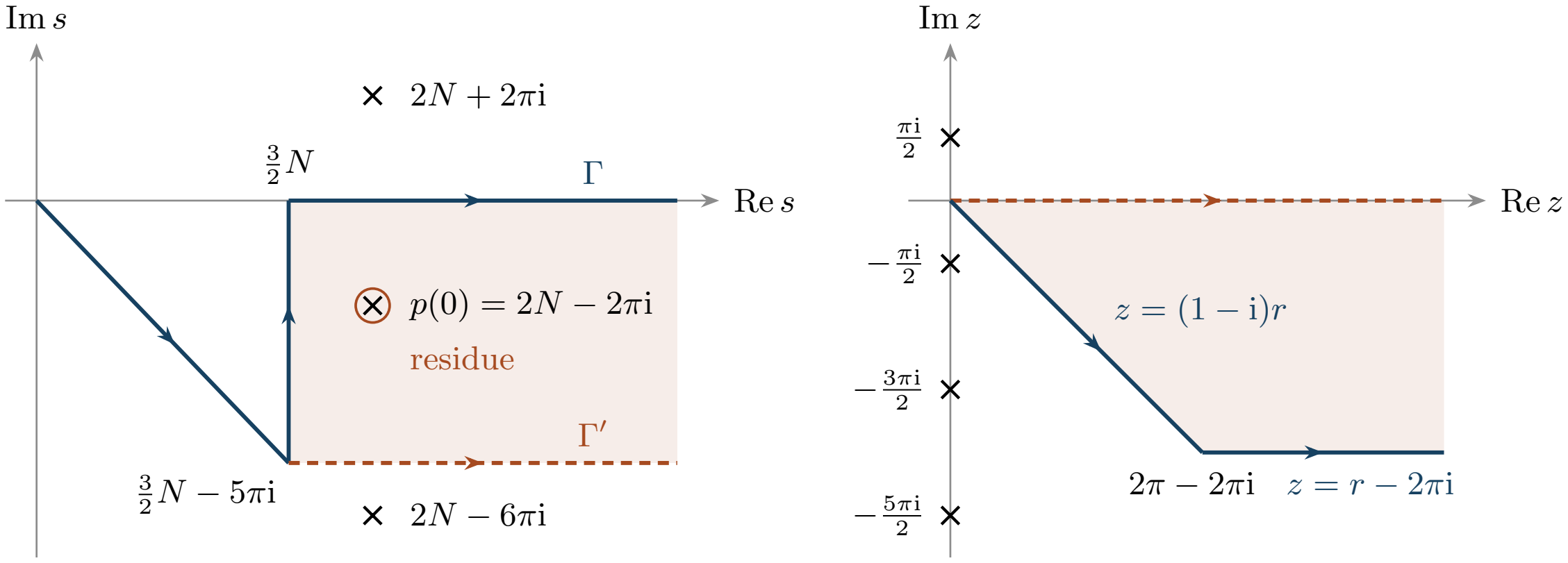
\begin{figure}[t]
\centering
\begin{tikzpicture}[x=1cm,y=1cm]
 \begin{scope}
  \fill[rust!10] (2.4,0) rectangle (6.1,-2.5);
  \draw[axis] (-.3,0)--(6.5,0) node[right,figlabel,black]{$\operatorname{Re}s$};
  \draw[axis] (0,-3.4)--(0,1.5) node[above,figlabel,black]{$\operatorname{Im}s$};
  \draw[curve,mid arrow=.55] (0,0)--(2.4,-2.5);
  \draw[curve,mid arrow=.6] (2.4,-2.5)--(2.4,0);
  \draw[curve,mid arrow=.5] (2.4,0)--(6.1,0);
  \draw[other,mid arrow=.5] (2.4,-2.5)--(6.1,-2.5);
  \foreach \y in {1,-1,-3} {\figcross{3.2,\y}}
  \draw[rust,line width=.7pt] (3.2,-1) circle (4.6pt);
  \node[figlabel,right] at (3.42,1) {$2N+2\pi\mathrm i$};
  \node[figlabel,right] at (3.42,-1) {$p(0)=2N-2\pi\mathrm i$};
  \node[figlabel,rust,right] at (3.42,-1.5) {residue};
  \node[figlabel,right] at (3.42,-3) {$2N-6\pi\mathrm i$};
  \node[figlabel,above] at (2.4,.02) {$\tfrac32N$};
  \node[figlabel,above,ink] at (5.3,.02) {$\Gamma$};
  \node[figlabel,above,rust] at (5.3,-2.48) {$\Gamma'$};
  \node[figlabel,left] at (2.42,-2.8) {$\tfrac32N-5\pi\mathrm i$};
 \end{scope}
 \begin{scope}[xshift=8.7cm]
  \fill[rust!10] (0,0)--(2.4,-2.4)--(4.7,-2.4)--(4.7,0)--cycle;
  \draw[axis] (-.4,0)--(5.1,0) node[right,figlabel,black]{$\operatorname{Re}z$};
  \draw[axis] (0,-3.4)--(0,1.5) node[above,figlabel,black]{$\operatorname{Im}z$};
  \draw[other,mid arrow=.55] (0,0)--(4.7,0);
  \draw[curve,mid arrow=.6] (0,0)--(2.4,-2.4);
  \draw[curve,mid arrow=.5] (2.4,-2.4)--(4.7,-2.4);
  \foreach \y in {.6,-.6,-1.8,-3} {\figcross{0,\y}}
  \node[figlabel,left] at (-.1,.6) {$\tfrac{\pi\mathrm i}2$};
  \node[figlabel,left] at (-.1,-.6) {$-\tfrac{\pi\mathrm i}2$};
  \node[figlabel,left] at (-.1,-1.8) {$-\tfrac{3\pi\mathrm i}2$};
  \node[figlabel,left] at (-.1,-3) {$-\tfrac{5\pi\mathrm i}2$};
  \node[figlabel,right,ink] at (1.42,-1.05) {$z=(1-\mathrm i)r$};
  \node[figlabel,below] at (2.3,-2.45) {$2\pi-2\pi\mathrm i$};
  \node[figlabel,below,ink] at (4.0,-2.45) {$z=r-2\pi\mathrm i$};
 \end{scope}
\end{tikzpicture}
\caption{Left: the contours in $s$. The interval $(0,\frac32N)$ is replaced by the sloping segment, on which the integral
is negligible, and the vertical part of $\Gamma$. Then $\Gamma$ is moved to $\Gamma'$ across the pole $p(z)$, which is circled and shown for $z=0$. Right: the path in $z$ for the residue integral. The dashed half-line
is replaced by the solid path, on which the main contribution comes from near $z=0$. The crosses are poles of
$\tanh^2z$.}
\label{fig:contours}
\end{figure}

Put $S_0=\frac32N$ and $\beta=5\pi/S_0$. Since $S_0>N$, the error in \eqref{replacement} is exponentially smaller than
$\e^{-2N}$ on the half-line $s\ge S_0$ and on the segment from $S_0-5\pi\ii$ to $S_0$. Since $S_0<2N$, the poles of the
logistic factor for real $z$ lie to the right of the line $\re s=S_0$. Let $\Gamma$ be the path that runs vertically
from $S_0-5\pi\ii$ to $S_0$ and then along the real axis to $+\infty$
(Figure~\ref{fig:contours}, left). The level $-5\pi$ lies between the
imaginary parts $-2\pi$ and $-6\pi$ of the first two poles below the real axis. Define
\[
 I_N(\zeta)=\int_\Gamma\int_\R\frac{s^\lambda\,\e^{-z^2/(2s)}\tanh^2z}
 {1+\exp(s/2-N-\log\cosh z)}\dd z\dd s .
\]

\begin{lemma}\label{reductionlemma}\lean{jred}
We have
\begin{equation}\label{reduction}
 t_N(\zeta)=\frac{q_N}{\sqrt{2\pi}}\,I_N(\zeta)+O(\poly(N)\e^{-9N/4}).
\end{equation}
\end{lemma}

\begin{proof}
We first deform the part of \eqref{mellin} over $(0,S_0)$ below the real axis to gain
exponential decay from \eqref{modulus}. For large $N$ we have $\beta<c_0$, with $c_0$
from Lemma~\ref{replace}, so we may replace $(0,S_0)$ by the segment $s=(1-\ii\beta)r$,
$0<r\le S_0$, followed by the vertical part of $\Gamma$; by Lemma~\ref{replace}, the
integrand is holomorphic in the region between these paths. Near zero, the proof of
\eqref{cancel} with fixed supports and with the bounded means of Lemma~\ref{replace}
gives $|T_N(\log s)|\le C|s|^{m/2}$. An arc of radius $\epsilon$ about the origin
contributes $O(\epsilon^{m/2+\eta})$, which tends to zero with $\epsilon$ because
$m/2>\sk$.

On the sloping segment \eqref{modulus} contributes the factor
\[
 \exp(-\omega\arctan\beta)=\exp\Big(-\Big(\frac{10}3+o(1)\Big)N\Big).
\]
After integration, the remaining factors are at most $\poly(N)$, by the bound
$|T_N(\log s)|\le C|s|^{m/2}$ near zero and by \eqref{two} with bounded means elsewhere;
the sloping segment therefore contributes $O(\e^{-3N})$.

On $\Gamma$ we treat $\cE_N$ and $G_N$ separately. The function $\cE_N$ is holomorphic
near every point $s\ne0$ of the sector $|\im s|\le c_0\re s$, and it is bounded there by
$C\e^{-|s|/128}$, by \eqref{spacing} with a fixed $\kappa$. In its integral we deform $\Gamma$ into the ray $s=(1-\ii\beta)r$, $r\ge S_0$, which starts at the same point. The
exponential factor from \eqref{modulus} is the same as on the sloping segment, so the
$\cE_N$ integral over $\Gamma$ is also $O(\e^{-3N})$. For $G_N$ we apply
\eqref{replacement} on $\Gamma$, where $S=\re s\ge S_0$ and $\arg s\le0$, so replacing $G_N$
by $G_N^*$ costs at most $q_N\poly(N)\e^{-S_0}\le\poly(N)\e^{-5N/2}$; inserting
\eqref{model} then gives \eqref{reduction}.
\end{proof}

\subsection{Crossing the first pole}
For real $z$ put $A_z=N+\log\cosh z$ and
\begin{equation}\label{pole}
 p(z)=2(A_z-\pi\ii)=2(N+\log\cosh z-\pi\ii).
\end{equation}

\begin{lemma}\label{polelemma}\lean{jpole}
We have
\begin{equation}\label{firstpole}
 I_N(\zeta)=4\pi\ii\int_\R p(z)^\lambda\,\e^{-z^2/(2p(z))}\tanh^2z\dd z+O(\e^{-1.06N}).
\end{equation}
\end{lemma}

\begin{proof}
We first verify that the double integral over $\Gamma\times\R$ converges absolutely, so
that we may integrate in $s$ first for fixed $z$. On the vertical part of $\Gamma$ the
denominator is bounded away from zero and the Gaussian factor decays in $z$. On the part along the real axis, the logistic factor is at most $C_N\e^{-s/4}$ where $|z|\le s/4$, and the
Gaussian factor gives exponential decay in $s$ and $z$ where $|z|\ge s/4$.

Next, for fixed $z$, we shift $\Gamma$ to the half-line
$\Gamma'=\{x-5\pi\ii:x\ge S_0\}$. The zeros of the denominator are $2A_z+2\pi\ii(2k+1)$,
$k\in\Z$. Since $2A_z\ge2N>S_0$, exactly one of them, $p(z)$, lies in the half-strip
$\re s>S_0$, $-5\pi<\im s<0$. At $s=p(z)$ the denominator has derivative
$\frac12\exp(p(z)/2-A_z)=-\frac12$. Because $\Gamma$ followed by $\Gamma'$ in reverse
surrounds the half-strip clockwise and the integral over the vertical side at infinity
vanishes for fixed $z$, the residue theorem yields the main term in \eqref{firstpole}.
It remains to bound the double integral over $\Gamma'\times\R$.

Let $s=x-5\pi\ii$ with $x\ge S_0$. Then $\exp(s/2-A_z)=-\ii\exp(x/2-A_z)$, so the
denominator has modulus at least $\max(1,\exp(x/2-A_z))$. As $\log\cosh z\le|z|$, its
reciprocal is at most
\[
 \exp\big(-0.3\,(x/2-N-|z|)\big).
\]
For large $N$ we have $\omega\arctan(5\pi/x)\ge4.9N^2/x$ and $\re(1/(2s))\ge0.49/x$. The
power $|s|^{\eta-1/2}$ is at most $C\e^{x/1000}$. Altogether the logarithm of the
modulus of the integrand is at most
\[
 C+\frac x{1000}-\frac{4.9N^2}x-\frac{0.49z^2}x-0.3\Big(\frac x2-N-|z|\Big).
\]
To extract an integrable decay factor, we add $(x+|z|)/1000$ and maximize over $|z|$;
since $(0.301)^2/(4\cdot0.49)<0.0463$, the result is at most
\[
 C+0.3N-\frac{4.9N^2}x-0.1017x\le C+0.3N-2\sqrt{4.9\cdot0.1017}\,N\le C-1.06N,
\]
by the inequality between the arithmetic and geometric means. The integrand is thus
bounded by $C\e^{-1.06N}\e^{-(x+|z|)/1000}$, and the integral over $\Gamma'\times\R$ is
$O(\e^{-1.06N})$.
\end{proof}

\subsection{The residue integral}\label{residuecomparison}
Let $f_N(z)$ be the integrand in \eqref{firstpole}.

\begin{remark}\label{size}\lean{magnitude}
The integral of $f_N$ cannot be estimated from below without using cancellation. For
$N\le z\le N+1$ we have $p(z)=4N-2\pi\ii+O(1)$ with a real error term, so
\[
 \frac{\log|f_N(z)|}N=\frac{\omega\arg p(z)}N-\frac1N\re\frac{z^2}{2p(z)}+o(1)\longrightarrow
 -\frac12-\frac18=-\frac58 .
\]
Thus $\int|f_N|$ is at least $\e^{-(5/8+o(1))N}$, while the integral of $f_N$ will turn
out to have size $\e^{-N}$ up to powers of $N$.
\end{remark}

\begin{lemma}\label{residuelemma}\lean{residue}
Let $p_0=p(0)=2(N-\pi\ii)$. As $N\to\infty$, uniformly in $\zeta$,
\begin{equation}\label{limit}
 \frac{N^{3/2}}{p_0^\lambda}\,I_N(\zeta)\longrightarrow
 8\pi\ii(1-\ii)^3\int_0^\infty v^2\e^{-v^2/\pi}\dd v=4\pi^3(1-\ii).
\end{equation}
\end{lemma}

\begin{proof}
\emph{The new path.} Since $f_N$ is even, we integrate over $z>0$
and double the result. We extend $\log\cosh z$ to complex $z$ by
\[
 \mathcal L(z)=z+\log\frac{1+\e^{-2z}}2 ,
\]
which is holomorphic for $\re z>0$ and near $0$, and we put
$p(z)=2(N+\mathcal L(z)-\pi\ii)$. We deform the half-line $(0,\infty)$ into the segment $z=(1-\ii)r$,
$0\le r\le2\pi$, followed by the half-line $z=r-2\pi\ii$, $r\ge2\pi$ (Figure~\ref{fig:contours}, right). On this half-line the imaginary part of $p(z)$ is $-6\pi$ instead of $-2\pi$. Together with the Gaussian factor this makes the integrand exponentially smaller than $\e^{-N}$, and only a neighborhood of $z=0$ will contribute to the limit. In the region between the old and the new path
$\tanh^2z$ is holomorphic, because its poles are on the imaginary axis at distance at
least $\pi/2$ from $0$. Moreover, $\re p(z)>0$ on this region for large $N$ because
$\re\mathcal L$ is bounded below there, so $f_N$ is holomorphic between the two paths.
On the vertical segment $z=R+\ii v$, $-2\pi\le v\le0$, we have $p(z)=2R+O_N(1)$ and
$\re(z^2/(2p(z)))=R/4+O_N(1)$, so the integral over this segment vanishes as
$R\to\infty$.

\emph{The half-line.} We next show that the horizontal half-line contributes
$O(\e^{-1.1N})$. For $z=r-2\pi\ii$ with $r\ge2\pi$ we have
$\mathcal L(z)=\log\cosh r-2\pi\ii$, and therefore $p(z)=2(A-3\pi\ii)$ with
$A=N+\log\cosh r$ and $N\le A\le N+r$. A computation gives
\[
 \re\frac{z^2}{2p(z)}=\frac{(r^2-4\pi^2)A+12\pi^2r}{4(A^2+9\pi^2)}\ge\frac{0.24\,r^2}{N+r}-1,
\]
and
\[
 \omega\arg p(z)=-\omega\arctan\frac{3\pi}A\le-\frac{2.9N^2}{N+r}.
\]
With $r=uN$ the exponent $\omega\arg p(z)-\re(z^2/(2p(z)))$ is therefore at most $1-N(2.9+0.24u^2)/(1+u)$. For
$u\ge0$,
\[
 2.9+0.24u^2-(1+u)(1.2+0.02u)=0.22u^2-1.22u+1.7>0,
\]
since the discriminant $1.22^2-4\cdot0.22\cdot1.7$ is negative. The exponent is
therefore at most $1-1.2N-0.02r$. Since $|\tanh^2z|\le1$ and $|p(z)|^{\eta-1/2}$ is at
most a power of $N+r$, the half-line contributes $O(\e^{-1.1N})$ to the integral.

\emph{The segment.} To obtain Gaussian decay along the segment, we first show that
$\im\mathcal L((1-\ii)r)<0$ for $0<r\le2\pi$. Indeed,
$\im\mathcal L((1-\ii)r)=-r+\arg(1+\e^{-2(1-\ii)r})$, where the argument lies in
$(-\frac\pi2,\frac\pi2)$, which settles the case $r\ge\frac\pi2$. If $0<r<\frac\pi2$,
then
\[
 \im\cosh((1-\ii)r)=-\sinh r\sin r<0,
\]
and $\mathcal L((1-\ii)r)$ is the logarithm of $\cosh((1-\ii)r)$ that is continuous in
$r$ and vanishes at $r=0$, so its imaginary part lies in $(-\pi,0)$. Since
$\mathcal L(z)=z^2/2+O(z^4)$ near zero, the function $\ell(r)=\mathcal L((1-\ii)r)/r^2$,
with $\ell(0)=-\ii$, is continuous on $[0,2\pi]$ with negative imaginary part.

Put $w=\mathcal L((1-\ii)r)/(N-\pi\ii)$, which tends to zero uniformly in $r$. Then
$p((1-\ii)r)=p_0(1+w)$ and
\[
 \frac\lambda{Nr^2}\log\frac{p((1-\ii)r)}{p_0}
 =\frac{\lambda}{N(N-\pi\ii)}\,\ell(r)\,\frac{\log(1+w)}w
 \longrightarrow-\frac\ii\pi\,\ell(r)
\]
uniformly on $[0,2\pi]$ because $\lambda=-\ii N^2/\pi+O(1)$. Here the quotients are extended continuously to $r=0$ and $w=0$. The real part of the limit
is $\im\ell(r)/\pi$, which is bounded above by a negative constant. Consequently
\[
 \bigg|\frac{p((1-\ii)r)^\lambda}{p_0^\lambda}\bigg|\le\e^{-cNr^2}\qquad(0\le r\le2\pi)
\]
for large $N$. On the segment we also have $\e^{-z^2/(2p(z))}=1+O(1/N)$ and
$|\tanh^2z|\le Cr^2$, with $\tanh^2z=z^2+O(z^4)$ and $z^2=(1-\ii)^2r^2$. Substituting
$r=v/\sqrt N$ and applying dominated convergence gives
\[
 \frac{N^{3/2}}{p_0^\lambda}\int_{\text{segment}}f_N(z)\dd z\longrightarrow
 (1-\ii)^3\int_0^\infty v^2\exp\Big(-\frac\ii\pi\,\ell(0)\,v^2\Big)\dd v=
 (1-\ii)^3\int_0^\infty v^2\e^{-v^2/\pi}\dd v .
\]
The last integral is $\pi^2/4$.

\emph{Conclusion.} By \eqref{modulus},
\begin{equation}\label{p0}
 |p_0^\lambda|=|p_0|^{\eta-1/2}\exp\Big(-\omega\arctan\frac\pi N\Big)\ge N^{-C}\e^{-N}.
\end{equation}
The error terms in \eqref{firstpole} and on the half-line are negligible in comparison. Doubling the contribution of the segment and multiplying by $4\pi\ii$
gives \eqref{limit}.
\end{proof}

\begin{proof}[Proof of Lemma~\ref{nonvanish}\ref{nv1}]
By \eqref{limit} and \eqref{p0}, $|I_N(\zeta)|\ge N^{-C}\e^{-N}$ for large $N$. Since
$q_N=(2/m)\e^{-N}$, the main term in \eqref{reduction} has modulus at least
$N^{-C}\e^{-2N}$, and the error term $O(\poly(N)\e^{-9N/4})$ is smaller.
\end{proof}

Since $T_N$ is real, $t_N(-\bar\zeta)=\overline{t_N(\zeta)}$. Hence \eqref{high} holds
also on the rectangle of the same size centered at $-N^2/\pi$.

\section{Approximation by translates of packets}\label{approximation}

We prove Proposition~\ref{synthesis}. Throughout, $(P,Q)$ is admissible at scale $L$,
where $L$ is sufficiently large, and $f=b_P-b_Q$. On each unit interval of the frequency
axis we divide $\wt f$ by a transform $t_N$ that does not vanish nearby, or by a
combination of two of them. We then approximate the localized quotient by a finite sum
of exponentials $\e^{-\ii vu}$, so that multiplication by $t_N$ turns each exponential
into the transform of a translate of $T_N$. The quotient is holomorphic on a rectangle around the
unit interval. The width of this rectangle controls the localization, and its height controls the size of the
translations.

\subsection{Local inversion}
For $j\in\Z$ let
\[
 \mathcal R_j=\{u+\ii v:\ |u-j|\le\sw,\ |v|\le\sh\}.
\]
Only the $j$ with $|j|\le60000L^2$ will matter. Fix $N_0$ so large that the conclusions
of Lemma~\ref{upper}\ref{up1} and Lemma~\ref{nonvanish}\ref{nv1} hold and $P_N,Q_N$ are
positive for $N\ge N_0$. The number $N_0$ does not depend on $L$.

\begin{lemma}\label{inversion}\lean{jinv}
For all sufficiently large $L$ and all integers $j$ with $|j|\le60000L^2$ there are
$N_1,N_2\in[N_0,500L]$ and functions $a_1,a_2$, holomorphic near $\mathcal R_j$, such
that on $\mathcal R_j$
\begin{equation}\label{inverse}
 a_1t_{N_1}+a_2t_{N_2}=1,\qquad|a_1|,|a_2|\le W(j)\,\e^{L/100}.
\end{equation}
\end{lemma}

\begin{proof}
We treat large and small $|j|$ separately. First suppose $|j|\ge\pi^{-1}N_0^2$, and take
$N_1=N_2=\sqrt{\pi|j|}$ and $a_2=0$, so that $N_1\le\sqrt{60000\pi}\,L<500L$. Since
$\sw,\sh<\sk$, the bound \eqref{high} holds near $\mathcal R_j$ for $t_{N_1}$ (using its
reflected form from the end of Section~\ref{residue} when $j<0$), and therefore
$a_1=1/t_{N_1}$ is holomorphic with $|a_1|\le N_1^J\e^{2N_1}=N_1^JW(j)$.

The rectangles for the remaining $j$ lie in a single compact subset of the strip
$|\im\zeta|\le\sk$ independent of $L$. Applying Lemma~\ref{nonvanish}\ref{nv2} to a
slightly larger compact set $E$ yields fixed $N_1\ge N_0$ and $N_2=hN_1$ such that
$\tau=t_{N_1}/q_{N_1}-t_{N_2}/q_{N_2}$ has no zero on $E$. Setting $a_1=1/(q_{N_1}\tau)$
and $a_2=-1/(q_{N_2}\tau)$ then gives functions bounded by a constant independent of
$L$.
\end{proof}

We also need decay of the weighted transforms at high frequencies.

\begin{lemma}\label{tails}\leantable
For all sufficiently large $L$ and $N_0\le N\le500L$,
\begin{align}
 W(u)\,|\wt f(u)|&\le\e^{-4000L}&&(|u|\ge30000L^2),\label{farf}\\
 W(u)\,|t_N(u)|&\le\e^{L/100}&&(u\in\R),\label{allt}\\
 W(u)\,|t_N(u)|&\le\e^{-4000L}&&(|u|\ge4\cdot10^6L^2).\label{fart}
\end{align}
\end{lemma}

\begin{proof}
By \eqref{prepEst} the logarithm of the left side of \eqref{farf} is at most
$100L+2\sqrt{\pi|u|}-\pi|u|/(6L)$, which decreases for $|u|\ge36L^2/\pi$ and lies below
$-14000L$ at $|u|=30000L^2$. The bound \eqref{allt} is part of
Lemma~\ref{upper}\ref{up1}. For \eqref{fart}, applying \eqref{packetEst} with
$N+C\log N\le520L$ shows that, up to a factor of $\e^{L/100}$, the left side is at most
$\exp(2\sqrt{\pi|u|}-\pi|u|/(520L))$; its exponent decreases for $|u|\ge(520L)^2/\pi$
and lies below $-17000L$ at $|u|=4\cdot10^6L^2$.
\end{proof}

\subsection{A partition of unity by entire functions}
To localize $\wt f$ to the rectangles $\mathcal R_j$, we form an approximate partition
of unity from Gaussian integrals. Let $\alpha=1/(5\cdot10^6)$ and, for integers $j$ with
$|j|\le j_L=\lfloor60000L^2\rfloor$,
\[
 \chi_j(z)=\sqrt{\frac{\alpha L}\pi}\int_j^{j+1}\e^{-\alpha L(z-v)^2}\dd v .
\]

\begin{lemma}\label{partition}\lean{jpart}
For all sufficiently large $L$ the functions $\chi_j$ are entire, they satisfy $\chi_j\ge0$
and $\sum_j\chi_j\le1$ on the real line, and the following hold.
\begin{enumerate}
\item\label{pa1} $0\le1-\sum_j\chi_j(u)\le\e^{-3000L}$ for real $u$ with $|u|\le30000L^2$.
\item\label{pa2} $|\chi_j(z)|\le\e^{2100L}$ if $|\im z|\le\sh$.
\item\label{pa3} $|\chi_j(z)|\le\e^{-5800L}$ if $|\im z|\le\sh$ and $|\re z-j|\ge\sw-2$.
\end{enumerate}
\end{lemma}

\begin{proof}
On the real line the sum is a Gaussian integral over the interval $[-j_L,j_L+1]$. For
$|u|\le30000L^2$ the complement of this interval is at distance at least $29999L^2$ from
$u$, which gives \ref{pa1} with room to spare. For the other bounds take the modulus
under the integral. This gives
\[
 |\chi_j(z)|\le\sqrt{\frac{\alpha L}\pi}\,
 \exp\Big(\alpha L(\im z)^2-\alpha L\min_{j\le v\le j+1}(\re z-v)^2\Big).
\]
Since $\alpha\sh^2=2000$, this yields \ref{pa2}; for \ref{pa3}, the distance from
$\re z$ to $[j,j+1]$ is at least $\sw-3$ and $\alpha((\sw-3)^2-\sh^2)>5900$.
\end{proof}

We now form the localized quotients that will be approximated by exponentials. For
$|j|\le j_L$ take $N_\ell,a_\ell$ from Lemma~\ref{inversion} and put
\begin{equation}\label{gdef}
 g_{j,\ell}(z)=\chi_j(z)\,\wt f(z)\,a_\ell(z)\qquad(\ell=1,2).
\end{equation}
This function is holomorphic near $\mathcal R_j$. We claim that $g=g_{j,\ell}$ satisfies
\begin{align}
 |g(u)|&\le\e^{-0.97L}&&(u\in\R,\ |u-j|\le\sw),\label{tinyg}\\
 |g(z)|&\le\e^{3300L}&&(z\in\mathcal R_j),\label{bigg}\\
 |g(z)|&\le\e^{-4100L}&&(z\in\mathcal R_j,\ |\re z-j|\ge\sw-2).\label{edgeg}
\end{align}
To verify \eqref{tinyg}, note that $\sqrt{|j|}\le\sqrt{|u|}+\sqrt{|j-u|}$ gives
$W(j)\le W(\sw)W(u)$, so $\|f\|_\G\le\e^{-L}$ bounds $|g(u)|$ by $W(\sw)\e^{-L+L/100}$.
The other two bounds \eqref{bigg} and \eqref{edgeg} follow from \eqref{prepEst},
Lemma~\ref{partition} and $W(j)\le\exp(2\sqrt{60000\pi}\,L)\le\e^{900L}$.

\subsection{Approximation by exponentials}

\begin{figure}[t]
\centering
\begin{tikzpicture}[x=1cm,y=1cm]
 \fill[ink!5] (-4,-1.7) rectangle (4,1.7);
 \fill[black!14] (-4,-1.7) rectangle (-3.45,1.7) (3.45,-1.7) rectangle (4,1.7);
 \draw[black!45,line width=.6pt,densely dotted] (-4,-1.7)--(-4,1.7) (4,-1.7)--(4,1.7);
 \draw[axis] (-5.3,0)--(5.5,0) node[right,black,figlabel] {$\re z$};
 \draw[rust,line width=1.3pt,mid arrow=.55] (4,1.7)--(-4,1.7);
 \draw[rust,line width=1.3pt,mid arrow=.55] (-4,-1.7)--(4,-1.7);
 \draw[ink,line width=1.5pt] (-4,0)--(4,0);
 \fill (0,0) circle (1.6pt) node[below=2pt,figlabel] {$j$};
 \node[figlabel,below left=1pt] at (-4,0) {$j-\sw$}; \node[figlabel,below right=1pt] at (4,0) {$j+\sw$};
 \node[figlabel,rust,anchor=west] at (4.1,1.7) {$\im z=\sh$}; \node[figlabel,rust,anchor=west] at (4.1,-1.7) {$\im z=-\sh$};
 \node[figlabel,anchor=south] at (0,.98) {$|g|\le\e^{3300L}$ on $\mathcal R_j$};
 \node[figlabel,ink,anchor=south] at (1.75,.08) {$|g|\le\e^{-0.97L}$};
 \draw[-{Stealth[length=5pt]},black!60,line width=.6pt] (-1.9,1.6)--(-1.9,.12);
 \draw[-{Stealth[length=5pt]},black!60,line width=.6pt] (-1.9,-1.6)--(-1.9,-.12);
 \node[figlabel,black!75,anchor=west] at (-1.85,-.95) {to bound the coefficients};
 \draw[black!55,line width=.4pt] (-3.72,.9)--(-4.4,1.05); \node[figlabel,anchor=east] at (-4.35,1.1) {$|g|\le\e^{-4100L}$};
\end{tikzpicture}
\caption{The rectangle $\mathcal R_j$ with the bounds \eqref{tinyg}--\eqref{edgeg} for $g$ (not to
scale). Since $g$ is negligible in the shaded parts near the vertical sides, only the integrals
over the two horizontal sides matter in Cauchy's formula. They are approximated by a sum of
exponentials, and the coefficients of this sum are integrals that we bound by moving them to the real
segment, where $g$ is small.}
\label{fig:window}
\end{figure}
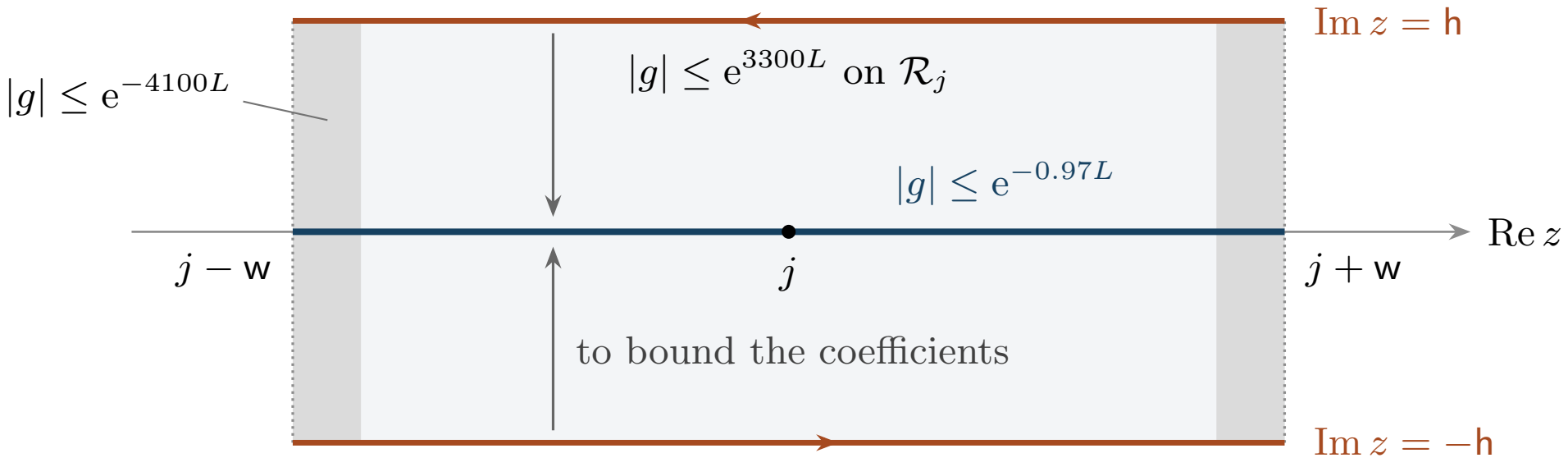

Next, let $g$ be any function that is holomorphic near $\mathcal R_j$ and satisfies \eqref{tinyg}--\eqref{edgeg}. We show that the restriction of $g$
to $[j-\sw,j+\sw]$, extended by zero to $\R$, can be approximated on a large real interval by an exponential sum with at most $\e^{L/1000}$ terms and small
coefficients. The proof is illustrated in Figure~\ref{fig:window}.

\begin{lemma}\label{cauchy}\lean{jlocal}
For all sufficiently large $L$ the following holds for every integer $j$ with $|j|\le60000L^2$ and every function $g$ that is holomorphic near $\mathcal R_j$ and satisfies
\eqref{tinyg}--\eqref{edgeg}. Let $g_0(u)=g(u)$ for real $u$ with $|u-j|\le\sw$, and
$g_0(u)=0$ for all other real $u$. There is an exponential sum
\[
 \mathsf E(u)=\sum_{i=1}^rc_i\,\e^{-\ii v_iu},\qquad r\le\e^{L/1000},\quad
 v_i\in\Big[-\frac L{10},\frac L{10}\Big],\quad\sum_{i=1}^r|c_i|\le\e^{-0.95L},
\]
with $c_i\in\C$, such that
\[
 |\mathsf E(u)-g_0(u)|\le\e^{-3000L}\qquad(u\in\R,\ |u|\le4\cdot10^6L^2).
\]
\end{lemma}

\begin{proof}
\emph{Cauchy's formula on the horizontal sides.} Let $\partial^\pm$ be the sides of
$\mathcal R_j$ on $\im z=\pm\sh$, oriented as parts of the positively oriented boundary.
For every real $u$,
\begin{equation}\label{horizontalcauchy}
 \Big|\frac1{2\pi\ii}\int_{\partial^+\cup\partial^-}\frac{g(z)}{z-u}\dd z-g_0(u)\Big|\le C\e^{-4100L}.
\end{equation}
To see this, leave each vertical side in place or move it inward by $2$, so that its
distance from $u$ is at least one. For the modified rectangle Cauchy's formula gives
$g(u)$ or $0$, according to whether $u$ is inside. If this differs from $g_0(u)$, then
$\sw-2\le|u-j|\le\sw$ and $|g(u)|\le\e^{-4100L}$ by \eqref{edgeg}. The same bound
applies on the modified vertical sides and on the pieces of $\partial^\pm$ of length at
most $2$ that were removed.

\emph{Discretization.} To turn the Cauchy integral into a finite exponential sum, we
rewrite the Cauchy kernel as a Fourier integral and discretize it. Let $\im z=\sigma\sh$
with $\sigma\in\{1,-1\}$, let $u$ be real and put $Y=L/10$. Then
\[
 \frac1{z-u}=-\ii\sigma\int_0^\infty\e^{\ii\sigma(z-u)v}\dd v
 =-\ii\sigma\int_0^Y\e^{\ii\sigma(z-u)v}\dd v+O(\e^{-\sh Y}),
\]
and $\sh Y=10000L$. We replace the integral over $[0,Y]$ by a quadrature rule with
at most $k+1$ nodes $y_i\in[0,Y]$ and positive weights $\varpi_i$ summing to $Y$ that is
exact for polynomials of degree at most $k=\lceil10^9L^3\rceil$. Such a
rule exists by Carath\'eodory's theorem, since the vector of normalized moments of the
interval lies in the convex hull of the compact curve $(v,v^2,\dots,v^k)$,
$0\le v\le Y$. For $|u|\le4\cdot10^6L^2$ and $z\in\partial^\pm$, we have
$|z-u|\le10^7L^2$ and hence $|(z-u)v|\le10^6L^3$ on $[0,Y]$, so the quadrature error is
at most
\[
 2Y\sum_{n>k}\frac{(10^6L^3)^n}{n!}\le2Y\sum_{n>k}\Big(\frac{10^6\,\e L^3}n\Big)^n\le2Y\sum_{n>k}\Big(\frac{\e}{1000}\Big)^n\le\e^{-10000L}.
\]
By \eqref{bigg} both errors remain below $\e^{-6000L}$ after multiplication by $g(z)$
and integration over $\partial^\pm$. Hence for $|u|\le4\cdot10^6L^2$, \eqref{horizontalcauchy} holds with the error
$\e^{-3000L}$ if the integral there, together with its factor $1/(2\pi\ii)$, is replaced by
\[
 \mathsf E(u)=\sum_{\sigma=\pm1}\sum_i\Big(-\frac{\sigma\varpi_i}{2\pi}\int_{\partial^\sigma}g(z)\,\e^{\ii\sigma zy_i}\dd z\Big)\e^{-\ii\sigma y_iu}.
\]
This is an exponential sum with frequencies $\sigma y_i$ and at most
$2(k+1)\le\e^{L/1000}$ terms.

\emph{Size of the coefficients.} On $\partial^\sigma$ only the weak bound \eqref{bigg}
is available. To bound the coefficient with index $(\sigma,i)$, we therefore shift the
integral from $\partial^\sigma$ to the real segment $[j-\sw,j+\sw]$, noting that
$\e^{\ii\sigma zy_i}$ has modulus at most one for $\im z$ between $0$ and $\sigma\sh$.
By \eqref{edgeg} the two vertical connecting segments contribute at most
$2\sh\e^{-4100L}$, and by \eqref{tinyg} the real segment contributes at most
$2\sw\e^{-0.97L}$. Since the weights $\varpi_i$ sum to $Y$ for each $\sigma$, the sum of
the moduli of the coefficients is at most $CL\e^{-0.97L}\le\e^{-0.95L}$.
\end{proof}

\subsection{Proof of Proposition~\ref{synthesis}}
\emph{One window.} For $|j|\le j_L$ and $\ell=1,2$ let $\mathsf E_{j,\ell}$ be the
exponential sum of Lemma~\ref{cauchy} for $g_{j,\ell}$. We claim that for all real $u$
\begin{equation}\label{window}
 W(u)\,\Big|\chi_j(u)\wt f(u)-\sum_{\ell=1}^2\mathsf E_{j,\ell}(u)\,t_{N_\ell}(u)\Big|\le\e^{-2500L}.
\end{equation}
Suppose first that $|u|\le4\cdot10^6L^2$. By \eqref{allt}, replacing $\mathsf E_{j,\ell}$
by the truncation of $g_{j,\ell}$ to $|u-j|\le\sw$ costs at most $2\e^{-3000L+L/100}$.
If $|u-j|\le\sw$, then $\sum_\ell g_{j,\ell}t_{N_\ell}=\chi_j\wt f$ by \eqref{inverse}.
If $|u-j|>\sw$, the truncation vanishes and $W(u)|\chi_j(u)\wt f(u)|\le\e^{-5800L}$ by
Lemma~\ref{partition}\ref{pa3}. For $|u|>4\cdot10^6L^2$ use \eqref{farf} for the first
term, and \eqref{fart} with the bound for the coefficients of $\mathsf E_{j,\ell}$ for
the others.

\emph{Summation.} We now combine all $O(L^2)$ windows. By
Lemma~\ref{partition}\ref{pa1} for $|u|\le30000L^2$ and by \eqref{farf} for larger
$|u|$, the function $(1-\sum_j\chi_j)\wt f$ has modulus at most $\e^{-3000L}/W$. Writing
$N_{j,\ell}$ for the index $N_\ell$ associated with $j$, we sum \eqref{window} to get
\begin{equation}\label{summed}
 \sup_{u\in\R}W(u)\,\Big|\wt f(u)-\sum_{j,\ell}\mathsf E_{j,\ell}(u)\,t_{N_{j,\ell}}(u)\Big|\le\e^{-2200L}.
\end{equation}
When the sums $\mathsf E_{j,\ell}$ are written out, each term in \eqref{summed} has the form $c\,\e^{-\ii vu}t_N(u)$ with $c\in\C$,
$|v|\le L/10$ and $N\in[N_0,500L]$. The map
$\psi(u)\mapsto\frac12(\psi(u)+\overline{\psi(-u)})$ fixes the transforms of real
functions, does not increase the weighted supremum, and replaces each coefficient $c$ by
$\re c$. We may therefore take all coefficients to be real. Then $c\,\e^{-\ii vu}t_N(u)$ is
the transform of the function $c\,T_N(\cdot-v)$.

\emph{Normalization.} To express each packet $T_N$ in terms of probability measures, set
$A^+=P_N/(1+q_N)$ and $A^-=Q_N/(1+q_N)$. These probability measures match $m$ moments,
are supported in $[-d,d]$ with $d=m+1$, have sites at distance at least one, and have atoms of mass at least $\e^{-1000L}$ because $N\le500L$. Since
$c\,T_N=c(1+q_N)(b_{A^+}-b_{A^-})$, we number the terms in \eqref{summed} consecutively as
$c_i\,\e^{-\ii v_iu}t_{N(i)}(u)$, and the bound \eqref{summed} takes the form
\eqref{batch} with real weights $w_i=-c_i(1+q_{N(i)})$. There are at most
$CL^2\e^{L/1000}\le\e^{L/100}$ terms, and
\[
 \sum_i|w_i|\le CL^2\,\e^{-0.95L}\le\e^{-9L/10}.
\]
Finally, discard all terms with $|w_i|<\e^{-2000L}$. By \eqref{allt} this changes the
weighted supremum by at most $\e^{L/100}\e^{-2000L}\e^{L/100}$. The total error is at
most $\e^{-1500L}$, so \eqref{sizes} and \eqref{batch} hold. This proves
Proposition~\ref{synthesis} and completes the proof of Theorem~\ref{main}.\qed

\section{Agreement at zero and contour integrals}\label{contoursec}

We turn to identification: this section and the next prove the implication
\ref{fin4}$\Rightarrow$\ref{fin1} of Theorem~\ref{finite} when both laws have finite
support. Here we show that agreement to infinite order at $s=0$ makes certain contour
integrals vanish exactly.

\subsection{The MMSE as a Gaussian average}
We first express the MMSE as a Gaussian integral. For a vector $v=(v_0,v_1,v_2)\in\C^3$
with $v_0\ne0$ put
\[
 \loss(v)=v_2-\frac{v_1^2}{v_0}.
\]
This function is homogeneous of degree one. For a law $A$ on $\R$ let
\begin{equation}\label{PA}
 P_A(s,z)=\int\e^{xz-sx^2/2}\,(1,x,x^2)\dd A(x)
\end{equation}
for those complex $s,z$ for which the integral converges absolutely, and write $P_{A,0}$
for its first coordinate. We let $M_A$ be the MMSE of a random variable $X$ with law $A$.
For $s>0$ the density of $\sqrt s\,X+Z$ at $y$ is $\phi(y)P_{A,0}(s,\sqrt s\,y)$, and
the first two conditional moments of $X$ given $\sqrt s\,X+Z=y$ are the quotients of the other two coordinates
of $P_A$ by $P_{A,0}$ at the point $(s,\sqrt s\,y)$. With $z=\sqrt s\,y$ we obtain
\begin{equation}\label{representation}
 M_A(s)=\frac1{\sqrt{2\pi s}}\int_\R\e^{-z^2/(2s)}\,\loss(P_A(s,z))\dd z\qquad(s>0).
\end{equation}

To localize the integral \eqref{representation} near $z=0$, let $A$ be supported in
$[-\rho,\rho]$. For real $s\ge0$ and real $z$,
\begin{equation}\label{realbound}
 0\le\loss(P_A(s,z))\le\rho^2\e^{\rho|z|}.
\end{equation}
Hence for fixed $r>0$ the part of \eqref{representation} with $|z|>r$ is $O(\e^{-c/s})$
as $s\downarrow0$, with $c>0$ depending on $r$. For two compactly supported laws $A,B$
set
\begin{equation}\label{Fdef}
 \sym_A(s,z)=\loss(P_A(s,z))+\loss(P_A(s,-z)),\qquad F(s,z)=\sym_A(s,z)-\sym_B(s,z).
\end{equation}
Because $P_{A,0}(0,z)>0$ for real $z$, these functions are jointly holomorphic near
$\{0\}\times\R$, and $F$ is even in $z$. By \eqref{representation},
\[
 \int_\R\e^{-z^2/(2s)}F(s,z)\dd z=2\sqrt{2\pi s}\,\big(M_A(s)-M_B(s)\big)\qquad(s>0).
\]
The symmetrization in $z$ only doubles the integral from \eqref{representation}, and it makes $F$ even, as
Lemma~\ref{constants} below requires. If $M_A$ and $M_B$ agree to
infinite order at zero along a sequence $s_k\downarrow0$, then for every fixed $r>0$ and every
$n\ge0$
\begin{equation}\label{flat}
 \int_{-r}^r\e^{-z^2/(2s)}F(s,z)\dd z=o(s^n)\qquad(s=s_k,\ k\to\infty).
\end{equation}

\subsection{A formal primitive}
To pass from \eqref{flat} to the vanishing of contour integrals, we write
$\e^{-z^2/(2s)}F$ as a $z$-derivative up to a small remainder. Put
$\omega_s(z)=\e^{-z^2/(2s)}$. We look for a function $\Psi=\sum_{j\ge1}s^j\Psi_j(z)$
with
\[
 \omega_sF=\partial_z(\omega_s\Psi),\qquad\text{that is,}\qquad
 F=\partial_z\Psi-\frac zs\,\Psi .
\]
Expanding $F(s,z)=\sum_{j\ge0}s^jF_j(z)$ and comparing coefficients gives
$z\Psi_{j+1}=\Psi_j'-F_j$ with $\Psi_0=0$. For $\Psi_{j+1}$ to be holomorphic at $z=0$,
the right side must vanish there, so we subtract its value at zero at each step. More
precisely, let $\mathcal U\subset\C$ be a connected open set containing $0$, suppose that $F$ is
jointly holomorphic near $\{0\}\times\mathcal U$, and put $\Psi_0=0$ and
\begin{equation}\label{primitive}
 d_j=F_j(0)-\Psi_j'(0),\qquad
 \Psi_{j+1}(z)=\frac{\Psi_j'(z)-F_j(z)+d_j}z\qquad(j\ge0),
\end{equation}
where the singularity at $z=0$ is removable, so each $\Psi_j$ is holomorphic on $\mathcal U$. To
track the remainder of this formal primitive, let
\begin{equation}\label{remainders}
 G_j(s,z)=\sum_{k\ge0}s^kF_{j+k}(z)-\Psi_j'(z),
\end{equation}
so that $G_0=F$ and $G_j(0,0)=d_j$. From $G_j-sG_{j+1}=F_j-\Psi_j'+s\Psi_{j+1}'$ and
\eqref{primitive} we get
\begin{equation}\label{recursion}
 \omega_sG_j=d_j\omega_s+s\,\omega_sG_{j+1}+s\,(\omega_s\Psi_{j+1})'\qquad(j\ge0).
\end{equation}

To iterate \eqref{recursion} and send the remainder to zero, we next show that every
$d_j$ vanishes and that $\Psi_j$ grows at most geometrically.

\begin{lemma}\label{constants}\lean{jprim}
Suppose that $F$ is jointly holomorphic near $\{0\}\times\mathcal U$, even in $z$ near $z=0$,
and satisfies \eqref{flat} for every $n$ and all sufficiently small $r>0$, along some
sequence $s_k\downarrow0$. Then $d_j=0$ and $\Psi_j(0)=0$ for all $j$. For every compact
set $\mathcal K\subset\mathcal U$ there are $C,\vartheta\ge1$ with
\begin{equation}\label{geometric}
 |\Psi_j(z)|+|\Psi_j'(z)|\le C\vartheta^j\qquad(z\in\mathcal K,\ j\ge0).
\end{equation}
\end{lemma}

\begin{proof}
We first verify parity. Since $F$ is even in $z$ near zero, so is every $F_j$; hence if
$\Psi_j$ is odd near zero, then the numerator in \eqref{primitive} is even and
$\Psi_{j+1}$ is odd. By induction every $\Psi_j$ is odd near zero, and in particular
$\Psi_j(0)=0$.

Next we show by induction on $j$ that $G_j$ satisfies \eqref{flat} in place of $F$ for
every $n$, and that $d_j=0$. For $G_0=F$ the flatness condition holds by hypothesis.
Suppose that $G_j$ satisfies \eqref{flat} for every $n$. Dividing
$\int_{-r}^r\e^{-z^2/(2s)}G_j(s,z)\dd z$ by $\sqrt{2\pi s}$ and substituting
$z=\sqrt s\,y$, we see by continuity and Gaussian domination that the normalized
integral tends to $G_j(0,0)=d_j$ as $s=s_k\to0$. On the other hand, \eqref{flat} with
$n=1$ forces the same limit to be zero, so $d_j=0$. Integrating \eqref{recursion} over $[-r,r]$
then produces boundary terms containing the factor $\e^{-r^2/(2s)}$, so $G_{j+1}$ also
satisfies \eqref{flat} for every $n$.

To prove \eqref{geometric}, we propagate the geometric bound from $0$ across
$\mathcal K$ using Taylor series; enlarging $\mathcal K$, we may assume that it is
connected and contains $0$. By compactness and Cauchy's estimates in $s$ there are
$\delta>0$ and $C,\vartheta\ge1$ such that the closed discs of radius $\delta$ about the
points of $\mathcal K$ lie in $\mathcal U$ and $|F_j|\le C\vartheta^j$ on them. Fix
$w\in\mathcal K$, let $a_{j,k}$ be the $k$th Taylor coefficient of $\Psi_j$ at $w$ and
put
\[
 \beta_k=\sup_{j\ge0}\vartheta^{-j}\delta^k|a_{j,k}|\in[0,\infty],\qquad\beta_{-1}=0 .
\]
As $d_j=0$, we have $\Psi_j'(w+u)=F_j(w+u)+(w+u)\Psi_{j+1}(w+u)$. Comparing coefficients
of $u^k$ and using Cauchy's estimate for those of $F_j$ we obtain
\[
 (k+1)\beta_{k+1}\le\delta C+\delta\vartheta\big(|w|\beta_k+\delta\beta_{k-1}\big)\qquad(k\ge0).
\]
If $\beta_0<\infty$, then all $\beta_k$ are finite and in fact bounded, because for
large $k$ the inequality gives $\beta_{k+1}\le\max(1,\beta_k,\beta_{k-1})$. Summing the
Taylor series then yields $|\Psi_j|\le C'\vartheta^j$ on the disc of radius $\delta/2$
about $w$, so in particular $\beta_0$ is finite at every point of this disc that lies in
$\mathcal K$. Since $\beta_0=0$ at $w=0$ and the compact connected set $\mathcal K$ is
covered by finitely many such discs reachable successively from $0$, the geometric bound
for $\Psi_j$ holds on a neighborhood of $\mathcal K$, and Cauchy's estimate yields
\eqref{geometric}.
\end{proof}

\begin{lemma}\label{period}\lean{period}
Let $F$ be as in Lemma~\ref{constants} and let $\Gamma\subset\mathcal U$ be a circle. Then for
all sufficiently small complex $s\ne0$
\begin{equation}\label{periodzero}
 \oint_\Gamma\e^{-z^2/(2s)}F(s,z)\dd z=0 .
\end{equation}
\end{lemma}

\begin{proof}
Apply Lemma~\ref{constants} with $\mathcal K=\Gamma$, and choose $C,\vartheta$ so that
also $|F_j|\le C\vartheta^j$ on $\Gamma$. If $|s|\vartheta\le\frac12$, then
\eqref{remainders} gives $|G_j(s,z)|\le3C\vartheta^j$ on $\Gamma$. Since all $d_j$
vanish and the derivative in \eqref{recursion} integrates to zero over the closed curve
$\Gamma$, iterating \eqref{recursion} gives
\[
 \oint_\Gamma \omega_sF\dd z=s^n\oint_\Gamma \omega_sG_n\dd z\qquad(n\ge0).
\]
The right side has modulus at most $C_s(|s|\vartheta)^n$ for a constant $C_s$ depending
on $s$, and this tends to zero as $n\to\infty$.
\end{proof}

The circle $\Gamma$ need not surround the origin, and $F$ may have singularities in its
interior. The information that we shall extract from \eqref{periodzero} comes from these
singularities.

\subsection{Continuation to negative $s$}
If $F$ stays holomorphic near $(-t,z)$ for $z\in\Gamma$ and all $t>0$, then
\eqref{periodzero} persists for $s=-t$ by analytic continuation. As $t\to\infty$ the
Gaussian factor $\e^{z^2/(2t)}$ tends to one, and after multiplication of $F(-t,z)$ by a suitable factor $\e^{\sigma t}$ the integral detects a pole of the limit function.

\begin{lemma}\label{test}\lean{pole}
Let $\Gamma\subset\C$ be a circle. Suppose that \eqref{periodzero} holds for all $s\in(-s_0,0)$ with some $s_0>0$, and that
$F$ is holomorphic near every point $(-t,z)$ with $t>0$ and $z\in\Gamma$. Let $w$ lie
inside $\Gamma$ and let $-w$ lie outside the closed disc bounded by $\Gamma$. Suppose
that for some $\sigma\in\R$ and $\epsilon>0$
\begin{equation}\label{lim}
 \e^{\sigma t}F(-t,z)=\frac{\mathcal N(z)}{\mathcal D(z)}+O(\e^{-\epsilon t})\qquad(t\to\infty)
\end{equation}
uniformly for $z\in\Gamma$, where $\mathcal N$ and $\mathcal D$ are entire, $\mathcal D$
is even and has no zeros on $\Gamma$, and $\mathcal D(w)=0$. Then $\mathcal N(w)=0$.
\end{lemma}

\begin{proof}
Because the integral $\oint_\Gamma\e^{z^2/(2t)}F(-t,z)\dd z$ is a real analytic function
of $t>0$ that vanishes for small $t$, it vanishes for all $t>0$. To isolate the limit
$\mathcal N/\mathcal D$, consider the entire function
\[
 K(\tau)=\oint_\Gamma\e^{\tau z^2/2}\,\frac{\mathcal N(z)}{\mathcal D(z)}\dd z .
\]
By \eqref{lim} we have $K(1/t)=O(\e^{-\epsilon t})$ as $t\to\infty$, and therefore
$K(\tau)=O(\e^{-\epsilon/\tau})$ as $\tau\downarrow0$. Consequently all Taylor coefficients
of $K$ at zero vanish. In other words,
$\oint_\Gamma z^{2k}\,\mathcal N/\mathcal D\dd z=0$ for all $k\ge0$. By uniform
convergence of Taylor series on $\Gamma$,
\[
 \oint_\Gamma g(z)\,\frac{\mathcal N(z)}{\mathcal D(z)}\dd z=0
\]
for every even entire function $g$. Since $w\ne0$ and $\mathcal D(-w)=0$, the function
$g(z)=\mathcal D(z)/(z^2-w^2)$ is entire and even. Substituting this choice into the
integral and applying Cauchy's formula gives $0=2\pi\ii\,\mathcal N(w)/(2w)$, so
$\mathcal N(w)=0$.
\end{proof}

\section{Two finitely supported laws}\label{reconstruction}

Let $A$ and $B$ be laws with finite support whose MMSE functions agree to infinite order
at zero. We prove that they are congruent. By Lemma~\ref{elementary}\ref{el4},
$M_A(s)\to\Var(A)$ as $s\downarrow0$. If one of the two laws is a point mass, then the
other has variance zero and is a point mass too. We therefore assume that both have at
least two sites. Since neither the MMSE nor the assertion changes under translation, we may
assume that the smallest intervals containing the supports of $A$ and $B$ are
$[-\rho_A,\rho_A]$ and $[-\rho_B,\rho_B]$, with $\rho_A,\rho_B>0$. We write
$p_A(x)=A(\{x\})$ and let $A^*$ denote the reflection of $A$ about $0$. Since $\loss$ is
even in $v_1$,
\begin{equation}\label{reflection}
 \loss(P_{A^*}(s,z))=\loss(P_A(s,-z)).
\end{equation}

\subsection{The endpoint function and the choice of the circle}
By \eqref{reflection}, $\sym_A(s,z)=\loss(P_A(s,z))+\loss(P_{A^*}(s,z))$, and similarly
for $B$. As $s=-t\to-\infty$ the extreme sites dominate $P_A(-t,z)$, and after
normalization its first coordinate tends to the function $E$ defined below. We choose a
circle around one zero $w$ of $E$, so that Lemma~\ref{test} can be applied.

Put $\rho=\rho_A$, $p=p_A(-\rho)$ and $q=p_A(\rho)$, and define
\begin{equation}\label{endpoint}
 E(z)=p\,\e^{-\rho z}+q\,\e^{\rho z},\qquad w=\frac{\log(p/q)+\ii\pi}{2\rho} .
\end{equation}
Then $w$ is a simple zero of $E$. We write $E_J$ for the corresponding function for $J\in\{A,A^*,B,B^*\}$, so that $E_A=E$ and $E_{A^*}(z)=E(-z)$.

\begin{lemma}\label{circle}\lean{jcircle}
There is a circle $\Gamma$ such that $w$ lies inside $\Gamma$, $-w$ lies outside the
closed disc bounded by $\Gamma$, and for $J\in\{A,A^*,B,B^*\}$ the functions
$P_{J,0}(-t,\cdot)$, $t\ge0$, and $E_J$ have no zeros on $\Gamma$. Moreover
\eqref{periodzero} holds on $\Gamma$ for the function $F$ of \eqref{Fdef} and all
sufficiently small complex $s\ne0$.
\end{lemma}

\begin{figure}[t]
\centering
\begin{tikzpicture}[x=.86cm,y=.86cm]
 \fill[black!5] (-.95,-1.7) rectangle (.95,5.3);
 \draw[axis] (-3.5,0)--(3.6,0) node[right,figlabel,black]{$\operatorname{Re}z$};
 \draw[axis] (0,-1.7)--(0,5.7) node[above,figlabel,black]{$\operatorname{Im}z$};
 \draw[densely dotted,black!60] (-3.3,5)--(3.3,5) node[right,figlabel,black]{$\operatorname{Im}z=2H$};
 \draw[curve] (0,2.5)+(-65:2.25) arc[start angle=-65,end angle=65,radius=2.25];
 \draw[curve] (0,2.5)+(115:2.25) arc[start angle=115,end angle=245,radius=2.25];
 \draw[rust,line width=1.9pt] (0,2.5)+(65:2.25) arc[start angle=65,end angle=115,radius=2.25];
 \draw[rust,line width=1.9pt] (0,2.5)+(245:2.25) arc[start angle=245,end angle=295,radius=2.25];
 \node[ink,figlabel] at (2.05,4.25) {$\Gamma$};
 \fill (0,2.5) circle (1.3pt); \node[figlabel,anchor=west,inner sep=3pt] at (0,2.5) {$\mathrm iH$};
 \fill (0,.25) circle (1.3pt); \node[figlabel,anchor=south west,inner sep=2.5pt] at (0,.27) {$\mathrm i\eta$};
 \foreach \k in {-1.25,1.25,3.75} {\figcross{.5,\k}\draw[line width=.8pt] (-.5,\k) circle (2.2pt);}
 \node[figlabel,right] at (.52,1.28) {$w$};
 \node[figlabel,left] at (-.52,-1.25) {$-w$};
 \draw[decorate,decoration={brace,mirror,amplitude=4pt}] (-.95,-1.8)--(.95,-1.8)
  node[midway,below=4pt,figlabel]{$|\operatorname{Re}z|\le r_0$};
 \node[figlabel,ink,align=left,anchor=west] at (2.75,2.5) {the term of one\\extreme site dominates};
 \node[figlabel,ink,align=right,anchor=east] at (-2.75,2.5) {the term of one\\extreme site dominates};
 \node[figlabel,rust,align=left,anchor=west] (r) at (2.75,.85) {all terms have\\positive real part};
 \draw[rust,line width=.4pt] (2.7,.8)--(.92,.46);
\end{tikzpicture}
\caption{The circle $\Gamma$ of Lemma~\ref{circle} with the numbers $H$ and $\eta$ from its proof ($\eta$ is enlarged). The crosses are the zeros of $E(z)$ and the small circles those of $E(-z)$.
The sums in \eqref{terms} do not vanish on $\Gamma$. Outside the shaded strip $|\re z|\le r_0$ one term dominates the
others. Inside it, $\Gamma$ stays close to the lines $\im z=0$ and $\im z=2H$, where all terms have positive real part.}
\label{fig:circle}
\end{figure}
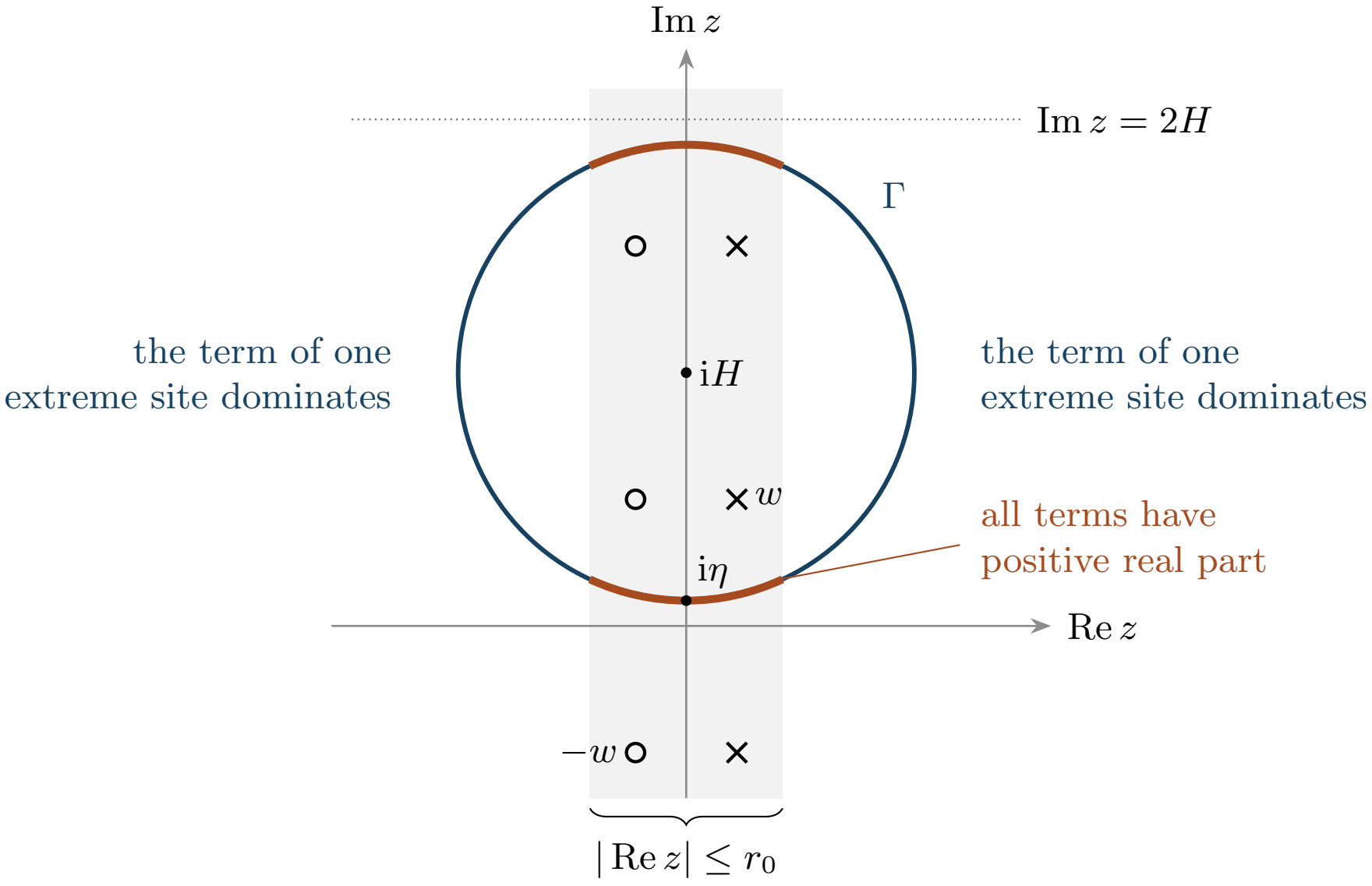

\begin{proof}
The circle is shown in Figure~\ref{fig:circle}. There is $r_0>0$ such that for
$|\re z|\ge r_0$, for all $t\ge0$ and for all four laws, one of the terms in
\begin{equation}\label{terms}
 P_{J,0}(-t,z)=\sum_xp_J(x)\,\e^{xz+tx^2/2}
\end{equation}
is larger in modulus than the sum of the moduli of the others. Indeed, let $\re z\ge r_0$
and compare with the term of the largest site $\rho_J$. The other terms, divided by this
one, have moduli at most $\frac{p_J(x)}{p_J(\rho_J)}\e^{-(\rho_J-x)r_0}$, and these are
small if $r_0$ is large. The case $\re z\le-r_0$ is symmetric, and the same argument applies
to $E_J$, so there are no zeros with $|\re z|\ge r_0$.

Choose $\eta\in(0,\im w)$ with $2\eta|x|<\frac14$ for all sites $x$ of the four laws.
By simultaneous Diophantine approximation, there are arbitrarily large $H$ such that
$\cos(2Hx)>\frac12$ for all these $x$. Let $\Gamma$ be the circle with center $\ii H$
and radius $H-\eta$. The closed disc bounded by $\Gamma$ lies in $\im z\ge\eta$ and
therefore excludes $-w$, while the condition $|w-\ii H|<H-\eta$ reads
$|w|^2-\eta^2<2H(\im w-\eta)$ and holds for large $H$. For large $H$ the points of
$\Gamma$ with $|\re z|\le r_0$ have imaginary part within $2\eta$ of $0$ or of $2H$. Since
the argument of the term with index $x$ in \eqref{terms} is $x\im z$ and
$|\cos\alpha-\cos\beta|\le|\alpha-\beta|$, the cosine of $x\im z$ is at least $\frac12-\frac14>0$ at
these points. Every term therefore has positive real part and the sum does not vanish,
for every $t\ge0$ and for $E_J$ as well.

To verify the last assertion, note that at the points of the segment from $0$ to $\ii\eta$
all terms in \eqref{terms} have positive real part as well. At $s=0$ the four denominators $P_{J,0}(0,\cdot)$ therefore have
no zeros on the connected compact set formed by this segment and $\Gamma$. By
\eqref{reflection} the function $F$ is jointly holomorphic near $\{0\}\times\mathcal U$ for a
connected open neighborhood $\mathcal U$ of this set. Since \eqref{flat} holds,
Lemma~\ref{period} applies.
\end{proof}

By the lemma, $F$ is holomorphic near every $(-t,z)$ with $t>0$ and $z\in\Gamma$, so
Lemma~\ref{test} applies to $\Gamma$ and $w$. In the rest of this section all
estimates are uniform for $z\in\Gamma$, and $\epsilon>0$ is a rate that may decrease
from one line to the next. For
$J\in\{A,A^*,B,B^*\}$ put
\[
 X_J(t,z)=\e^{-t\rho_J^2/2}P_J(-t,z),\qquad\mathbf E_J=(E_J,E_J',E_J'').
\]
A site $x$ contributes to $X_J$ with the factor $\e^{-t(\rho_J^2-x^2)/2}$. Hence
$X_J=\mathbf E_J+O(\e^{-\epsilon t})$. Since $E''=\rho^2E$ and $E^2-(E'/\rho)^2=4pq$,
\begin{equation}\label{endpointloss}
 \loss(\mathbf E)=\frac{4\rho^2pq}E ,\qquad\mathbf E=\mathbf E_A .
\end{equation}

\subsection{The radii and the endpoint masses}\label{radii}
We first show that $A$ and $B$ have the same support radius and, up to reflection, the
same endpoint masses. By homogeneity and \eqref{endpointloss},
\begin{equation}\label{outer}
 \e^{-t\rho^2/2}\sym_A(-t,z)=4\rho^2pq\Big(\frac1{E(z)}+\frac1{E(-z)}\Big)+O(\e^{-\epsilon t}).
\end{equation}
The main term has a pole at $w$. More precisely it is $\mathcal N/\mathcal D$ with
$\mathcal D$ even, $\mathcal D(w)=0$ and $\mathcal N(w)\ne0$. If $p\ne q$, then
$E(-w)\ne0$ and we take $\mathcal D(z)=E(z)E(-z)$ and
$\mathcal N(z)=4\rho^2pq(E(z)+E(-z))$. If $p=q$, then $E$ is even and we take
$\mathcal D=E$, $\mathcal N=8\rho^2pq$.

Suppose that $\rho_B<\rho$. Then $\e^{-t\rho^2/2}\sym_B(-t,z)=O(\e^{-\epsilon t})$, and
Lemma~\ref{test} applied to $F$ with $\sigma=-\rho^2/2$ gives $\mathcal N(w)=0$, a
contradiction. By symmetry $\rho_A=\rho_B=\rho$.

Suppose that $E_B(w)\ne0$ and $E_B(-w)\ne0$. Then the main term for $B$ in the analogue
of \eqref{outer} is regular at $w$ and at $-w$. Writing the difference of the two main terms with
the even denominator $\mathcal D(z)E_B(z)E_B(-z)$, we again contradict
Lemma~\ref{test}. Thus $E_B(w)=0$ or $E_B(-w)=0$. Replacing $B$ by $B^*$ does not change $F$, by \eqref{reflection}, and
Lemma~\ref{circle} treats $B$ and $B^*$ alike, so we may assume that $E_B(w)=0$. Then $p_B(-\rho)/p_B(\rho)=-\e^{2\rho w}=p/q$,
so $E_B=\lambda E$ for some $\lambda>0$. By \eqref{endpointloss} the main term for $B$
is $\lambda$ times that for $A$. Applying Lemma~\ref{test} to the difference gives
$(1-\lambda)\mathcal N(w)=0$, so $\lambda=1$ and
\[
 E_B=E .
\]
The two laws have the same extreme sites with the same masses.

\subsection{The first interior discrepancy}
To analyze any remaining difference in $(-\rho,\rho)$, we isolate the leading term of an
interior signed measure and compute the first two derivatives of $\loss$ at $\mathbf E$.
Let $\nu$ be a nonzero signed measure with finite support in the open interval
$(-\rho,\rho)$. Let $r$ be the largest absolute value of a site of $\nu$ and put
$\gamma=(\rho^2-r^2)/2>0$. Then
\begin{equation}\label{shell}
 \e^{-t\rho^2/2}\int\e^{xz+tx^2/2}(1,x,x^2)\dd\nu(x)=\e^{-\gamma t}\big(U(z)+O(\e^{-\epsilon t})\big)
\end{equation}
with $U$ entire, and we claim that the first coordinate satisfies
\begin{equation}\label{Uzero}
 U_0(w)\ne0 .
\end{equation}
If $r=0$, then $U_0$ is a nonzero constant. If $r>0$, then
$U_0(z)=\nu_+\e^{rz}+\nu_-\e^{-rz}$ with real numbers $\nu_\pm$ that are not both zero.
The argument of $\e^{2rw}$ is $\pi r/\rho\in(0,\pi)$, so $\e^{2rw}$ is not real, and
$\nu_+\e^{2rw}+\nu_-\ne0$. This inequality is the reason why the complex zero $w$ is
useful.

The derivatives of $\loss$ at $\mathbf E=(E,E',E'')$ in directions $U,V\in\C^3$ are
\begin{align}
 D\loss_{\mathbf E}[U]&=U_2-\frac{2E'}EU_1+\frac{(E')^2}{E^2}U_0,\label{first}\\
 D^2\loss_{\mathbf E}[U,V]&=-\frac2{E^3}(EU_1-E'U_0)(EV_1-E'V_0).\label{second}
\end{align}
Since $w$ is a simple zero of $E$,
\begin{equation}\label{leading}
 \big(E^2D\loss_{\mathbf E}[U]\big)(w)=E'(w)^2U_0(w),\qquad
 \big(E^3D^2\loss_{\mathbf E}[U,V]\big)(w)=-2E'(w)^2U_0(w)V_0(w).
\end{equation}

\subsection{Different endpoint masses}
Let $p\ne q$. We show that $A=B$. Suppose not, and apply \eqref{shell} to $\nu=A-B$,
whose sites are in the open interval. We have
$X_A-X_B=\e^{-\gamma t}(U+O(\e^{-\epsilon t}))$, and both $X_A$ and $X_B$ converge to
$\mathbf E$ exponentially, with first coordinates bounded away from zero on $\Gamma$.
Integrating the derivative of $\loss$ along the segment from $X_B$ to $X_A$ gives
\[
 \loss(X_A)-\loss(X_B)=\e^{-\gamma t}\big(D\loss_{\mathbf E}[U]+O(\e^{-\epsilon t})\big).
\]
The same holds for $A^*,B^*$, and by \eqref{reflection} the corresponding expression is
$D\loss_{\mathbf E}[U]$ at $-z$. Thus
\[
 \e^{(\gamma-\rho^2/2)t}F(-t,z)=D\loss_{\mathbf E}[U](z)+D\loss_{\mathbf E}[U](-z)+O(\e^{-\epsilon t}).
\]
We take the even denominator $\mathcal D(z)=E(z)^2E(-z)^2$. Since $E(-w)\ne0$, the second term is regular at $w$. By \eqref{leading} the numerator therefore satisfies
\[
 \mathcal N(w)=E(-w)^2E'(w)^2U_0(w)\ne0 .
\]
This contradicts Lemma~\ref{test}.

\subsection{Equal endpoint masses}
Let $p=q$. Then $E$ is even and the vector $\mathbf E$ is the common limit of
$X_A,X_{A^*},X_B,X_{B^*}$. We show that $A=B$ or $A=B^*$. Suppose that $A$ differs from
both. Now the first-order terms may cancel after symmetrization, and we need the second
derivative. By \eqref{shell},
\[
 X_A-X_B=\e^{-\gamma_1t}(U+O(\e^{-\epsilon t})),\qquad X_A-X_{B^*}=\e^{-\gamma_2t}(V+O(\e^{-\epsilon t})),
\]
with $U_0(w)\ne0$ and $V_0(w)\ne0$. Let $T=X_B+X_{B^*}-X_A$. This vector also converges
to $\mathbf E$ exponentially, so $\loss(T)$ is defined for large $t$. By
\eqref{reflection},
\begin{align}
 \e^{-t\rho^2/2}F(-t,z)&=\big[\loss(X_A)+\loss(T)-\loss(X_B)-\loss(X_{B^*})\big]\notag\\
 &\qquad+\big[\loss(X_{A^*})-\loss(T)\big].\label{decomp}
\end{align}
The four points in the first bracket are the vertices of a parallelogram with sides
$X_A-X_B=X_{B^*}-T$ and $X_A-X_{B^*}=X_B-T$, so this bracket is the integral of the
second derivative of $\loss$ over the parallelogram and equals
\begin{equation}\label{bracketone}
 \e^{-(\gamma_1+\gamma_2)t}\big(D^2\loss_{\mathbf E}[U,V]+O(\e^{-\epsilon t})\big).
\end{equation}
For the second bracket note that
\[
 X_{A^*}-T=X_A+X_{A^*}-X_B-X_{B^*}
\]
is the vector of the signed measure $A+A^*-B-B^*$, which is supported in the open
interval. If this measure is zero, the bracket vanishes, and we put $\gamma_3=\infty$.
Otherwise \eqref{shell} holds for it with a rate $\gamma_3$ and a vector $W$ such that
$W_0(w)\ne0$, and the bracket equals
\begin{equation}\label{brackettwo}
 \e^{-\gamma_3t}\big(D\loss_{\mathbf E}[W]+O(\e^{-\epsilon t})\big).
\end{equation}

Putting $\gamma=\min(\gamma_1+\gamma_2,\gamma_3)$, we see that \eqref{lim} holds with
$\sigma=\gamma-\rho^2/2$. If $\gamma_3<\gamma_1+\gamma_2$, the limit is
$D\loss_{\mathbf E}[W]$, and taking $\mathcal D=E^2$ gives
$\mathcal N(w)=E'(w)^2W_0(w)\ne0$. If $\gamma_3\ge\gamma_1+\gamma_2$, the limit is
$D^2\loss_{\mathbf E}[U,V]$, plus $D\loss_{\mathbf E}[W]$ in the case of equality. We take $\mathcal D=E^3$, which is even. The second term has at most a double pole at $w$ and does not contribute to the numerator there. By \eqref{leading}, $\mathcal N(w)=-2E'(w)^2U_0(w)V_0(w)\ne0$. In both cases Lemma~\ref{test} is contradicted.

Hence $A=B$ or $A=B^*$. This proves the following statement.

\begin{prop}\label{finitefinite}\lean{rigidity}
Two laws with finite support whose MMSE functions agree to infinite order at zero are
congruent.
\end{prop}

\subsection{The expansion at zero}\label{lowsnr}
We now deduce the first asymptotic relation of Theorem~\ref{rates} from
Proposition~\ref{finitefinite} and the constants $d_j$ in \eqref{primitive}. Let $A,B$ be arbitrary laws with finite support and
let $F$ be as in \eqref{Fdef}. For fixed $n$, iterate \eqref{recursion} $n+1$ times on a
small interval $[-r,r]$. The boundary terms are $O(\e^{-c/s})$ for some $c>0$, and $G_{n+1}$ is bounded
for small $s>0$. By \eqref{representation} we obtain
\begin{equation}\label{jets}
 M_A(s)-M_B(s)=\frac12\sum_{j=0}^nd_js^j+O(s^{n+1})\qquad(s\downarrow0).
\end{equation}
If all $d_j$ vanish, then $A$ and $B$ are congruent by Proposition~\ref{finitefinite};
otherwise, letting $j$ be the smallest index with $d_j\ne0$ gives the first asymptotic
relation in Theorem~\ref{rates}, with $c_0=d_j/2$.

\begin{remark}\label{orderbound}\lean{order}
By a result of Koide \cite[Theorem~7.2]{koide}, the order $j$ is bounded in terms of the numbers of atoms alone. That such a bound exists also follows from \eqref{primitive}. Since
$P_{A,0}(0,0)=1$, the Taylor coefficients of $1/P_{A,0}$ at the origin, and therefore
the $d_j$, are polynomials in the sites and masses of the two laws. By Hilbert's basis
theorem the ideal generated by all the $d_j$ is generated by finitely many, say by
$d_0,\dots,d_K$, where $K$ depends only on the two numbers of atoms. If these vanish for
a given pair, then all $d_j$ do.
\end{remark}

\section{Finitely supported laws at high signal-to-noise ratio}\label{highsec}

In this section we prove the second asymptotic relation of Theorem~\ref{rates}. The
leading term of the MMSE of a finitely supported law as $s\to\infty$ is known \cite[Theorem~2]{alv};
it depends only on the smallest gap between sites and on the masses at the ends of the
gaps of this length, so two incongruent laws can have the same leading term. We
therefore expand the difference of the two MMSE functions to all exponential orders, with a remainder that is
controlled uniformly in the order. If all terms cancel, this uniformity shows that the
difference vanishes on a half-line.

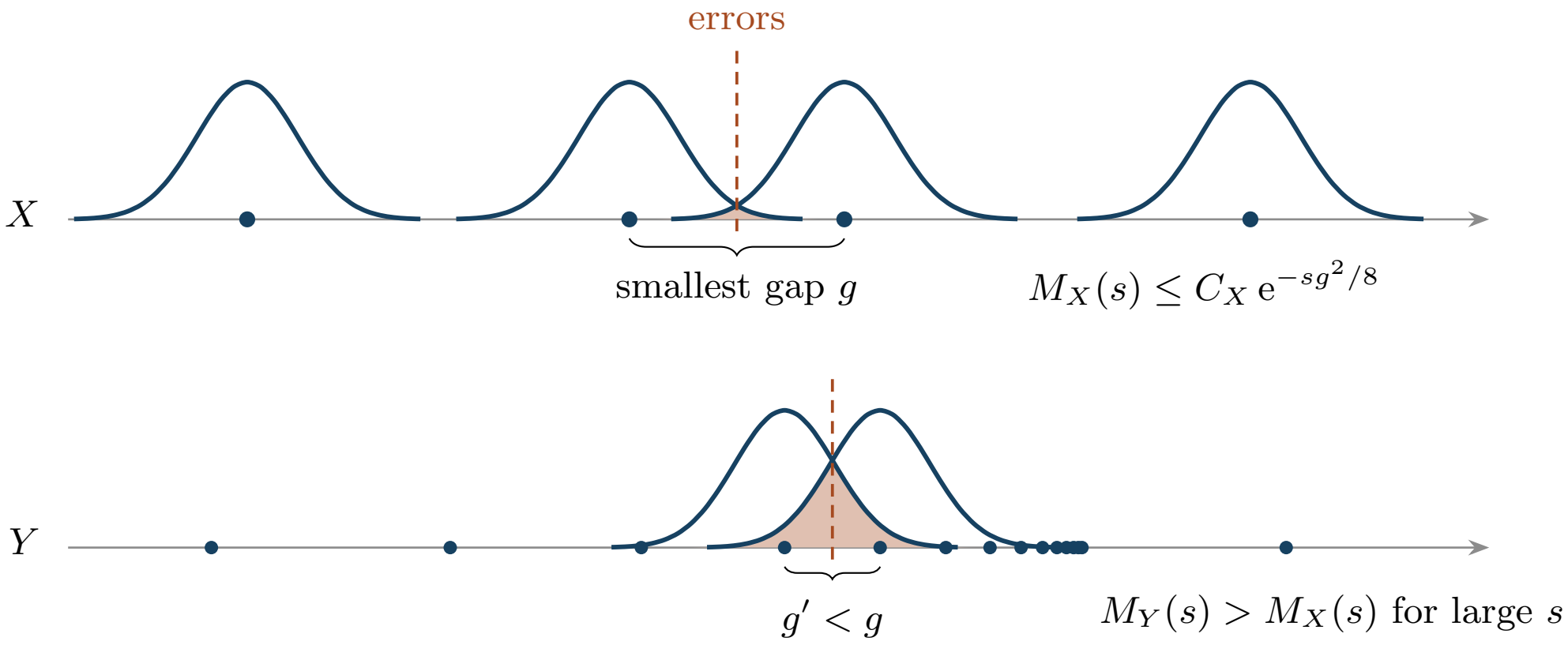
\begin{figure}[t]
\centering
\begin{tikzpicture}[x=1cm,y=1cm]
 \draw[axis] (-.3,0)--(11.6,0); \node[figlabel,anchor=east] at (-.4,.05) {$X$};
 \fill[rust!35] plot[smooth] coordinates {(4.550,0.001) (4.613,0.001) (4.675,0.002) (4.738,0.003) (4.800,0.004) (4.863,0.007) (4.925,0.011) (4.988,0.018) (5.050,0.027) (5.113,0.040) (5.175,0.059) (5.238,0.083) (5.300,0.116)} -- plot[smooth] coordinates {(5.300,0.116) (5.363,0.083) (5.425,0.059) (5.488,0.040) (5.550,0.027) (5.613,0.018) (5.675,0.011) (5.738,0.007) (5.800,0.004) (5.863,0.003) (5.925,0.002) (5.988,0.001) (6.050,0.001)} -- cycle;
 \draw[curve] plot[smooth] coordinates {(-0.250,0.003) (-0.138,0.007) (-0.027,0.016) (0.085,0.034) (0.196,0.066) (0.308,0.120) (0.419,0.204) (0.531,0.323) (0.642,0.476) (0.754,0.654) (0.865,0.837) (0.977,0.999) (1.088,1.110) (1.200,1.150) (1.312,1.110) (1.423,0.999) (1.535,0.837) (1.646,0.654) (1.758,0.476) (1.869,0.323) (1.981,0.204) (2.092,0.120) (2.204,0.066) (2.315,0.034) (2.427,0.016) (2.538,0.007) (2.650,0.003)}; \fill[ink] (1.20,0) circle (1.9pt);
 \draw[curve] plot[smooth] coordinates {(2.950,0.003) (3.062,0.007) (3.173,0.016) (3.285,0.034) (3.396,0.066) (3.508,0.120) (3.619,0.204) (3.731,0.323) (3.842,0.476) (3.954,0.654) (4.065,0.837) (4.177,0.999) (4.288,1.110) (4.400,1.150) (4.512,1.110) (4.623,0.999) (4.735,0.837) (4.846,0.654) (4.958,0.476) (5.069,0.323) (5.181,0.204) (5.292,0.120) (5.404,0.066) (5.515,0.034) (5.627,0.016) (5.738,0.007) (5.850,0.003)}; \fill[ink] (4.40,0) circle (1.9pt);
 \draw[curve] plot[smooth] coordinates {(4.750,0.003) (4.862,0.007) (4.973,0.016) (5.085,0.034) (5.196,0.066) (5.308,0.120) (5.419,0.204) (5.531,0.323) (5.642,0.476) (5.754,0.654) (5.865,0.837) (5.977,0.999) (6.088,1.110) (6.200,1.150) (6.312,1.110) (6.423,0.999) (6.535,0.837) (6.646,0.654) (6.758,0.476) (6.869,0.323) (6.981,0.204) (7.092,0.120) (7.204,0.066) (7.315,0.034) (7.427,0.016) (7.538,0.007) (7.650,0.003)}; \fill[ink] (6.20,0) circle (1.9pt);
 \draw[curve] plot[smooth] coordinates {(8.150,0.003) (8.262,0.007) (8.373,0.016) (8.485,0.034) (8.596,0.066) (8.708,0.120) (8.819,0.204) (8.931,0.323) (9.042,0.476) (9.154,0.654) (9.265,0.837) (9.377,0.999) (9.488,1.110) (9.600,1.150) (9.712,1.110) (9.823,0.999) (9.935,0.837) (10.046,0.654) (10.158,0.476) (10.269,0.323) (10.381,0.204) (10.492,0.120) (10.604,0.066) (10.715,0.034) (10.827,0.016) (10.938,0.007) (11.050,0.003)}; \fill[ink] (9.60,0) circle (1.9pt);
 \draw[rust,densely dashed,line width=.7pt] (5.30,-.1)--++(0,1.55) node[above,figlabel] {errors};
 \draw[decorate,decoration={brace,mirror,amplitude=4pt}] (4.40,-.16)--(6.20,-.16) node[midway,below=4pt,figlabel] {smallest gap $g$};
 \node[figlabel,anchor=west] at (7.6,-.55) {$M_X(s)\le C_X\,\e^{-sg^2/8}$};
 \begin{scope}[yshift=-2.75cm]
  \draw[axis] (-.3,0)--(11.6,0); \node[figlabel,anchor=east] at (-.4,.05) {$Y$};
  \fill[rust!35] plot[smooth] coordinates {(4.900,0.001) (4.986,0.002) (5.071,0.004) (5.157,0.007) (5.243,0.013) (5.329,0.024) (5.414,0.041) (5.500,0.068) (5.586,0.108) (5.671,0.164) (5.757,0.241) (5.843,0.338) (5.929,0.456) (6.014,0.589) (6.100,0.731)} -- plot[smooth] coordinates {(6.100,0.731) (6.186,0.589) (6.271,0.456) (6.357,0.338) (6.443,0.241) (6.529,0.164) (6.614,0.108) (6.700,0.068) (6.786,0.041) (6.871,0.024) (6.957,0.013) (7.043,0.007) (7.129,0.004) (7.214,0.002) (7.300,0.001)} -- cycle;
  \draw[curve] plot[smooth] coordinates {(4.250,0.003) (4.362,0.007) (4.473,0.016) (4.585,0.034) (4.696,0.066) (4.808,0.120) (4.919,0.204) (5.031,0.323) (5.142,0.476) (5.254,0.654) (5.365,0.837) (5.477,0.999) (5.588,1.110) (5.700,1.150) (5.812,1.110) (5.923,0.999) (6.035,0.837) (6.146,0.654) (6.258,0.476) (6.369,0.323) (6.481,0.204) (6.592,0.120) (6.704,0.066) (6.815,0.034) (6.927,0.016) (7.038,0.007) (7.150,0.003)};
  \draw[curve] plot[smooth] coordinates {(5.050,0.003) (5.162,0.007) (5.273,0.016) (5.385,0.034) (5.496,0.066) (5.608,0.120) (5.719,0.204) (5.831,0.323) (5.942,0.476) (6.054,0.654) (6.165,0.837) (6.277,0.999) (6.388,1.110) (6.500,1.150) (6.612,1.110) (6.723,0.999) (6.835,0.837) (6.946,0.654) (7.058,0.476) (7.169,0.323) (7.281,0.204) (7.392,0.120) (7.504,0.066) (7.615,0.034) (7.727,0.016) (7.838,0.007) (7.950,0.003)};
  \foreach \x in {0.9,2.9,4.5,5.7,6.5,7.05,7.42,7.68,7.86,7.98,8.06,8.12,8.16,8.19,9.9} \fill[ink] (\x,0) circle (1.6pt);
  \draw[rust,densely dashed,line width=.7pt] (6.10,-.1)--++(0,1.55);
  \draw[decorate,decoration={brace,mirror,amplitude=3pt}] (5.70,-.16)--(6.50,-.16) node[midway,below=4pt,figlabel] {$g'<g$};
  \node[figlabel,anchor=west] at (8.2,-.55) {$M_Y(s)>M_X(s)$ for large $s$};
 \end{scope}
\end{tikzpicture}
\caption{The role of the smallest gap for large $s$ (schematic). The curves are the densities of the rescaled observations
$X+Z/\sqrt s$ (above) and $Y+Z/\sqrt s$ (below) for given values of $X$ and $Y$. The law of $X$ has finite support with smallest
gap $g$, and that of $Y$ has infinite compact support. Two neighboring sites are confused most easily near their midpoint, and this
gives the exponent in \eqref{nearest}. The support of $Y$ contains points at a distance $g'<g$, so
the MMSE of $Y$ decays more slowly (Lemma~\ref{slow}).}
\label{fig:gap}
\end{figure}

We first record an elementary bound, which will show that the exponent $H$ in Theorem~\ref{rates} is positive. Let $X$ have finite support, and let $g>0$ be at most the distance
between any two distinct sites. The estimator that selects the site nearest to $X+Z/\sqrt s$ is
correct if $|Z|<\sqrt s\,g/2$. Hence
\begin{equation}\label{nearest}
  M_X(s)\le C_X\,\e^{-sg^2/8}\qquad(s>0).
\end{equation}
Figure~\ref{fig:gap} illustrates this bound and the comparison with laws of infinite support in
Section~\ref{compactsec}.

\subsection{A criterion for a first term}
We define the expansions that we need and prove a dichotomy for functions that have them. We call a function on $[1,\infty)$ an
\emph{elementary coefficient} if it has the form
\begin{equation}\label{wave}
 \mathfrak a(s)=c+\int_\R\e^{-s\tau^2/2}g(\tau)\dd\tau,
\end{equation}
with $c\in\R$ and $g:\R\to\R$ bounded, even and real analytic. These functions form a
vector space. If $\mathfrak a$ is not identically zero, then
\begin{equation}\label{wavelimit}
 \mathfrak a(s)\sim c_*\,s^{-k/2}\quad(s\to\infty)\qquad\text{with }c_*\in\R\setminus\{0\}\text{ and }k\in\N\text{ zero or odd}.
\end{equation}
Indeed, \eqref{wavelimit} holds with $k=0$ if $c\ne0$. If $c=0$, let $2j$ be the degree
of the first nonzero term in the Taylor series of $g$ at zero; then $g(\tau)/\tau^{2j}$ is
bounded, and the substitution $\tau=\tau'/\sqrt s$ together with dominated convergence
gives $k=2j+1$.

\begin{definition}
A function $f:[1,\infty)\to\R$ is \emph{exponentially expandable} if there are
$\delta>0$ and $C\ge1$ such that for every integer $n\ge1$ there are a finite set
$\mathcal H_n\subset[0,\infty)$ and elementary coefficients $\mathfrak a_{n,H}$,
$H\in\mathcal H_n$, with
\begin{equation}\label{approx}
 f(s)=\sum_{H\in\mathcal H_n}\e^{-Hs}\,\mathfrak a_{n,H}(s)+R_n(s),
\end{equation}
\[
 \sum_{H\in\mathcal H_n}|\mathfrak a_{n,H}(s)|\le C^{n+1},\qquad|R_n(s)|\le C^{n+1}\e^{-\delta ns}\qquad(s\ge1).
\]
\end{definition}

The expansions for different $n$ need not be related to each other. Finite linear
combinations of exponentially expandable functions are exponentially expandable.

\begin{lemma}\label{dichotomy}\lean{dichotomy}
Let $f$ be exponentially expandable. Either $f$ vanishes on a half-line $[s_0,\infty)$,
or there are $H\ge0$, $c_*\in\R\setminus\{0\}$ and $k\in\N$, zero or odd, with
$f(s)\sim c_*\,s^{-k/2}\e^{-Hs}$ as $s\to\infty$.
\end{lemma}

\begin{proof}
Suppose that for some $n$ there is $H\in\mathcal H_n$ with $H<\delta n$ and
$\mathfrak a_{n,H}\not\equiv0$. Take the smallest such $H$. By \eqref{wavelimit} its
term dominates all other terms and the remainder in \eqref{approx}, and the second
alternative holds. Otherwise all nonzero terms have $H\ge\delta n$, so
\[
 |f(s)|\le2C^{n+1}\e^{-\delta ns}=2C\,(C\e^{-\delta s})^n\qquad(s\ge1,\ n\ge1).
\]
If $C\e^{-\delta s}<1$, let $n\to\infty$ to obtain $f(s)=0$.
\end{proof}

\subsection{Expansion of the MMSE}

\begin{prop}\label{expandable}\lean{jexp}
If $X$ has finite support, then $M_X$ is exponentially expandable.
\end{prop}

\begin{proof}
Let $x_i$ be the sites and $p_i$ the masses, and put $D_i(x)=(x-x_i)^2/2$. The variance
of a probability vector $(\pi_i)$ on the sites is $\sum_{i<j}\pi_i\pi_j(x_i-x_j)^2$.
Applying this to the posterior law and dividing the observation by $\sqrt s$ we get
\begin{equation}\label{pair}
 M_X(s)=\sqrt{\frac s{2\pi}}\sum_{i<j}p_ip_j(x_i-x_j)^2
 \int_\R\frac{\e^{-s(D_i+D_j)(x)}}{\sum_\ell p_\ell\,\e^{-sD_\ell(x)}}\dd x .
\end{equation}

\emph{Localization.} To isolate the dominant term in the denominator of \eqref{pair}, we
divide the line at the sites and at the midpoints between consecutive sites. This yields
finitely many bounded intervals, each half of a gap, together with two exterior
half-lines; on each piece a single site $x_h$ is nearest.

Consider half of a gap of length $g$, let $y\in[0,g/2]$ be the distance from the
midpoint towards $x_h$, and let $x_{h'}$ be the site at the other end of the gap. Divide
numerator and denominator by $p_h\e^{-sD_h}$. Since $D_{h'}-D_h=gy$, up to a constant
factor the integral over the piece, including the factor $\sqrt s$, becomes
\begin{equation}\label{local}
 \sqrt s\int_0^{g/2}\frac{\e^{-s\,\mathfrak q(y)}}{\mathfrak e+\mathfrak r}\dd y,\qquad
 \mathfrak e=1+\varrho\,\e^{-sgy},\quad\mathfrak r=\sum_\ell w_\ell\,\e^{-s\,\mathfrak b_\ell(y)} .
\end{equation}
Here $\mathfrak q=D_i+D_j-D_h$ is a quadratic polynomial with second derivative one,
$\varrho=p_{h'}/p_h$, and $\mathfrak b_\ell=D_\ell-D_h$ is affine for each of the
remaining sites, with weight $w_\ell>0$. Since $D_h=\min_\ell D_\ell$ on the piece, we
have $\mathfrak q\ge0$; moreover, all remaining sites are strictly farther from the points
of the piece than $x_h$, so there is $\delta_0>0$ with $\mathfrak b_\ell\ge\delta_0$.

On an exterior half-line let $y\ge0$ be the distance from the extreme site $x_h$. The
integral has the same form over $[0,\infty)$, with $\varrho=0$. The functions
$\mathfrak b_\ell$ are nondecreasing with positive initial values, and $\mathfrak q$ has
a nonnegative linear coefficient.

It suffices to show that every integral \eqref{local} is exponentially expandable. Fix $n\ge1$. In the following, $C$ depends on the law of $X$ but not on $n$ or $s$. A \emph{phase} is a quadratic polynomial $\mathfrak q$ in $y$ with second
derivative one that is nonnegative on the interval, and adding a nonnegative affine
function to a phase again gives a phase. If $\mathfrak q\ge h$ on an interval $I$, then
\begin{equation}\label{phasebound}
 \sqrt s\int_I\e^{-s\mathfrak q(y)}\dd y\le\sqrt{2\pi}\,\e^{-sh},
\end{equation}
because $\mathfrak q(y)\ge\mathfrak q(y_*)+(y-y_*)^2/2$, where $y_*$ is the minimizer of
$\mathfrak q$ on $I$.

\emph{Step 1. Removal of the distant sites.} Starting with $j=0$, apply the identity
\[
 \frac{\e^{-s\mathfrak q}}{\mathfrak e^j(\mathfrak e+\mathfrak r)}=\frac{\e^{-s\mathfrak q}}{\mathfrak e^{j+1}}
 -\sum_\ell w_\ell\,\frac{\e^{-s(\mathfrak q+\mathfrak b_\ell)}}{\mathfrak e^{j+1}(\mathfrak e+\mathfrak r)}
\]
$n$ times to all terms that contain $\mathfrak e+\mathfrak r$. The moduli of the
coefficients that arise sum to at most $(1+\sum w_\ell)^n$. In the terms that still
contain $\mathfrak e+\mathfrak r$ after $n$ steps the phase is at least $n\delta_0$, so
by \eqref{phasebound} they contribute at most $C^{n+1}\e^{-n\delta_0s}$. The remaining
terms have the form $\e^{-s\mathfrak q}/\mathfrak e^j$ with $0\le j\le n$, and the
linear coefficient of $\mathfrak q$ at $y=0$ is at most $C_1(n+1)$ in modulus,
for a constant $C_1$ depending only on the law of $X$.

\emph{Step 2. Large slope.} Next we arrange that every remaining term with $j>0$ has
large slope at the midpoint, so that its integral can later be extended to a half-line.
On an exterior half-line $\mathfrak e=1$ and we go to Step~4; on half of a gap, write
$\mathfrak q(y)=H+by+y^2/2$, where $H=\mathfrak q(0)\ge0$. As long as $j>0$ and $b<n+1$
apply
\[
 \frac{\e^{-s\mathfrak q}}{\mathfrak e^j}=\frac{\e^{-s\mathfrak q}}{\mathfrak e^{j-1}}-\varrho\,\frac{\e^{-s(\mathfrak q+gy)}}{\mathfrak e^j} .
\]
Each application lowers $j$ by one or raises $b$ by $g$. The procedure stops after at
most $n+(1+C_1)(n+1)/g+1$ applications along each branch, and the moduli of the
coefficients sum to at most $C^{n+1}$. We are left with terms for which either $j=0$, or
$j>0$ and $b\ge n+1$.

\emph{Step 3. Terms with $j>0$ and $b\ge n+1$.} To write such a term as $\e^{-sH}$ times
an elementary coefficient, we first extend the integral from $[0,g/2]$ to $[0,\infty)$.
Since $H\ge0$ and $\mathfrak e\ge1$, this extension changes the integral by at most
$\sqrt{2\pi}\,\e^{-sng/2}$. On the half-line put $v=sy$ and
\[
 \psi(v)=\frac{\e^{-bv}}{(1+\varrho\,\e^{-gv})^j} .
\]
The Fourier representation
$\e^{-v^2/(2s)}=\sqrt{s/(2\pi)}\int_\R\e^{-s\tau^2/2}\cos(\tau v)\dd\tau$ gives
\begin{align}
 \sqrt s\int_0^\infty\frac{\e^{-s\mathfrak q}}{\mathfrak e^j}\dd y
 &=\e^{-sH}\,\frac1{\sqrt s}\int_0^\infty\e^{-v^2/(2s)}\psi(v)\dd v\notag\\
 &=\e^{-sH}\int_\R\e^{-s\tau^2/2}\Big(\frac1{\sqrt{2\pi}}\int_0^\infty\psi(v)\cos(\tau v)\dd v\Big)\dd\tau .\label{cosine}
\end{align}
Since $\psi$ decays exponentially, the inner integral is a bounded, even and real
analytic function of $\tau$. Hence the factor multiplying $\e^{-sH}$ in \eqref{cosine}
is an elementary coefficient, and the first line of \eqref{cosine} shows that it
is at most $\sqrt{\pi/2}$.

\emph{Step 4. Terms with $j=0$.} To reduce the integrals in these terms to half-lines on which
$\mathfrak q$ increases, we divide the interval at the vertex of $\mathfrak q$ whenever
the vertex lies in its interior, and on each part we integrate in the direction in which
$\mathfrak q$ increases. The integral over a bounded part is the difference of the
integrals over two half-lines starting at the ends of the part. On each half-line
the phase has the form $H'+b'y'+(y')^2/2$ with $b'\ge0$, and $H'\ge0$ because $H'$ is a
value of $\mathfrak q$ on the original interval. If $b'>0$, then \eqref{cosine} with
$j=0$ shows that the integral is $\e^{-sH'}$ times an elementary coefficient. If $b'=0$
it equals $\sqrt{\pi/2}\,\e^{-sH'}$. An unbounded part is a single half-line of this
kind.

Collecting terms with equal exponents, we obtain \eqref{approx} for \eqref{local}, with
$\delta$ the minimum of $\delta_0$ and of the numbers $g/2$.
\end{proof}

\subsection{Real analyticity and the proof of Theorem~\ref{rates}}

To pass from vanishing on a half-line to agreement at zero, we use the real analyticity
of $M_X$.

\begin{lemma}\label{analytic}\lean{analytic}
If $X$ has compact support or is a finite mixture of Gaussians, then $M_X$ is real
analytic on $(0,\infty)$.
\end{lemma}

Guo, Wu, Shamai and Verd\'u proved real analyticity under conditions on the density of the
observation \cite[Proposition~8]{guo}. For the laws in Lemma~\ref{analytic} we give, after Lemma~\ref{growth}, a proof
that does not use the results of this section.

\begin{proof}[Proof of Theorem~\ref{rates}]
The relation at zero was proved in Section~\ref{lowsnr}. For the relation as
$s\to\infty$, Proposition~\ref{expandable} shows that $\Delta=M_X-M_Y$ is exponentially
expandable. If $\Delta$ vanished on a half-line, it would vanish on $(0,\infty)$ by
Lemma~\ref{analytic}; then $M_X$ and $M_Y$ would agree to infinite order at zero, and
the laws of $X$ and $Y$ would be congruent by Proposition~\ref{finitefinite}. Hence the
second alternative of Lemma~\ref{dichotomy} holds, and \eqref{nearest} ensures that the
exponent $H$ is positive.
\end{proof}

\begin{corollary}\label{finitezeros}\lean{rates}
Let $X$ and $Y$ have finite supports and incongruent laws. Then $M_X(s)=M_Y(s)$ for at
most finitely many $s>0$.
\end{corollary}

\begin{proof}
By Theorem~\ref{rates} the zeros of $M_X-M_Y$ in $(0,\infty)$ lie in a compact
subinterval of $(0,\infty)$. A nonzero real analytic function has finitely many zeros
there.
\end{proof}

\section{From agreement at zero to equality}\label{transfersec}

We prove Theorem~\ref{propagation} and complete the proof of Theorem~\ref{finite}. For a
law with infinite support there need not be two extreme atoms that dominate the integrand as $s\to-\infty$, so the argument of
Section~\ref{reconstruction} is not available. Instead we
use the primitive of Lemma~\ref{constants} on intervals $[-R,R]$ of the real axis and
let $R\to\infty$.

\subsection{Growth of the integrand}
We first establish local holomorphy and Gaussian growth bounds for the integrand
$Q_A(s,z)=\loss(P_A(s,z))$, where $P_A$ is defined by \eqref{PA}.

\begin{lemma}\label{growth}\leantable
Let the law $A$ be compactly supported or a finite mixture of Gaussian laws, with
component variances that may vanish. For every real $a\ge0$ there are $d,C>0$ and
$\beta\ge0$ with $2a\beta<1$ such that $Q_A$ is jointly holomorphic near every point
$(s,z)$ with $s\in\C$, $|s-a|\le d$ and $z\in\R$, and at these points
\begin{equation}\label{analyticcontrol}
 |Q_A(s,z)|\le C\,\e^{\beta z^2}.
\end{equation}
\end{lemma}

\begin{proof}
\emph{Compact support.} Let $A$ be supported in $[-\rho,\rho]$. The three coordinates of
$P_A$ are entire functions of $(s,z)$. If $|\im s|\,\rho^2/2\le\pi/3$ and $z$ is real,
the exponentials in \eqref{PA} have arguments in $[-\pi/3,\pi/3]$. Hence
$|P_{A,0}(s,z)|$ is at least half of $I=\int|\e^{xz-sx^2/2}|\dd A(x)$, and the other two
coordinates are at most $\rho I$ and $\rho^2I$ in modulus. Consequently,
$|Q_A(s,z)|\le3\rho^2I\le C\e^{\rho|z|}$ locally uniformly in $s$, which yields
\eqref{analyticcontrol} for every $\beta>0$.

\emph{Gaussian mixtures.} A component with mean $v$, variance $b$ and weight $p$
contributes to $P_{A,0}(s,z)$ the function
\begin{equation}\label{component}
 \frac p{\sqrt{1+bs}}\,\exp\Big(\frac{bz^2+2vz-sv^2}{2(1+bs)}\Big),
\end{equation}
where $\re(1+bs)>0$ for $s$ in a small disc about $a$. Its contributions to the other
two coordinates are the first and second derivatives with respect to $z$. To identify
the dominant terms as $|z|\to\infty$, we may assume that the pairs $(b,v)$ are distinct
and order them lexicographically, first by $b$ and then by $v$. Since $b/(1+ab)$ is
strictly increasing in $b$, at $s=a$ the component with the largest pair dominates all
others as $z\to+\infty$, whereas as $z\to-\infty$ the component with the largest
variance and, for this variance, the smallest mean dominates. Since the coefficients of $z^2$ are strictly ordered for different variances, and those of
$z$ for equal variances and different means, these comparisons persist for the real parts if $s$
is in a sufficiently small disc about $a$. So there is $z_0$ such that for $|z|\ge z_0$
the modulus of the leading term exceeds twice the sum of the moduli of the others. For $|z|\le z_0$,
the function $P_{A,0}(a,z)$ is positive, so $P_{A,0}(s,z)$ remains bounded away from
zero after the disc is reduced. Hence $P_{A,0}(s,z)$ does not vanish for any $z\in\R$,
which establishes the holomorphy of $Q_A$. To obtain the
growth bound, note that each derivative of \eqref{component} costs at most a factor
$C(1+|z|)$, so for $|z|\ge z_0$ the modulus $|Q_A(s,z)|$ is at most $C(1+z^2)$ times
that of the leading term. Letting $b_*$ be the largest variance, we have
$2a\cdot b_*/(2(1+ab_*))<1$, so we can choose
\[
 \beta>\frac{b_*}{2(1+ab_*)}\qquad\text{with}\qquad2a\beta<1 ,
\]
and \eqref{analyticcontrol} holds if the disc is small enough.
\end{proof}

\begin{proof}[Proof of Lemma~\ref{analytic}]
Let $a>0$. Since $1/(2a)>\beta$ in Lemma~\ref{growth}, there is $c>0$ with
$\re(1/(2s))\ge\beta+c$ for $s$ in a small disc about $a$. The integral
\eqref{representation} converges uniformly there and defines a holomorphic function of
$s$.
\end{proof}

\subsection{Proof of Theorem~\ref{propagation}}
Let $A$ and $B$ be the laws of $X$ and $Y$, let $F$ be defined by the formula \eqref{Fdef}, which we now use for Gaussian mixtures as well, and suppose first that the MMSE functions agree to infinite order at zero. By
Lemma~\ref{growth} with $a=0$ there are a radius $d>0$ and constants $C_0,\beta_0>0$ such that $F$ is
holomorphic near the points $(s,z)$ with $|s|\le d$ and $z\in\R$, and
\begin{equation}\label{Fbound}
 |F(s,z)|\le C_0\,\e^{\beta_0z^2}\qquad(|s|\le d,\ z\in\R).
\end{equation}
In particular, for every fixed $r>0$ the parts of the integrals \eqref{representation}
outside $[-r,r]$ are $O(\e^{-c/s})$ as $s\downarrow0$ for some $c>0$, so \eqref{flat}
holds.
Lemma~\ref{constants} therefore applies in a neighborhood $\mathcal U$ of the real axis, showing
that all $d_j$ vanish and that the bound \eqref{geometric} holds on every interval
$[-R,R]$.

\begin{figure}[t]
\centering
\begin{tikzpicture}[x=1cm,y=1cm]
 \fill[ink!7] (0,0) circle (2.1);
 \draw[ink,line width=.9pt,densely dotted] (0,0) circle (2.1);
 \draw[rust,line width=1.3pt] (0,0) circle (1.3);
 \fill[ink!28] (0,0) circle (.42); \draw[ink,line width=.7pt] (0,0) circle (.42);
 \draw[axis] (-2.6,0)--(2.75,0) node[right,black,figlabel] {$\re s$};
 \draw[axis] (0,-2.35)--(0,2.45) node[above,black,figlabel] {$\im s$};
 \draw[black,line width=2pt] (.04,0)--(.85,0);
 \fill[white,draw=black,line width=.7pt] (0,0) circle (1.7pt);
 \begin{scope}[every node/.style={figlabel,anchor=west},l/.style={black!50,line width=.4pt}]
  \draw[l] (50:2.1)--(3.2,1.75); \node at (3.25,1.75) {$|s|=d$: $J_R$ is holomorphic for $0<|s|<d$, for every $R$};
  \draw[l] (33:1.3)--(3.2,.85); \node[rust] at (3.25,.85) {$|s|=d/2$: the bound $\e^{(\beta_0+1/d)R^2}$, up to $2RC_0$};
  \draw[l] (-38:.42)--(3.2,-.85); \node[ink] at (3.25,-.85) {convergence by our estimates, on a disc that depends on $R$};
  \draw[l] (.72,-.04)--(1.15,-1.45)--(3.2,-1.75); \node at (3.25,-1.75) {small $s>0$: letting $R\to\infty$ gives $M_X(s)=M_Y(s)$};
 \end{scope}
\end{tikzpicture}
\caption{The discs in the proof of Theorem~\ref{propagation} (not to scale). The power series
for $J_R$ removes the singularity at $0$. It is enough to know that this series converges on some
small disc, which may shrink as $R$ grows. The maximum principle then carries the bound from the circle
$|s|=d/2$, which does not depend on $R$, to small $s>0$.}
\label{fig:disc}
\end{figure}
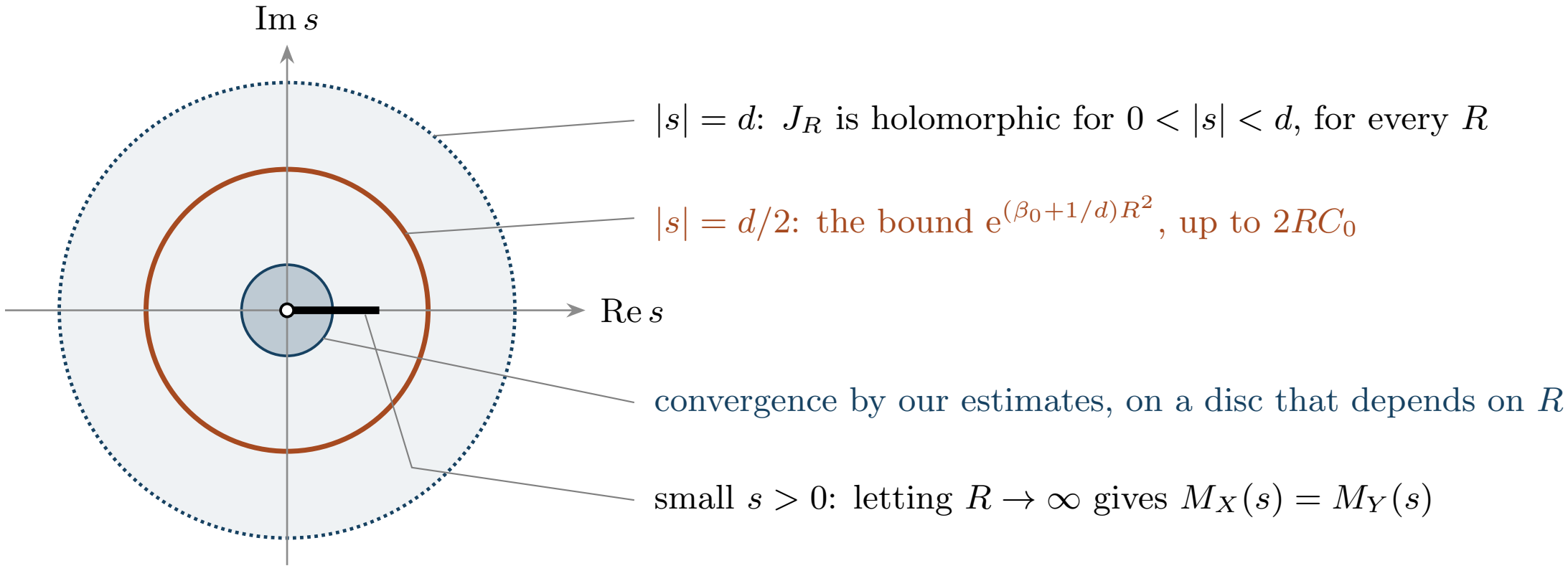

To show that the truncated integrals tend to zero as $R\to\infty$ for small real $s>0$, fix
$R>0$ and for $0<|s|\le d$ consider (Figure~\ref{fig:disc})
\begin{equation}\label{JR}
 J_R(s)=\e^{R^2/(2s)}\int_{-R}^R\e^{-z^2/(2s)}F(s,z)\dd z .
\end{equation}

\emph{The singularity at $s=0$ is removable.} We integrate \eqref{recursion} over $[-R,R]$ and iterate. The factor $\e^{R^2/(2s)}$ in \eqref{JR} is chosen so that it cancels the Gaussian factors at the endpoints. For every $n\ge1$ we obtain
\[
 J_R(s)=\sum_{j=1}^ns^j\big(\Psi_j(R)-\Psi_j(-R)\big)+s^n\e^{R^2/(2s)}\int_{-R}^R\e^{-z^2/(2s)}G_n(s,z)\dd z .
\]
By \eqref{geometric} there are $C_R,\vartheta_R$ with $|G_n(s,z)|\le C_R\vartheta_R^n$
on $[-R,R]$ if $|s|\vartheta_R\le\frac12$. For fixed $s\neq0$ with
$|s|\vartheta_R\le\frac12$ the last term is at most $C_{R,s}(|s|\vartheta_R)^n$ and
tends to zero as $n\to\infty$. Hence
\[
 J_R(s)=\sum_{j\ge1}s^j\big(\Psi_j(R)-\Psi_j(-R)\big)
\]
in a punctured disc about zero. The power series therefore converges in the
corresponding disc, removing the singularity at $0$. Although the disc obtained in this way may shrink
as $R$ grows, $J_R$ now extends holomorphically to the full disc $|s|<d$.

\emph{The maximum principle.} On the circle $|s|=d/2$ we have $|\re(1/(2s))|\le1/d$. For
$|z|\le R$ this gives $|\e^{(R^2-z^2)/(2s)}|\le\e^{(R^2-z^2)/d}$, and by \eqref{Fbound}
\[
 |J_R(s)|\le2R\,C_0\,\e^{(\beta_0+1/d)R^2}\qquad(|s|=d/2).
\]
By the maximum principle the same bound holds for $|s|\le d/2$. Let $0<s<d/2$ be real
with $1/(2s)>\beta_0+1/d$. Then
\[
 \Big|\int_{-R}^R\e^{-z^2/(2s)}F(s,z)\dd z\Big|=\e^{-R^2/(2s)}|J_R(s)|\le2RC_0\exp\Big(\Big(\beta_0+\frac1d-\frac1{2s}\Big)R^2\Big)\longrightarrow0
\]
as $R\to\infty$. By \eqref{representation}, the integral over $[-R,R]$ converges to
$2\sqrt{2\pi s}\,(M_X(s)-M_Y(s))$, whence $M_X(s)=M_Y(s)$ for all sufficiently small $s>0$.
Lemma~\ref{analytic} then extends this equality to $(0,\infty)$, and continuity gives
equality at $0$.

Suppose now that $M_X$ and $M_Y$ agree on a bounded infinite subset of $(0,\infty)$,
which therefore has an accumulation point $a\in[0,\infty)$. If $a>0$, the conclusion
follows from Lemma~\ref{analytic}. If $a=0$, there is a sequence $s_k\downarrow0$ with
$M_X(s_k)=M_Y(s_k)$, so \eqref{flatcurve} holds trivially and the preceding argument
applies. This completes the proof of
Theorem~\ref{propagation}.\qed

\begin{remark}\label{anytwo}\leantable
The proof uses the two laws only through the conclusion of Lemma~\ref{growth}, from which
the analyticity of the MMSE on $(0,\infty)$ also follows. The theorem is therefore true
for any two laws that satisfy this conclusion.
\end{remark}

\subsection{Compactly supported competitors}\label{compactsec}
To complete the proof of Theorem~\ref{finite}, we rule out competitors with infinite
compact support by comparing their MMSE with that of a finitely supported law at large
$s$. Badalov uses the same comparison in \cite[Theorem~2]{badalovtail}.

\begin{lemma}\label{slow}\lean{jslow}
Let $X$ have finite support and let $Y$ have infinite compact support. Then
$M_X(s)<M_Y(s)$ for all sufficiently large $s$.
\end{lemma}

\begin{proof}
Let $g>0$ be the smallest distance between distinct sites of $X$, or $g=1$ if $X$ is constant.
The support of $Y$ has an accumulation point, so it contains two points $b-g'/2$ and
$b+g'/2$ with $0<g'<g$. Choose $\epsilon>0$ with $2\epsilon<g'$ and $g'+2\epsilon<g$,
and let $N_\pm$ be the $\epsilon$-neighborhoods of the two points; both neighborhoods
have positive probability under the law of $Y$. For $x\in N_-\cup N_+$ and
$|y-\sqrt s\,b|\le1$, we have $|y-\sqrt s\,x|\le\sqrt s(g'/2+\epsilon)+1$, so the
density at $y$ of the observation $\sqrt sx+Z$ is at least
$\phi(\sqrt s(g'/2+\epsilon)+1)$. Since every real number lies at distance at least
$g'/2-\epsilon>0$ either from all points of $N_-$ or from all points of $N_+$, any
estimate at $y$ incurs an error of at least $g'/2-\epsilon$ on one of the two sets.
Integration over $|y-\sqrt s\,b|\le1$ gives
\[
 M_Y(s)\ge c\,\phi\big(\sqrt s(g'/2+\epsilon)+1\big)\ge c'\exp\Big(-\frac s8(g'+2\epsilon)^2-C\sqrt s\Big).
\]
Since $g'+2\epsilon<g$, this lower bound for $M_Y(s)$ exceeds the bound \eqref{nearest} for all large $s$.
\end{proof}

\begin{proof}[Proof of Theorem~\ref{finite}]
The implications \ref{fin1}$\Rightarrow$\ref{fin2}$\Rightarrow$\ref{fin3} and
\ref{fin2}$\Rightarrow$\ref{fin4} are clear.

\ref{fin4}$\Rightarrow$\ref{fin1}. Theorem~\ref{propagation} yields $M_X=M_Y$ on
$(0,\infty)$, so the support of $Y$ is finite by Lemma~\ref{slow}, and
Proposition~\ref{finitefinite} then shows that the laws are congruent.

\ref{fin3}$\Rightarrow$\ref{fin1}. If $S$ has a bounded infinite subset, then
Theorem~\ref{propagation} gives \ref{fin2}, hence \ref{fin4}, and we are done. Otherwise
$S$ is unbounded, and $Y$ has finite support by Lemma~\ref{slow}. As $S$ is infinite,
Corollary~\ref{finitezeros} shows that the laws are congruent.
\end{proof}

\section{Finite Gaussian mixtures}\label{mixproof}

We prove Theorem~\ref{mixture}. Both mixtures are convolutions with the centered Gaussian whose variance is the smallest component variance that occurs in them. When this common factor is removed, at least one of the mixtures has atoms, whose total mass can be read off from the MMSE at high signal-to-noise ratio.

\pagebreak[3]
\begin{lemma}\label{dimension-limit}\lean{dimension}
Let the law of $U$ be a finite mixture of Gaussian laws with nonnegative component variances, and
let $\varrho_U$ be the total weight of the components with positive variance. Then
\begin{equation}\label{dimlimit}
 \lim_{s\to\infty}sM_U(s)=\varrho_U .
\end{equation}
\end{lemma}

The lemma is a special case of a formula of Wu and Verd\'u for the MMSE dimension
\cite[Theorem~15]{dim}; we include a short proof.

\begin{table}[!t]
\small
\caption{Results of the introduction and their Lean declarations (Section~\ref{formal})}\label{tab:main}
\begin{tabular}{@{}ll@{}}
\hline
Result&Lean declaration\\
\hline
Negation of Conjecture~\ref{conj}&\leanname{disproof}\\
Theorem~\ref{main} and Remark~\ref{highmoments}&\leanname{main}\\
Theorem~\ref{main}, laws on countable sets*&\leanname{countable}\\
Theorem~\ref{main}, smoothing*&\leanname{smooth}\\
Theorem~\ref{finite}&\leanname{finite}\\
Theorem~\ref{propagation}&\leanname{transfer}\\
Theorem~\ref{mixture}&\leanname{mixture}\\
Theorem~\ref{rates} and Corollary~\ref{finitezeros}&\leanname{rates}\\
Identity \eqref{immse} for differences&\leanname{area}\\
Corollary~\ref{entropy}, equivalence with the MMSE&\leanname{equivalence}\\
Corollary~\ref{entropy}, counterexamples*&\leanname{entropycountable}\\
&\leanname{entropysmooth}\\
Corollary~\ref{entropy}, finite reference&\leanname{entropyfinite}\\
Corollary~\ref{entropy}, mixtures&\leanname{mixture}\\
\hline
\end{tabular}
\end{table}

\begin{table}[!t]
\small
\caption{Steps of the proofs and their Lean declarations (Section~\ref{formal})}\label{tab:steps}
\begin{tabular}{@{}ll@{}}
\hline
Step&Lean declaration\\
\hline
Lemma~\ref{denominators}, denominators&\leanname{guard}\\
Lemma~\ref{denominators}, means&\leanname{meanbound}\\
Lemma~\ref{denominators}, holomorphy&\leanname{riskanalytic}\\
Lemma~\ref{sector}\ref{sec1}&\leanname{spacing}\\
Lemma~\ref{sector}\ref{sec2}&\leanname{groups}\\
Lemma~\ref{moments}&\leanname{cancel}\\
Remark~\ref{realguard}&\leanname{realguard}\\
Proposition~\ref{synthesis}&\leanname{synthesis}\\
Identity \eqref{heat}&\leanname{heat}\\
Lemma~\ref{upper}\ref{up1}&\leanname{packet}\\
Lemma~\ref{upper}\ref{up2}&\leanname{residual}\\
Lemma~\ref{nonvanish}\ref{nv1}&\leanname{moving}\\
Lemma~\ref{nonvanish}\ref{nv2}&\leanname{gap}\\
Lemma~\ref{replace}, complex $s$&\leanname{replace}\\
Lemma~\ref{replace}, real $s$&\leanname{replacereal}\\
Lemma~\ref{reductionlemma}&\leanname{reduction}\\
Lemma~\ref{polelemma}&\leanname{firstpole}\\
Remark~\ref{size}, integral&\leanname{magnitude}\\
Remark~\ref{size}, pointwise&\leanname{pointwise}\\
Lemma~\ref{residuelemma}&\leanname{residue}\\
Lemma~\ref{inversion}&\leanname{inverse}\\
Lemma~\ref{tails}, \eqref{farf}&\leanname{farf}\\
Lemma~\ref{tails}, \eqref{allt}&\leanname{allt}\\
Lemma~\ref{tails}, \eqref{fart}&\leanname{fart}\\
Lemma~\ref{partition}, sum&\leanname{partition}\\
Lemma~\ref{partition}, bounds&\leanname{window}\\
Lemma~\ref{cauchy}&\leanname{cauchy}\\
Lemma~\ref{constants}, vanishing&\leanname{flatregular}\\
Lemma~\ref{constants}, growth&\leanname{geometric}\\
Lemma~\ref{period}&\leanname{period}\\
Lemma~\ref{test}&\leanname{pole}\\
Lemma~\ref{circle}&\leanname{circle}\\
&\leanname{detect}\\
Proposition~\ref{finitefinite}&\leanname{rigidity}\\
Remark~\ref{orderbound}&\leanname{order}\\
Lemma~\ref{dichotomy}&\leanname{dichotomy}\\
Proposition~\ref{expandable}&\leanname{expansion}\\
Lemma~\ref{analytic}&\leanname{analytic}\\
Lemma~\ref{growth}, compact support&\leanname{growthcompact}\\
Lemma~\ref{growth}, mixtures&\leanname{growthmix}\\
Remark~\ref{anytwo}, infinite order at zero&\leanname{flatglobal}\\
Lemma~\ref{dimension-limit}&\leanname{dimension}\\
\hline
\end{tabular}
\end{table}

\begin{table}[!t]
\small
\caption{Statements formalized for this version (Section~\ref{formal})}\label{tab:new}
\begin{tabular}{@{}ll@{}}
\hline
Statement&Lean declaration\\
\hline
Formula \eqref{risk}&\leanname{jB}\\
Lemma~\ref{elementary}\ref{el1}&\leanname{jcopy}\\
Lemma~\ref{elementary}\ref{el2}&\leanname{jbounds}, \leanname{jsuper}, \leanname{jmono}\\
Lemma~\ref{elementary}\ref{el3}&\leanname{jlimit}\\
Lemma~\ref{elementary}\ref{el4}&\leanname{jcont}, \leanname{jzero}\\
Remark~\ref{realguard}&\leanname{jmass}\\
Lemma~\ref{shift}, \eqref{shiftbound}, \eqref{horizontal}&\leanname{jshift}, \leanname{jhoriz}\\
Lemma~\ref{shift}, \eqref{weightloss}&\leanname{jloss}, \leanname{jlossv}\\
Remark~\ref{dimension}, MMSE&\leanname{jvec}\\
Remark~\ref{dimension}, isometries&\leanname{jiso}\\
\hline
Theorem~\ref{propagation}&\leanname{jagree}\\
Proposition~\ref{synthesis}&\leanname{japprox}\\
Proposition~\ref{onestep}&\leanname{jstep}\\
Remark~\ref{dimension}, entropy&\leanname{jvecent}\\
Lemma~\ref{upper}\ref{up2}&\leanname{jfour}\\
Lemma~\ref{replace}&\leanname{jreplace}\\
Lemma~\ref{reductionlemma}&\leanname{jred}\\
Lemma~\ref{polelemma}&\leanname{jpole}\\
Lemma~\ref{inversion}&\leanname{jinv}\\
Lemma~\ref{partition}&\leanname{jpart}\\
Lemma~\ref{cauchy}&\leanname{jlocal}\\
Lemma~\ref{constants}&\leanname{jprim}\\
Lemma~\ref{circle}&\leanname{jcircle}\\
Proposition~\ref{expandable}&\leanname{jexp}\\
Lemma~\ref{growth}, mixtures&\leanname{jgrow}\\
\quad complex integrals&\leanname{jquad}\\
Remark~\ref{anytwo}, hypothesis&\leanname{jrep}\\
Remark~\ref{anytwo}, bounded sets&\leanname{jbdd}\\
Remark~\ref{anytwo}, value at $s=0$&\leanname{jnonneg}\\
Lemma~\ref{slow}&\leanname{jslow}\\
\hline
\end{tabular}
\end{table}

\begin{proof}
For the lower bound, suppose that the component label is revealed to the observer, which
can only decrease the error. A component of variance $b$ then has error $b/(1+sb)$, and
therefore $\liminf_{s\to\infty}sM_U(s)\ge\varrho_U$.

For the upper bound, put $\mathcal Y=\sqrt s\,U+Z$. As $\sqrt s\,U=\mathcal Y-Z$, the
number $sM_U(s)$ is the smallest mean-square error in estimating $Z$ from $\mathcal Y$.
Fix $K>0$, and let $x_1,\dots,x_r$ be the distinct means of the components of variance zero. We
estimate $Z$ by $\mathcal Y-\sqrt s\,x_i$ if $|\mathcal Y-\sqrt s\,x_i|\le K$ for some
$i$, and by $0$ otherwise; for large $s$ this estimator is well defined, since the
intervals for different $x_i$ are disjoint. To pass to the limit as $s\to\infty$, fix a
realization of $(U,Z)$. If $U=x_i$ for some $i$, then for all large $s$ the estimate is
$Z\mathbf 1_{\{|Z|\le K\}}$, whereas if $U$ is drawn from a component of positive
variance, then almost surely $U$ differs from every $x_i$ and the estimate is $0$ for
all large $s$. Since the squared error is at most $(|Z|+K)^2$, dominated convergence
gives
\[
 \limsup_{s\to\infty}sM_U(s)\le\varrho_U+(1-\varrho_U)\,\E\big[Z^2\mathbf 1_{\{|Z|>K\}}\big].
\]
Letting $K\to\infty$ completes the proof.
\end{proof}

\begin{proof}[Proof of Theorem~\ref{mixture}]
If the MMSE functions agree to infinite order at zero or on a bounded infinite set, then
they agree everywhere by Theorem~\ref{propagation}. We may therefore assume that they
agree on an unbounded set $S\subset(0,\infty)$.

Let $c\ge0$ be the smallest component variance that occurs in the two mixtures. Subtract $c$ from all component variances, and let $U,V$ be random variables with the resulting mixtures as laws. Then $X$ and $Y$ have
the laws of $U+\sqrt c\,G$ and $V+\sqrt c\,G$, with $G$ standard Gaussian and
independent of $U,V$. We claim that $M_U=M_V$ on an unbounded set. If $c=0$, this holds
by assumption. If $c>0$, then \eqref{heat} gives $M_U=M_V$ at the points $s/(1+cs)$,
$s\in S$, which form a bounded infinite set, so Theorem~\ref{propagation} yields
$M_U=M_V$ everywhere.

Since $M_U=M_V$ on an unbounded set, \eqref{dimlimit} gives $\varrho_U=\varrho_V$. By
the choice of $c$, at least one of $U,V$ has a component of variance zero, so
$1-\varrho_U=1-\varrho_V>0$. Thus both have components of variance zero with the same
total weight, which proves the first assertion of the theorem.

Now suppose that all components of $X$ have the same variance $a$. By the first
assertion we have $a=c$, so $\varrho_U=0$. Hence $\varrho_V=0$, which means that all
components of $Y$ also have variance $a$. The laws of $U$ and $V$ are therefore the
discrete, finitely supported laws of the component means. Since $M_U=M_V$ on an infinite
set, these laws are congruent by Theorem~\ref{finite}, and because convolution with a
centered Gaussian preserves congruence, the laws of $X$ and $Y$ are congruent as well.
\end{proof}

\section{Formal verification}\label{formal}

All numbered results of this article have been formalized in Lean~4 with the library
Mathlib. The proofs in the text do not depend on the formalization, which is available at
\begin{center}
\url{https://github.com/JALB-epsilon/mmse-conjecture-counterexample}
\end{center}
under the tag \texttt{\leantag}. The links in the margin lead to that release, which
also contains the sources of this article.

The formal version of Conjecture~\ref{conj} is stated in terms
of conditional expectations on a probability space that carries $X$, $Y$ and a standard
Gaussian independent of the pair. As in \cite{guo}, the formal statement is an equivalence, and
its disproof refutes the implication in Conjecture~\ref{conj}.

Table~\ref{tab:main} lists
the declarations for the results of Section~\ref{sec:intro}. In Tables~\ref{tab:main}
and~\ref{tab:steps}, all names except those that begin with \id{Paper} or \id{ResidueAudit} are relative to the namespace \id{MMSE}. The
declaration for Theorem~\ref{main} contains all assertions of that theorem and of
Remark~\ref{highmoments} for a single pair $(X,Y)$. The declarations marked with an
asterisk are separate existence statements, one for each parameter $t$ in the case of
smoothing. The
entropy statement for the pair of Theorem~\ref{main} follows from the equivalence in the
table.

Table~\ref{tab:steps} lists the formal versions of the steps of the proofs, which sometimes
differ in form from the statements in the text: the constants and the powers in
$\poly(\kappa)$ and $\poly(N)$ are explicit, and the estimates of Section~\ref{packets} are
proved for a slightly larger class of packets. Where an entry gives only the main part of a
statement or uses an auxiliary hypothesis, the complete statement is in Table~\ref{tab:new}.
The declaration listed for Theorem~\ref{propagation} in Table~\ref{tab:main} covers $s>0$, and
Table~\ref{tab:new} contains the statement for all $s\ge0$.

The formal proofs of the statements in Table~\ref{tab:new} were written for this version
of the article. They build on our library and are in the folder \texttt{version2/lean} of
the repository. The names in the first part of the table are relative to the namespace
\id{Article}, and those in the second part are relative to \id{MMSE}.

The kernel of Lean accepts all proofs, using only the axioms \id{propext},
\id{Classical.choice} and \id{Quot.sound}. The independent
checker Lean4Lean has verified the declarations of our library, including its supplementary files, and of the
files written for this version. Three further checkers, Nanoda, con-ron and con-leche, have accepted exports of these
declarations. The repository contains the records of these checks. For the present version, the correspondence between the
statements in the text and the formal ones is given by Tables~\ref{tab:main}--\ref{tab:new}; a guide in the repository
compares the latter with the statements in the first version of the article.

\section*{Acknowledgements}
I thank Lawrence Berkeley National Laboratory, the Department of Statistics at UC
Berkeley, and the International Computer Science Institute for providing a stimulating
research environment.

\section*{Statements and declarations}

\noindent\textbf{Funding.} No funding was received for this work.

\smallskip
\noindent\textbf{Competing interests.} The author has no competing interests to
declare.

\smallskip
\noindent\textbf{Data and code availability.} No data sets were generated or analyzed.
The Lean formalization described in Section~\ref{formal} is publicly available in the
repository given there.

\smallskip
\noindent\textbf{Use of AI tools.} The idea of the construction and the scaffold of the
argument are mine. I developed them for the counterexample in~\cite{bmsgauss} to the
question of Braverman, Mallows and Shepp, and they led to this project
(Section~\ref{origin}). Extensive use of large language models then made it possible for
me to turn them into a proof of Theorem~\ref{main}. I used OpenAI's Astra~6 and Astra~6.3, as well as
Anthropic's Claude Fable~5.2, Claude Opus~5.5 and Claude Opus~5.6, to develop and check the
mathematics. To formalize the proofs in Lean, I relied heavily on OpenAI Codex and, for the
present version, on Claude Code. I also used Codex to write verification scripts and to draft and
revise the first version of this article. Claude Fable~5.2 rebuilt the Lean library of the first version from source and
supplied a separate formal statement of the negation of the conjecture. Claude Opus~5.6
reorganized the first version into the present one, wrote out the proofs in greater
detail, drew the figures, checked the numerical constants and wrote the Lean proofs listed
in Table~\ref{tab:new}. Google's Gemini~4 Neon revised the prose of the abstract and of
Sections~\ref{sec:intro}--\ref{mixproof} and suggested explanations of several steps. I
take full responsibility for the results and their presentation.

\end{document}